\documentclass[aps,prd,nofootinbib,floatfix]{revtex4}

\usepackage{graphicx}
\usepackage{amsmath,amssymb}
\usepackage{multirow}
\usepackage{array}
\usepackage{xcolor}
\definecolor{linkblue}{rgb}{0,0,0.62}
\definecolor{urlmag}{rgb}{0.55,0,0.5}
\usepackage[colorlinks=true,linkcolor=linkblue,citecolor=linkblue,urlcolor=urlmag]{hyperref}
\newcommand{\cW}{c_{\tilde W}}
\newcommand{\cB}{c_{\tilde B}}
\newcommand{\cG}{c_{\tilde G}}
\newcommand{\bb}{b\bar b}
\newcommand{\cc}{c\bar c}
\newcommand{\sbs}{s\bar s}
\newcommand{\qq}{q\bar q}
\newcommand{\ee}{e^+e^-}
\newcommand{\sqs}{\sqrt{s}}
\newcommand{\fa}{f_a}
\newcommand{\gagg}{g_{a\gamma\gamma}}
\newcommand{\gagZ}{g_{a\gamma Z}}
\newcommand{\gaZZ}{g_{aZZ}}
\newcommand{\gaWW}{g_{aWW}}
\newcommand{\Mrec}{M_{\rm rec}}
\newcommand{\Zlla}{Z(\ell\ell)a}
\newcommand{\Estar}{E_\gamma^*}
\newcommand{\BR}{{\rm BR}}
\newcommand{\Min}{{\rm Min}}
\newcommand{\abinv}{~{\rm ab}^{-1}}
\newcommand{\TeVinv}{~{\rm TeV}^{-1}}
\newcommand{\GeVinv}{~{\rm GeV}^{-1}}
\newcommand{\mbar}{\overline{m}}
\newcommand{\sublab}[1]{{\small #1}}

\begin{document}

\title{Flavour Signatures of Axion-like Particles at FCC-$ee$}

\author{Tisa Biswas}
\affiliation{The Institute of Mathematical Sciences, Taramani, 600113 Chennai, India 
}
\email{tisab@imsc.res.in}
\begin{abstract}
Rare meson and quarkonium decays probe the couplings of axion-like particles (ALPs) to quarks for ALP masses up to about 10~GeV. For heavier ALPs these couplings remain largely untested, since light hadronic resonances are hard to isolate at hadron colliders. We show that the FCC-ee can explore this regime. We exploit ALP production through its electroweak couplings, in association with a photon, a $Z$ boson or an $e^+e^-$ pair. From the system that recoils against the ALP, we reconstruct its mass without reference to its decay products. We then tag the flavour of the jets from its decay and thus distinguish the decays into bottom, charm and strange quarks. We study ALP masses up to 100~GeV, from 12~GeV for decays into bottom quarks and from 8~GeV for decays into charm and strange quarks, at the four FCC-ee collision energies. The run near the $Z$ pole dominates the sensitivity and reaches decay constants of several hundred TeV for Wilson coefficients of order one, given per-cent control of the background. With the runs at higher energies, we remove the blind directions in the plane of the electroweak couplings and retain the sensitivity to a photophobic ALP, which escapes the searches in photon final states. We propose ratios of flavour-tagged rates, in which the production couplings cancel, to test whether the ALP couples in proportion to the quark masses. For a decay constant of 3~TeV, we determine the charm-to-bottom coupling ratio to within 6\% and limit the strange coupling to 3.3 times the bottom coupling. For a photophobic ALP, the rates fix only these ratios. If the ALP decays mainly into photons, we also probe the size of each quark coupling, down to $c_b/f_a\simeq2\times10^{-6}$~GeV$^{-1}$, a level that existing constraints approach only for ALPs lighter than a few GeV. The FCC-ee would thus extend flavour probes of ALPs from the meson factories to the electroweak scale.
\end{abstract}
	
\maketitle

\section{Introduction}
\label{sec:intro}

Axion-like particles (ALPs) arise in many extensions of the Standard Model (SM). They are the pseudo-Nambu-Goldstone bosons of an approximate global symmetry, broken spontaneously at a scale $\fa$ far above the electroweak scale~\cite{Review,Irastorza}. The best-known example is the QCD axion~\cite{Weinberg,Wilczek}, which arises from the Peccei-Quinn mechanism for solving the strong CP problem~\cite{PQ1}. Others include the Majoron of spontaneously broken lepton number~\cite{Chikashige}, the $R$-axion of supersymmetric models~\cite{Bellazzini}, and the light pseudoscalars that appear in non-minimal composite-Higgs models~\cite{Gripaios} and string compactifications~\cite{Ringwald}. ALPs may also form the dark matter of the Universe or mediate its interactions with the SM~\cite{Preskill,Abbott}. The Goldstone origin of the ALP has significant phenomenological consequences. An approximate shift symmetry protects the ALP mass $m_a$, so that the ALP can be much lighter than the other states of its sector and may be the first of them within experimental reach. The same symmetry dictates the form of its interactions. At leading order in $1/f_a$, the ALP couples derivatively to the fermions, while its coupling to the gauge bosons involves the contraction of a field-strength tensor with its dual.

Unlike for the QCD axion, whose mass is determined by its decay constant, the mass and the decay constant of a generic ALP are independent free parameters. The parameter space therefore spans many orders of magnitude in both, and the ALP mass largely decides which probe is the most sensitive~\cite{Review,OHare}. Astrophysical and cosmological observations~\cite{CAST,Ayala,Payez} and beam-dump experiments~\cite{Riordan,Bjorken} constrain ALPs below the GeV scale, rare decays of kaons and $B$ mesons~\cite{Izaguirre,BauerFlavor} reach ALP masses of about $5\,\text{GeV}$, and radiative decays of the $J/\psi$ and $\Upsilon$ resonances extend the range to about $10\,\text{GeV}$~\cite{Merlo,DiLuzio,BESIII,Bauer2020}. Heavier ALPs are accessible only at high-energy colliders~\cite{Review}. There, the constraints are considerably weaker and depend strongly on which couplings are present and on how the ALP decays. In this work, we focus on this regime.

Most collider searches to date probe the couplings of the ALP to gauge bosons. LEP and the LHC constrain the photon coupling through three-photon final states, light-by-light scattering in heavy-ion collisions and diphoton resonances~\cite{Jaeckel,CMSLbL,ATLASdiphoton}, the gluon coupling through low-mass dijet resonances~\cite{CMSdijet,ATLASdijet2025}, and the couplings to the electroweak and Higgs bosons through the $Z$-boson width, exotic Higgs decays and non-resonant multiboson production~\cite{Brivio,AlonsoAlvarez,BrivioPair,GavelaNonRes,Biswas}. Searches that depend on the decay of the ALP mostly use the clean diphoton mode. An ALP with a mass between 10 and $100\,\text{GeV}$ that decays into quarks or gluons is much harder to detect at the LHC, where trigger thresholds and multijet backgrounds limit the sensitivity~\cite{ATLASdijet2025}.

An electron-positron collider does not suffer from these limitations, and the FCC-ee~\cite{FCCFSR2} is well suited to searches for hadronically decaying ALPs in this mass range. Its integrated luminosities, above 100$\abinv$ around the $Z$ pole and several$\abinv$ at each higher energy, exceed those of LEP by orders of magnitude. The initial state is known, the collision energy is fixed and pile-up is negligible. Precise vertexing and particle identification allow efficient bottom and charm tagging as well as strange tagging through kaon identification~\cite{IDEA,Bedeschi}. Ref.~\cite{Bauer2018} studied the reach of future colliders for ALP production in association with a photon, a $Z$ or a Higgs boson, followed by decays into photons or charged leptons. Detector-level studies followed for the three-photon final state~\cite{Polesello,Alimena} and for $\gamma a$ production with $a\to gg$~\cite{Meena}, and further projections address leptonic decays and long-lived ALPs~\cite{Calibbi,WangFCC}.

The couplings of the ALP to fermions are well motivated for several reasons. They appear at the same order of the effective field theory (EFT) expansion as the couplings to gauge bosons. In models of the DFSZ type~\cite{DFS} they arise at tree level, while the gauge couplings are loop induced~\cite{Bauer2017}. The ALP-fermion couplings also determine the decay pattern. The amplitude for $a\to f\bar f$ is proportional to the fermion mass, so that an ALP between the $\bb$ and $t\bar t$ thresholds decays predominantly into $b$ quarks, followed by $c$ quarks and $\tau$ leptons, unless its coupling to photons exceeds the loop-suppressed size expected in perturbative ultraviolet (UV) completions~\cite{Bauer2017,Review}. For a photophobic ALP~\cite{Craig},  the diphoton mode is absent at tree level, and photon final state searches lose their sensitivity. Finally, the flavour structure of these couplings discriminates between UV completions. A coupling of the ALP to the Higgs current yields effective couplings proportional to the fermion masses~\cite{Georgi,Brivio}, two-Higgs-doublet models distinguish up-type from down-type quarks~\cite{DFS,ArcadiDjouadi}, and flavour-dependent Peccei-Quinn charges lead to non-universal coefficients~\cite{Wilczek1982,BauerFlavor}. The relative decay rates into different quark flavours therefore probe the underlying theory. For mass-proportional couplings, the factor $(m_s/m_b)^2$, a few times $10^{-4}$ suppresses $a\to\sbs$ relative to $a\to\bb$, so that an observable $a\to\sbs$ rate would signal a departure from mass proportionality.

For heavy ALPs, LHC searches for $t\bar ta$ production and reinterpretations of $t\bar t$, four-top and di-Higgs measurements constrain the top coupling over a wide range of masses~\cite{ATLASttA,Esser,EsserDiHiggs,LHCReinterpretationForum:2025zgq}. Meson and quarkonium decays, by contrast, constrain the bottom and charm couplings only for $m_a\lesssim10$~GeV~\cite{BauerKpi,BauerFlavor,Merlo,DiLuzio,BESIII}. For heavier ALPs, existing analyses use $a\to b\bar b$ as a signature of $t\bar ta$ production~\cite{ATLASttA} and of the exotic Higgs decays $h\to aa$~\cite{CMS4b,ATLASbbmumu}. The latter require a Higgs-ALP interaction that arises only at dimension-six or through loops~\cite{Bauer2017}. At LEP, L3 searched for a scalar produced with an isolated photon in hadronic $Z$ decays, the final state of $\gamma a$ production near the $Z$ pole~\cite{L3gamma}. Projections that involve $a\to b\bar b$ exist for $Z\to af\bar f$ decays at $Z$ factories~\cite{YueZ}, for $W$-boson fusion at the ILC~\cite{YueILC}, for $pp\to\gamma a$ at the LHC~\cite{Adhikary} and for the radiation of a light pseudoscalar off heavy fermions in $Z$ decays at the FCC-ee~\cite{ArcadiDjouadi}. To the best of our knowledge, this work presents the first study of $\gamma a$ and above-threshold $Za$ production at the FCC-ee with the ALP decaying into $b$, $c$ or $s$ quarks, and the first use of the relative $\bb$, $\cc$ and $\sbs$ rates to test the flavour structure of the ALP-quark couplings.

We work within the ALP EFT framework in which we add one light pseudoscalar state to the SM fields and describe its interactions through operators that start at dimension-five~\cite{Georgi,Brivio,Bauer2017}. This is in contrast with the SMEFT framework, where we assume that the new particles are too heavy for on-shell production and describe their effects through higher-dimensional operators of the SM fields~\cite{Celada:2024mcf,Biswas:2021qaf,Biswas:2022fsr,Herrmann:2026exd,Allwicher:2024sso,Biswas:2026mab,Aebischer:2025qhh,Biswas:2024vir,Adhikary:2025gdh}. In this work, we probe the bottom, charm and strange couplings of the ALP through its decays, while its couplings to the electroweak gauge bosons provide the production mechanism. We consider ALP production in association with a photon, with a $Z$ boson that decays into leptons, and with an $\ee$ pair through the fusion of two neutral gauge bosons,
\begin{equation}
\ee\to\gamma\,a,\qquad \ee\to Z\,a\ \ \text{with}\ \ Z\to\ell^+\ell^-\ (\ell=e,\mu),\qquad \ee\to\ee\,a,
\label{eq:processes}
\end{equation}
each followed by the decay of the ALP into a quark pair, $a\to\bb$, $\cc$ or $\sbs$. The width of the ALP is much smaller than its mass. In the narrow-width approximation, each signal rate is therefore the product of a production cross section and a branching ratio. The system that recoils against the ALP determines $m_a$ independently of the hadronic final state. We analyse the $\gamma a$ and $Za$ channels at detector level. We consider the IDEA detector concept~\cite{IDEA}, the collision energies $\sqs=94$, 163, 240 and 365~GeV and ALP masses up to 100~GeV. The mass range starts at 12~GeV for the $a\to\bb$ decay mode and at 8~GeV for the $a\to\cc$ and $a\to\sbs$ decay modes.

We highlight the novel features of our study in the following.\begin{itemize}\setlength{\itemsep}{0pt}
\item We study the decays of the ALP into $\bb$, $\cc$ and $\sbs$ pairs for an ALP produced in association with a photon, in ALP-strahlung off a $Z$ boson and in neutral-boson fusion at the FCC-ee. These channels provide complementary information with respect to the searches for $a\to\gamma\gamma$ and $a\to gg$ and retain their sensitivity for a photophobic ALP.
\item We analyse the processes at four collision energies of 94, 163, 240 and 365~GeV. The relative size of the photon- and $Z$-exchange contributions changes with the energy, so that the combination of the four energies constrains both electroweak Wilson coefficients, $\cW$ and $\cB$. Each cross section is of quadratic order in these coefficients. In this work, we determine this dependence from three coupling settings and extend the benchmark results to the full $(\cW,\cB)$ plane.
\item Across the ALP mass range of 8 to 100~GeV, the quark pair from the decay evolves from a single collimated jet to two well-separated jets. We reconstruct every event in both ways and apply the flavour tagging to the jets or to the subjets. For every mass point, energy and selection, we then use the reconstruction with the larger expected reach.
\item We perform the analysis with both a cut-based selection and a multivariate analysis using a boosted decision tree (BDT) that combines the kinematic variables with the flavour-tagging scores. We also study how an uncertainty on the background normalisation affects the reach.
\item We propose ratios of flavour-tagged signals as a test of mass-proportional ALP-quark couplings. In these ratios, the production couplings, $f_a$ and the integrated luminosity cancel. We parametrise the effective couplings as $g_q\propto m_q^n$, estimate the precision on $n$ from $b$- and $c$-jet tagging, and bound the ratio of the strange to the bottom coupling with $s$-jet tagging.
\end{itemize}

We organise the paper as follows. In section~\ref{sec:framework}, we introduce the effective Lagrangian of the ALP and its decay channels. We then present the collider set-up, the benchmark scenarios and the ALP production processes at the FCC-ee in section~\ref{sec:production}. In section~\ref{sec:analysis}, we describe the event generation, the reconstruction of the ALP candidate and the jet-flavour tagging.  We analyse the $\gamma a$ and $Za$ channels in section~\ref{sec:channels}. In section~\ref{sec:results}, we derive the reach in $\fa$ and in the ALP-quark couplings. We also constrain the electroweak couplings, test whether the ALP-quark couplings scale with the quark masses, and compare our projections with existing constraints. We summarise our findings in section~\ref{sec:summary}. In appendices~\ref{app:cuts} and~\ref{app:bdt}, we discuss the details of the cut-based selection method and multivariate analysis, respectively. In appendix~\ref{app:eea}, we present the analysis of neutral-boson fusion channel.

\section{Theoretical framework}
\label{sec:framework}

In this section, we set up the framework of our analysis. We first introduce the effective Lagrangian of the ALP and state the assumptions under which we use it. We then discuss the decay channels that are open in the ALP mass range up to 100 GeV and summarise how the parameters of the Lagrangian enter the signal.

\subsection{The ALP effective Lagrangian}
\label{sec:lagrangian}

We consider an ALP $a$ that is a CP-odd scalar and a singlet under the SM gauge group, with mass $m_a$ and decay constant $\fa\gg v$, where $v$ is the electroweak scale. We assume that the Higgs boson observed at the LHC belongs to an $SU(2)_L$ doublet $\Phi$, so that the electroweak symmetry is linearly realised.\footnote{If the electroweak symmetry is realised non-linearly, further operators enter at leading order, for instance one that couples the ALP to a $Z$ boson and a Higgs boson, and the collider signatures change accordingly~\cite{Brivio}.} The interactions of the ALP with the SM fields then start at dimension-five. At this order, the most general Lagrangian that respects the SM gauge symmetry and the shift symmetry is given by~\cite{Brivio,Georgi}:
\begin{equation}
\mathcal{L}_{\rm eff}=\mathcal{L}_{\rm SM}+\frac12\,\partial_\mu a\,\partial^\mu a-\frac12\,m_a^2a^2
+\cG\,\mathcal{O}_{\tilde G}+\cW\,\mathcal{O}_{\tilde W}+\cB\,\mathcal{O}_{\tilde B}
+\frac{\partial^\mu a}{\fa}\sum_\psi\bar\psi\gamma_\mu X_\psi\psi ,
\label{eq:lagrangian}
\end{equation}
with the bosonic operators
\begin{equation}
\mathcal{O}_{\tilde G}=-\frac{a}{\fa}\,G^A_{\mu\nu}\tilde G^{A\,\mu\nu},\qquad
\mathcal{O}_{\tilde W}=-\frac{a}{\fa}\,W^i_{\mu\nu}\tilde W^{i\,\mu\nu},\qquad
\mathcal{O}_{\tilde B}=-\frac{a}{\fa}\,B_{\mu\nu}\tilde B^{\mu\nu}.
\label{eq:operators}
\end{equation}
Here, $G_{\mu\nu}$, $W_{\mu\nu}$ and $B_{\mu\nu}$ are the field strengths of $SU(3)_c$, $SU(2)_L$ and $U(1)_Y$, and $\tilde X^{\mu\nu}\equiv\frac12\epsilon^{\mu\nu\rho\sigma}X_{\rho\sigma}$, with $\epsilon^{0123}=1$, are the dual field strengths. The sum runs over the chiral fermion multiplets $\psi=Q_L,u_R,d_R,L_L,e_R$, and the $X_\psi$ are hermitian matrices in flavour space. Apart from the mass term, Eqn.~\eqref{eq:lagrangian} is invariant under the shift $a\to a+{\rm constant}$, as expected for a pseudo-Goldstone boson. We treat $m_a$ as a free parameter.

One further operator of dimension-five exists, $\mathcal{O}_{a\Phi}=i(\Phi^\dagger\overleftrightarrow{D}_{\!\mu}\Phi)\,\partial^\mu a/\fa$, which couples the ALP to the Higgs current. It is redundant, since the field redefinition $\Phi\to e^{ic_{a\Phi}a/\fa}\,\Phi$ trades it for fermionic couplings that Eqn.~\eqref{eq:lagrangian} already contains~\cite{Brivio,Georgi}. These couplings are flavour blind, and they have equal magnitude and opposite sign for up-type and down-type fermions.

After electroweak symmetry breaking, $\mathcal{O}_{\tilde W}$ and $\mathcal{O}_{\tilde B}$ generate the couplings of the ALP to the electroweak gauge bosons,
\begin{equation}
\mathcal{L}_{\rm eff}\supset-\frac{\gagg}{4}\,a\,F_{\mu\nu}\tilde F^{\mu\nu}
-\frac{\gagZ}{4}\,a\,F_{\mu\nu}\tilde Z^{\mu\nu}-\frac{\gaZZ}{4}\,a\,Z_{\mu\nu}\tilde Z^{\mu\nu}
-\frac{\gaWW}{2}\,a\,W^+_{\mu\nu}\tilde W^{-\mu\nu},
\label{eq:gaugecouplings}
\end{equation}
with
\begin{equation}
\begin{aligned}
\gagg&=\frac{4}{\fa}\left(s_w^2\,\cW+c_w^2\,\cB\right), &\qquad
\gagZ&=\frac{8}{\fa}\,s_wc_w\left(\cW-\cB\right),\\
\gaZZ&=\frac{4}{\fa}\left(c_w^2\,\cW+s_w^2\,\cB\right), &\qquad
\gaWW&=\frac{4}{\fa}\,\cW .
\end{aligned}
\label{eq:couplings}
\end{equation}
Here, $s_w$ and $c_w$ denote the sine and cosine of the weak mixing angle. The coupling to $W$ bosons does not enter the processes that we study. Two Wilson coefficients $\cB$ and $\cW$ thus, determine the three neutral couplings, and the three production processes of section~\ref{sec:production} probe them in different combinations.

In the fermion sector, we make two simplifying assumptions. The couplings conserve CP, and they are diagonal in the mass basis, i.e. the ALP does not introduce a flavour structure of its own~\cite{Esser}. The flavour-diagonal vector currents are then conserved and do not contribute, so that the quark couplings of the ALP are axial,
\begin{equation}
\mathcal{L}_{\rm eff}\supset\sum_q\frac{c_q}{2}\,\frac{\partial_\mu a}{\fa}\,\bar q\gamma^\mu\gamma_5q ,\qquad
c_q\equiv\left(X_{q_R}\right)_{qq}-\left(X_{Q_L}\right)_{qq}.
\label{eq:axial}
\end{equation}
We retain the three coefficients that govern the hadronic decays studied here, $c_b$, $c_c$ and $c_s$. We set the couplings to the top, up and down quarks and to the leptons to zero. The decay $a\to t\bar t$ is kinematically closed, and $t\bar ta$ production, open only at $\sqrt{s}=365$~GeV, has a negligible rate. 
Using the equations of motion, we have the derivative coupling of Eqn.~\eqref{eq:axial} as~\cite{Bauer2017}:
\begin{equation}
\frac{c_q}{2}\,\frac{\partial_\mu a}{\fa}\,\bar q\gamma^\mu\gamma_5q
=-\,i\,c_q\,\frac{m_q}{\fa}\,a\,\bar q\gamma_5q+(\text{anomaly terms}).
\label{eq:eom}
\end{equation}
The first term on the right-hand side is a pseudoscalar Yukawa coupling of effective strength $g_q\equiv c_qm_q/f_a$. Eqn.~\ref{eq:eom} has three consequences for our analysis. First, every tree-level amplitude in which the ALP couples to a fermion is proportional to the mass of that fermion. In $\ee$ collisions, the coupling of the ALP to the initial state is therefore negligible, and its radiation off a final-state quark is small compared with $\gamma a$ and $Za$ production for comparable Wilson coefficients. The quark couplings manifest themselves in the decays of the ALP, not in its production. Second, coefficients of equal magnitude, $|c_b|=|c_c|=|c_s|$, correspond to effective couplings $g_q$ that are proportional to the quark masses. The operator $\mathcal{O}_{a\Phi}$ generates precisely this pattern. 
Third, the anomaly terms shift the coefficients of the bosonic operators at one loop in going from the derivative form to the chirality-flipping form of the couplings.

\subsection{Partial widths and decay modes of the ALP}
\label{sec:decays}

With the Lagrangian set up, we turn to the decays of the ALP, which carry the information on its quark couplings~\footnote{The decays depend only on the Lagrangian and not on the collider, so that we discuss them before the production of the ALP. In section~\ref{sec:production}, we then describe the production processes of Eqn.~\eqref{eq:processes} at the FCC-ee and define the benchmark scenarios.}. In the mass range of this study, $m_a\le100$~GeV, the ALP of Eqn.~\eqref{eq:lagrangian} decays at tree level into $\bb$, $\cc$ and $\sbs$ pairs, into two photons and for $m_a > M_Z$, into $Z\gamma$. The decays into $W^+W^-$, $ZZ$ and $t\bar t$ are kinematically closed. We set $\cG=0$, so that the decay into gluons arises only at one loop. In our event samples, the ALP decays through the tree-level two-body modes only. Their partial widths are given by~\cite{Review,Bauer2017,Djouadi}:
\begin{align}
\Gamma(a\to\qq)&=\frac{N_c\,m_a}{8\pi}\left(\frac{c_q\,\mbar_q}{\fa}\right)^{\!2}\beta_q\left(1+\Delta_{\rm QCD}\right),
\qquad \beta_q=\sqrt{1-\frac{4m_q^2}{m_a^2}}, \label{eq:gammaqq}\\
\Gamma(a\to\gamma\gamma)&=\frac{m_a^3}{64\pi}\,\gagg^2,\qquad
\Gamma(a\to Z\gamma)=\frac{m_a^3}{128\pi}\,\gagZ^2\left(1-\frac{M_Z^2}{m_a^2}\right)^{\!3}, \label{eq:gammagg}
\end{align}
with $N_c=3$ and the pole mass $m_q$ in the threshold factor $\beta_q$. As for a CP-odd Higgs boson, the running mass $\mbar_q\equiv\mbar_q(m_a)$ in the $\overline{\rm MS}$ scheme absorbs the large logarithms of the QCD corrections, and $\Delta_{\rm QCD}=\frac{17}{3}\,\alpha_s(m_a)/\pi$ at next-to-leading order~\cite{Djouadi}. Unless stated otherwise, we use leading-order widths with the fixed masses $m_b=4.7$~GeV, $m_c=1.27$~GeV and $m_s=0.101$~GeV.

The fermionic and bosonic widths scale differently with the ALP mass. The former grow linearly with $m_a$ and carry the factor $\mbar_q^2$, whereas the latter grow like $m_a^3$. For the two leading modes we find:
\begin{equation}
\frac{\Gamma(a\to\gamma\gamma)}{\Gamma(a\to\bb)}\simeq\frac23\,r_\gamma^2\,
\frac{m_a^2}{\mbar_b^2\,\beta_b\left(1+\Delta_{\rm QCD}\right)},\qquad
r_\gamma\equiv\frac{c_{\gamma\gamma}}{c_b},\qquad c_{\gamma\gamma}\equiv s_w^2\,\cW+c_w^2\,\cB ,
\label{eq:rgamma}
\end{equation}
so that, with the QCD corrections included, the two widths are equal for $|r_\gamma|\simeq0.3$ at $m_a=12$~GeV and for $|r_\gamma|\simeq0.04$ at $m_a=100$~GeV. Unless the gauge couplings are loop suppressed, the diphoton mode therefore competes with the quark modes, increasingly so for heavier ALPs. Along the photophobic direction, $r_\gamma=0$. Below the $Z\gamma$ threshold, the quark modes are then the only tree-level two-body decays. Few comments are in order. First, the ALP can decay through an off-shell $Z$ boson, $a\to\gamma Z^*\to\gamma f\bar f$. For a photophobic ALP with $\cW=c_q$, this mode amounts to less than 0.5\% of $\Gamma(a\to\bb)$ and less than 10\% of $\Gamma(a\to\cc)$ for $m_a\le50$~GeV, but it exceeds $\Gamma(a\to\sbs)$ above $m_a\simeq35$~GeV~\cite{Craig}. Second, quark loops and the anomaly terms of Eqn.~\eqref{eq:eom} induce couplings to photons and gluons~\cite{Bauer2017}. The induced coupling to photons shifts $\gagg\fa$ by at most $3\times10^{-3}c_q$ and is negligible. The induced coupling to gluons depends on the form of the quark couplings for which we set $\cG=0$. We set it to zero for the chirality-flipping form, the first term of Eqn.~\eqref{eq:eom}, as in our event samples, and $\Gamma(a\to gg)$ then stays below 2\% of the quark width. With $\cG=0$ in the derivative form of Eqn.~\eqref{eq:lagrangian} instead, $\Gamma(a\to gg)$ would reach 16\% of $\Gamma(a\to\bb)$ at $m_a=100$~GeV, exceed $\Gamma(a\to\cc)$ above $m_a\simeq55$~GeV and dominate the width of an ALP that couples only to strange quarks. Third, a coupling to $\tau$ leptons, which we do not include, would open the decay $a\to\tau^+\tau^-$. For $c_\tau=c_b$, its width is about 10\% of $\Gamma(a\to\bb)$, and it would lower the quark branching ratios accordingly.
 
The ALP decays promptly in the parameter region of interest. Even if a single quark mode makes up the total width, the mean decay length in $\ee\to\gamma a$ stays below a millimetre for $c_b/\fa\gtrsim5\times10^{-4}\TeVinv$, $c_c/\fa\gtrsim3\times10^{-3}\TeVinv$ and $c_s/\fa\gtrsim3\times10^{-2}\TeVinv$ over the mass and energy range of this study. We therefore do not consider displaced decays.

\subsection{Parameter dependence of the ALP signal}
\label{sec:parameters}

We now examine how the parameters of the Lagrangian enter the signal rate through the production and the decay of the ALP. The total width of the ALP is very small compared with its mass, $\Gamma_a/m_a<10^{-3}$ for Wilson coefficients $|c_i|/\fa\le1\TeVinv$ throughout our mass range, so that the narrow-width approximation applies and the signal rates factorise,
\begin{equation}
\sigma(\ee\to Xa\to X\qq)=\sigma(\ee\to Xa)\times\BR(a\to\qq),\qquad X=\gamma,\,Z,\,\ee,\qquad q=b,c,s.
\label{eq:nwa}
\end{equation}
The signal, thus, depends on the ALP mass and on the Wilson coefficients in units of the decay constant, $\cW/\fa$, $\cB/\fa$ and $c_q/\fa$. 
The production cross sections depend only on $\cW/\fa$ and $\cB/\fa$. The branching ratios depend only on ratios of Wilson coefficients, and the decay constant drops out. The absolute size of the couplings determines the total width, which plays no role as long as the ALP decays promptly.
Two limiting cases illustrate the consequences of this separation. If the quark modes dominate the total width, as for gauge couplings of loop size or for a photophobic ALP, the branching ratios depend only on ratios of the quark coefficients, and the signal rates measure the gauge couplings $\cW/\fa$ and $\cB/\fa$. If the bosonic modes dominate instead, $\BR(a\to\qq)$ scales like the ratio of $c_q^2$ to the squared gauge couplings. A common rescaling of $\cW$ and $\cB$ then cancels between production and decay, and the signal rates measure $c_q/\fa$, with a residual dependence on the gauge couplings only through $\cB/\cW$. Such an interplay between production and decay is characteristic of searches for promptly decaying ALPs~\cite{BrivioPair}.
In both cases, ratios of the quark channels isolate the flavour structure of the couplings. For two flavours $q,q'\in\{b,c,s\}$, they measure
\begin{equation}
R_{qq'}\equiv\frac{\Gamma(a\to\qq)}{\Gamma(a\to q'\bar q')}
=\left(\frac{c_q\,\mbar_q}{c_{q'}\,\mbar_{q'}}\right)^{\!2}\frac{\beta_q}{\beta_{q'}} ,
\label{eq:ratio}
\end{equation}
in which $\fa$, the gauge couplings, the total width and the flavour-universal QCD correction cancel.

\section{ALP production in electron-positron collisions}
\label{sec:production}
In this section, we describe the collider set-up and the benchmark choices of the electroweak couplings, compare its production rates in the possible production modes and discuss the decays of the ALP at the benchmarks. We then present the signal processes that we analyse and show how their rates depend on the electroweak couplings away from the benchmarks.
\begin{table}[!tbp]
\centering
\renewcommand{\arraystretch}{1.3}
\setlength{\tabcolsep}{9.75pt}
\begin{tabular}{|c|l|c|c|}
\hline\hline
$\sqs$ [GeV] & FCC-ee stage & $\mathcal{L}$ [ab$^{-1}$] & $|P_Z(s)|^2$ \\
\hline \hline
94  & $Z$ pole, upper off-peak point & 40   & 242 \\
163 & $WW$ threshold, upper point    & 9.6  & 2.1 \\
240 & $ZH$ cross-section maximum     & 10.8 & 1.4 \\
365 & above the $t\bar t$ threshold  & 2.7  & 1.1 \\
\hline \hline
\end{tabular}
\caption{Centre-of-mass energies and integrated luminosities assumed in this study, from the baseline FCC-ee operation model with four interaction points~\cite{FCCFSR2}. The last column gives the resonant factor $|P_Z(s)|^2$ of the $Z$-exchange terms in the $\gamma a$ and $Za$ cross sections  of Eqns.~\eqref{eq:sigmagamma} and \eqref{eq:sigmaZ}.}
\label{tab:collider}
\end{table}
We consider the FCC-ee at $\sqs=[94,\,163,\,240,\,365]$~GeV, with integrated luminosities $\mathcal{L}=[40,\,9.6,\,10.8,\,2.7]\abinv$, respectively,  as summarised in Table~\ref{tab:collider}~\cite{FCCFSR2}.\footnote{The nominal scan points lie at 94.3 and 162.5~GeV~\cite{FCCFSR2}. We do not consider the other points of the $Z$-pole and $WW$-threshold scans. Including the 125~ab$^{-1}$ at the $Z$ peak would further improve the reach, so that our projections are conservative.} 

As mentioned earlier, the production rates depend on the two Wilson coefficients $\cW$ and $\cB$. We fix $\cW=1$ and choose two values of $\cB$ that lead to qualitatively different coupling patterns.
\begin{itemize}\setlength{\itemsep}{0pt}
\item BP1 has $(\cW,\cB)=(1,0)$. The ALP couples to the $SU(2)_L$ field strength only. All three neutral couplings of Eqn.~\eqref{eq:couplings} are present, with the values $(\gagg,\gagZ,\gaZZ)=(0.935,\,3.385,\,3.065)\TeVinv$ for $\fa=1$~TeV.
\item BP2 has $(\cW,\cB)=(1,-\tan^2\theta_w)=(1,-0.305)$. For this case, $g_{a\gamma\gamma}=0$, i.e., the coupling to two photons vanishes. Hence, it defines the photophobic ALP scenario. The effective couplings are $(\gagg,\gagZ,\gaZZ)=(0,\,4.418,\,2.780)\TeVinv$.
\end{itemize}
The two benchmarks illustrate the two limiting cases discussed in the previous section. At BP1, $r_\gamma=s_w^2\simeq0.23$ for $c_b=1$. The decay $a\to\gamma\gamma$ then competes with the quark modes at all masses, and the hadronic signal rate carries information on the quark couplings. At BP2, $r_\gamma=0$. Below the $Z\gamma$ threshold, the ALP then decays only into quarks, and the signal rate equals the production rate, which measures the gauge couplings. The benchmarks are also complementary with respect to  searches for $a\to \gamma \gamma$. The three-photon and light-by-light searches~\cite{Jaeckel,CMSLbL} and the three-photon projections for the FCC-ee~\cite{Bauer2018,Polesello} depend on $\gagg$, which vanishes at BP2. The couplings $\gagZ$ and $\gaZZ$ are non-zero at both benchmarks, so that the ALP can be produced in association with a photon, a $Z$ boson or an $\ee$ pair. At BP2, $\gamma a$ production proceeds through $Z$ exchange alone.
\subsection{Production cross sections}
\label{sec:rates}

\begin{figure}[!tbp]
\centering
\includegraphics[width=0.9\textwidth]{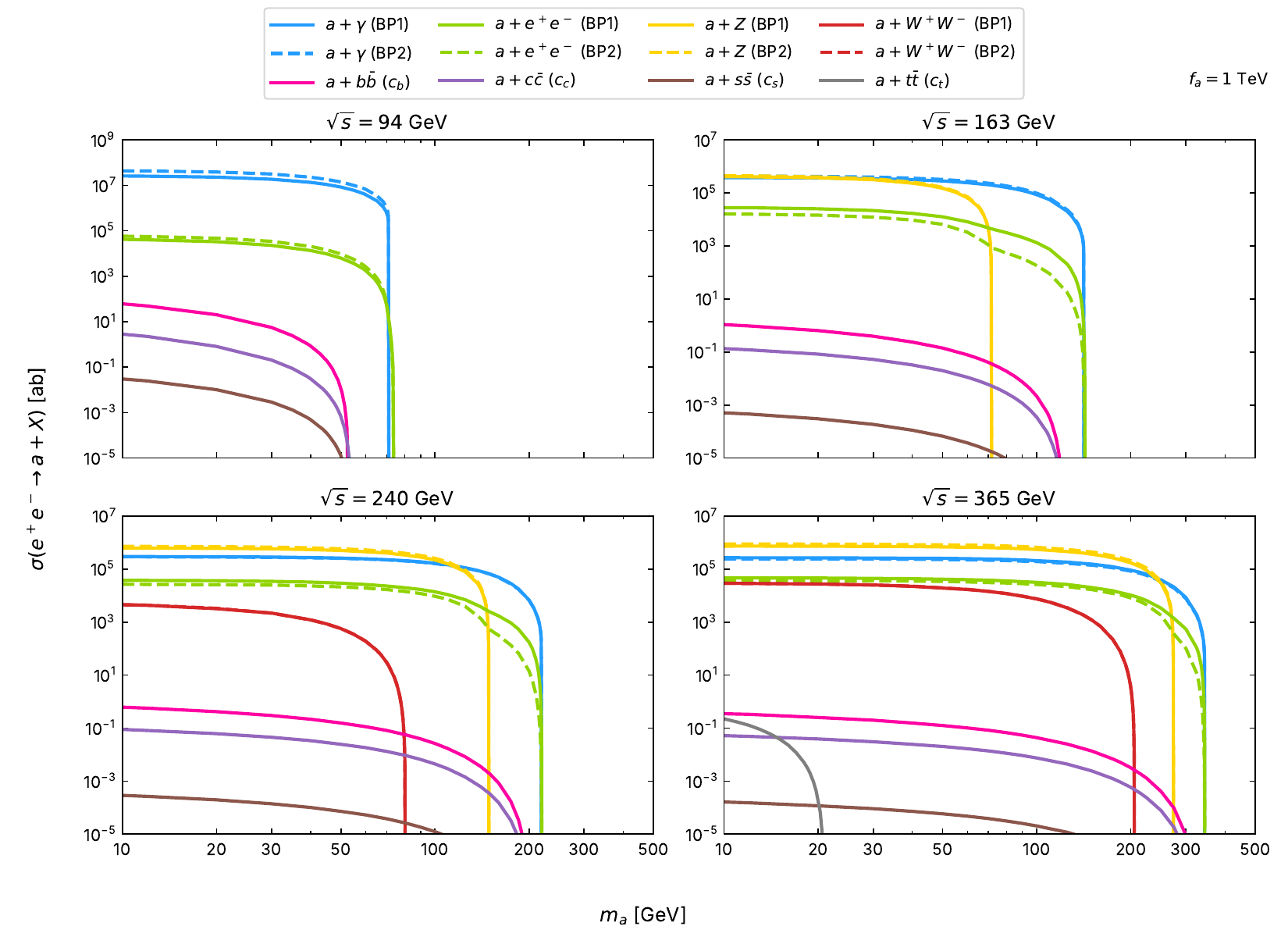}
\caption{Production cross sections $\sigma(\ee\to a+X)$ in ab as functions of the ALP mass at $\sqs=94$, 163, 240 and
365~GeV, for $\fa=1$~TeV. The ALP is produced in association with a photon (blue), an $\ee$ pair (green), a $Z$ boson
(yellow) or a $W^+W^-$ pair (red), for BP1 (solid) and BP2 (dashed). The curves $a+\bb$ (magenta), $a+\cc$ (purple),
$a+\sbs$ (brown) and $a+t\bar t$ (grey) show the production in association with a quark pair through the quark
coupling alone, with $c_q=1$ for one flavour at a time and $\cW=\cB=0$. All cross sections scale as $1/\fa^2$.}
\label{fig:xsec}
\end{figure}

In Fig.~\ref{fig:xsec}, we present the cross sections of the possible production modes as functions of the ALP mass at the four collision energies, for the two benchmarks.\footnote{We impose minimal generation-level cuts in {\tt{MadGraph5\_aMC@NLO}}~\cite{Alwall:2014hca} to compute these cross sections at leading order. We require $p_T^\gamma>20$~GeV and $|\eta_\gamma|<2.5$ for $a+\gamma$. For $a+\ee$, which includes all diagrams and hence $Z(\to\ee)\,a$, we require $p_T^e>10$~GeV, $|\eta_e|<2.5$ and $\Delta R(e^+,e^-)>0.4$. For $a+\qq$, we require $p_T^q>20$~GeV, $|\eta_q|<5$ and $\Delta R(q,\bar q)>0.4$. We apply no requirements for $a+Z$, $a+W^+W^-$ and $a+t\bar t$.} Production in association with a photon ($\gamma a$) is the dominant mode at $\sqs=94$~GeV, where the $s$-channel $Z$ boson is almost on-shell. For $m_a=12$~GeV, we obtain 25 (42)~pb at BP1 (BP2), compared with 0.37 (0.42)~pb at 163~GeV, 0.29 (0.28)~pb at 240~GeV and 0.26 (0.24)~pb at 365~GeV. Near the pole, $Z$ exchange dominates the rate. The ratio of the two benchmarks, 1.69, then agrees with the ratio of the squared couplings, $(4.418/3.385)^2=1.70$. Above the pole, the $\gamma a$ cross section depends only weakly on $\sqs$.

Production in association with a $Z$ boson opens at $\sqs=M_Z+m_a$. For $m_a=12$~GeV, its cross section is similar to that of $\gamma a$ production at 163~GeV and exceeds it by factors of 2.1 (2.5) and 2.8 (3.7) at 240 and 365~GeV. The leptonic branching ratio of the $Z$ boson nevertheless brings the rate of the $\Zlla$ channel well below the $\gamma a$ rate, to 26 (29), 40 (47) and 48 (58)~fb at 163, 240 and 365~GeV for BP1 (BP2). The $a+\ee$ cross section lies about one order of magnitude below that of $\gamma a$ above the $Z$ pole and almost three orders of magnitude below it at 94~GeV. For this process, Fig.~\ref{fig:xsec} includes the contributions from all $s$- and $t$-channel diagrams. The contribution of $\ee\to Z(\to\ee)\,a$ is visible as a change of slope at $m_a=\sqs-M_Z$. Production in association with a $W^+W^-$ pair opens at 240~GeV and stays below $\gamma a$ production by about two orders of magnitude there and by one order of magnitude at 365~GeV. The radiation of the ALP off a quark pair, $\ee\to\qq a$, through the quark coupling alone stays more than five orders of magnitude below the $\gamma a$ cross section at all energies for $c_q=\cW=1$. For Wilson coefficients of comparable size, the quark couplings therefore leave their imprints on the decays of the ALP and not on its production.

Fig.~\ref{fig:xsec} thus motivates the production modes of this study. We consider production in association with a photon, a leptonically decaying $Z$ boson and an $\ee$ pair. Among these channels, $\gamma a$ has the largest rate at each energy. With the luminosities of Table~\ref{tab:collider}, these rates correspond to large event samples. For $\fa=1$~TeV, $m_a=12$~GeV and $c_b=1$ at BP1, the process $\ee\to\gamma a$ with $a\to\bb$ yields $7.2\times10^8$ events at 94~GeV and $2.3\times10^6$ events at 240~GeV before any selection.

\subsection{Decays of the ALP at the benchmarks}
\label{sec:bpdecays}

\begin{table}[!tbp]
\centering
\renewcommand{\arraystretch}{1.25}
\setlength{\tabcolsep}{9pt}
\begin{tabular}{|c|c|c|c|c|c|}
\hline \hline
Benchmark & $m_a$ [GeV] & $(\cW,\cB)$ & $\BR(a\to\bb)$ & $\BR(a\to\cc)$ & $\BR(a\to\sbs)$ \\
\hline \hline
\multirow{4}{*}{BP1} & 12  & \multirow{4}{*}{$(1,\,0)$} & 0.724 & 0.231  & $1.9\times10^{-3}$ \\
                     & 30  &                            & 0.390 & 0.047  & $3.1\times10^{-4}$ \\
                     & 50  &                            & 0.192 & 0.017  & $1.1\times10^{-4}$ \\
                     & 100 &                            & 0.055 & 0.0043 & $2.7\times10^{-5}$ \\
\hline
\multirow{4}{*}{BP2} & 12  & \multirow{4}{*}{$(1,\,-0.305)$} & 1 & 1 & 1 \\
                     & 30  &                                 & 1 & 1 & 1 \\
                     & 50  &                                 & 1 & 1 & 1 \\
                     & 100 &                                 & 0.531 & 0.077 & $5.2\times10^{-4}$ \\
\hline \hline
\end{tabular}
\caption{Benchmark points of this study, evaluated for $m_a\in[12,30,50,100]$~GeV. The third column gives the Wilson coefficients of the ALP couplings to the electroweak gauge bosons, and the remaining columns the tree-level two-body branching ratios of the ALP into $\bb$, $\cc$ and $\sbs$. Each branching ratio is computed with the coupling to that quark set to one and all other fermion couplings set to zero, as in our event samples, with $m_b=4.7$~GeV, $m_c=1.27$~GeV and $m_s=0.101$~GeV in the widths. The remainder of the width is $a\to\gamma\gamma$ and, for $m_a>M_Z$, $a\to Z\gamma$. The three-body decay $a\to\gamma Z^*\to\gamma f\bar f$ is not included. The branching ratios do not depend on $\fa$.}
\label{tab:bp}
\end{table}

\begin{figure}[!tbp]
\centering
\includegraphics[width=0.85\textwidth]{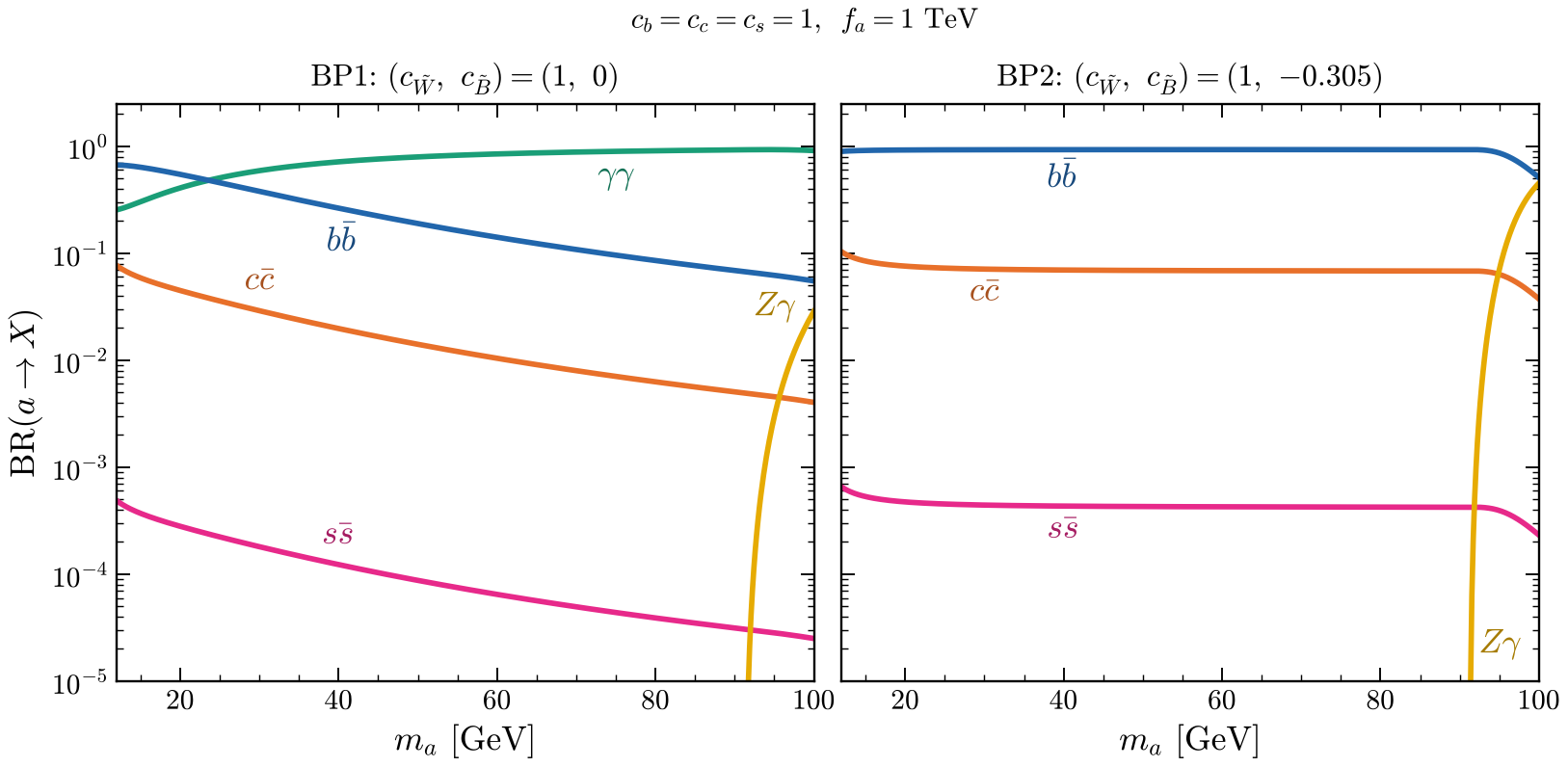}
\caption{Branching ratios of the ALP into $\gamma\gamma$ (green), $Z\gamma$ (yellow), $\bb$ (blue), $\cc$ (orange) and $\sbs$ (pink) as functions of $m_a$, for $c_b=c_c=c_s=1$, at BP1 (left) and BP2 (right). At BP2, the coupling of the ALP to two photons vanishes. 
The mode $a\to Z\gamma$ is the two-body decay, which opens at $m_a=M_Z$.}
\label{fig:br}
\end{figure}

We evaluate the decay pattern at the two chosen benchmarks at leading order. With one quark coefficient turned on at a time, we obtain the branching ratios summarised in Table~\ref{tab:bp}, for the four ALP masses of our analysis. In Fig.~\ref{fig:br}, we show the branching ratios when all three quark coefficients are equal to one. At BP1, the diphoton mode competes at all masses. With a single quark coefficient, $\BR(a\to\bb)$ decreases from 0.72 at $m_a=12$~GeV to 0.06 at 100~GeV, and $\BR(a\to\cc)$ from 0.23 to 0.004, because $\Gamma(a\to\gamma\gamma)/\Gamma(a\to\qq)$ grows like $m_a^2$. At BP2, the quark mode makes up the entire width below the $Z\gamma$ threshold. At $m_a=100$~GeV, the decay $a\to Z\gamma$ is open, with $\Gamma(a\to Z\gamma)/\Gamma(a\to\bb)=0.88$ for $c_b=1$, and lowers $\BR(a\to\bb)$ to 0.53 and $\BR(a\to\cc)$ to 0.08.\footnote{These values use the two-body width of Eqn.~\eqref{eq:gammagg}. The finite width of the $Z$ boson enhances $\Gamma(a\to Z\gamma)$ just above the threshold and would lower $\BR(a\to\bb)$ at BP2 from 0.53 to about 0.42.}

With all three quark coefficients equal to one, $\BR(a\to\gamma\gamma)$ at BP1 rises from 0.26 at $m_a=12$~GeV to 0.91 at 100~GeV, while $\BR(a\to\bb)$ falls from 0.67 to 0.055, and the two are equal at $m_a\simeq24$~GeV. We find $\Gamma(a\to\cc)/\Gamma(a\to\bb)\simeq(m_c/m_b)^2\simeq0.073$ for $m_a\gg2m_b$, enhanced to 0.11 at $m_a=12$~GeV by the threshold factor of the $b$ quark, and $\Gamma(a\to\sbs)/\Gamma(a\to\bb)\simeq4.6\times10^{-4}$.

These patterns fix the decays that we study. The decays into bottom and charm quarks carry most of the hadronic width for couplings of comparable size, and jet-flavour tagging separates them. We add the decay into strange quarks as well. The factor $(m_s/m_b)^2$ suppresses its rate for mass-proportional couplings, so that an observable $a\to\sbs$ signal would indicate a deviation from mass-proportional couplings. We next discuss the signal processes of the ALP.

\subsection{ALP signal processes}
\label{sec:signal}

\begin{figure}[!b]
\centering
\begin{tabular}{ccc}
\includegraphics[width=0.32\textwidth]{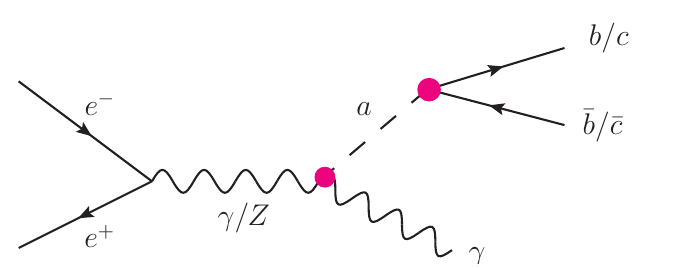} &
\includegraphics[width=0.32\textwidth]{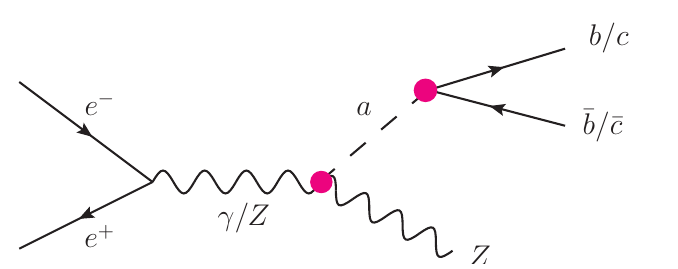} &
\includegraphics[width=0.215\textwidth]{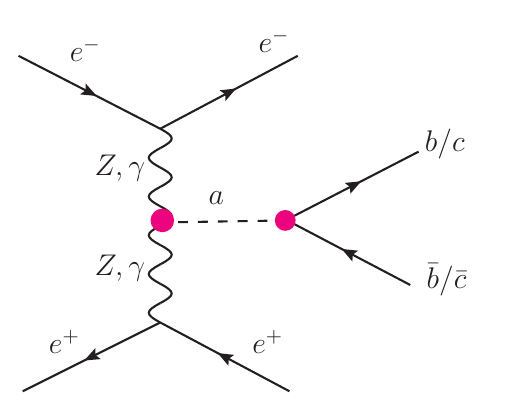} \\
\sublab{(a)} & \sublab{(b)} & \sublab{(c)}
\end{tabular}
\caption{Representative Feynman diagrams for the production of the ALP at the FCC-ee, followed by its decay into a quark pair. (a) shows $\ee\to\gamma^*/Z^*\to\gamma a$. (b) shows $\ee\to\gamma^*/Z^*\to Za$, for which we select the decays $Z\to\ell^+\ell^-$ ($\ell=e,\mu$). (c) shows $\ee\to\ee a$ through the fusion of two neutral gauge bosons ($\gamma\gamma$, $\gamma Z$, $ZZ$). The dots denote the insertions of the ALP couplings to the electroweak gauge bosons, $\gagg$, $\gagZ$ and $\gaZZ$, and to the quarks, $c_q$. We draw the diagrams for $a\to\bb$ and $a\to\cc$, and the decay $a\to\sbs$ proceeds in the same way.}
\label{fig:diagrams}
\end{figure}

The signal processes of this study, as mentioned in Eqn.~\eqref{eq:processes}, are the three production modes followed by the hadronic decays of the ALP. In Fig.~\ref{fig:diagrams}, we show the representative diagrams. In each of them, the ALP emerges from a vertex with two neutral gauge bosons and decays into a quark pair through its quark couplings.

In Fig.~\ref{fig:diagrams}\,(a), an $s$-channel photon or $Z$ boson produces the final-state photon and the ALP through $\gagg$ and $\gagZ$, respectively. At leading order, the cross section is given by~\cite{Bauer2017,Bauer2018}:
\begin{equation}
\sigma(\ee\to\gamma a)=\frac{\alpha}{24}\left(1-\frac{m_a^2}{s}\right)^{\!3}\left[\gagg^2
+\frac{g_V^2+g_A^2}{16\,s_w^2c_w^2}\,\big|P_Z(s)\big|^2\,\gagZ^2
-\frac{g_V}{2\,s_wc_w}\,{\rm Re}\,P_Z(s)\;\gagg\,\gagZ\right],
\label{eq:sigmagamma}
\end{equation}
where $P_Z(s)=s/(s-M_Z^2+iM_Z\Gamma_Z)$, and $g_V=-\frac12+2s_w^2$ and $g_A=-\frac12$ are the vector and axial couplings of the electron to the $Z$ boson. Eqn.~\eqref{eq:sigmagamma} explains the pattern of Fig.~\ref{fig:xsec}. The photon-exchange term does not depend on $\sqs$ apart from the phase-space factor, as expected for a dimension-five interaction. The $Z$-exchange term carries the resonant factor $|P_Z|^2$ listed in Table~\ref{tab:collider}, so that close to the $Z$ pole the rate measures $\gagZ$, whereas at the higher energies both exchanges contribute. The interference term is small, since it is proportional to the vector coupling of the electron, $g_V\simeq-0.03$. The angular distribution of the photon follows $(1+\cos^2\theta_\gamma)$ for any combination of the two couplings, and the photon is monochromatic,
\begin{equation}
E_\gamma=\frac{s-m_a^2}{2\sqs},
\label{eq:egamma}
\end{equation}
so that a measurement of its energy determines $m_a$, irrespective of how the ALP decays.

In Fig.~\ref{fig:diagrams}\,(b), the corresponding vertices involve $\gagZ$ for photon exchange and $\gaZZ$ for $Z$ exchange, and the cross section is given by~\cite{Bauer2018}:
\begin{equation}
\sigma(\ee\to Za)=\frac{\alpha}{24}\,\lambda^{3/2}(x_a,x_Z)\left[\frac{\gagZ^2}{4}
+\frac{g_V^2+g_A^2}{4\,s_w^2c_w^2}\,\big|P_Z(s)\big|^2\,\gaZZ^2
-\frac{g_V}{2\,s_wc_w}\,{\rm Re}\,P_Z(s)\;\gagZ\,\gaZZ\right],
\label{eq:sigmaZ}
\end{equation}
with $x_i=m_i^2/s$ and $\lambda(x,y)=(1-x-y)^2-4xy$. With an on-shell $Z$ boson, this mode is open at 163~GeV for $m_a<72$~GeV and at the two higher energies for all masses we consider. At $\sqs=94$~GeV, the $Z$ boson is off-shell. We select the decays $Z\to\ell^+\ell^-$ with $\ell=e,\mu$, whose combined branching ratio is 6.7\%~\cite{PDG}. The lepton pair provides a clean signature, and the mass that recoils against it is given by:
\begin{equation}
\Mrec^2=s-2\sqs\,E_{\ell\ell}+m_{\ell\ell}^2,
\label{eq:mrec}
\end{equation}
where $E_{\ell\ell}$ and $m_{\ell\ell}$ are the energy and the invariant mass of the pair of leptons. It reconstructs $m_a$ independently of the jets. We denote this channel by $\Zlla$. Hadronic $Z$ decays would require the pairing of four jets, and invisible ones give no recoil measurement.

In Fig.~\ref{fig:diagrams}\,(c), the incoming electron and positron each radiate a photon or a $Z$ boson, and the two bosons fuse into the ALP. The amplitude receives contributions from $\gamma\gamma$, $\gamma Z$ and $ZZ$ fusion and thus depends on all three couplings. The photon-fusion component, which is proportional to $\gagg$, dominates unless this coupling is very small. The final state $\ee a$ also arises from the $s$-channel diagrams of Fig.~\ref{fig:diagrams}\,(a) and (b), in which a virtual photon or a $Z$ boson produces an $\ee$ pair. We include all diagrams. We assign the events with $|m_{ee}-M_Z|<15\,\Gamma_Z$ to $Za$ production and all other events to the $e^+e^-a$ channel, so that the two channels do not overlap. We next examine how these cross sections depend on the electroweak couplings.

\subsection{Dependence on the electroweak couplings}
\label{sec:ewdep}

The benchmarks fix the ratio $\cB/\cW$. Each amplitude of Fig.~\ref{fig:diagrams} contains a single insertion of the operators of Eqn.~\eqref{eq:operators} and is therefore linear in $\cW/\fa$ and $\cB/\fa$. All production cross sections are thus quadratic forms in these two coefficients and scale as $1/\fa^2$, so that three coupling settings determine a cross section for arbitrary $(\cW,\cB)$. Besides the two benchmarks (BP1 and BP2), we also checked the rates at $\cB=\cW=1$, for which $\gagZ$ vanishes. We do not use it as a benchmark. The ALP then decays predominantly into two photons, with $\BR(a\to\bb)=12.5\%$ at $m_a=12$~GeV and 0.3\% at 100~GeV for $c_b=1$, so that hadronic final states are not its most sensitive probe.

\begin{figure}[!tbp]
\centering
\begin{minipage}[t]{0.325\textwidth}\centering
\includegraphics[width=\textwidth]{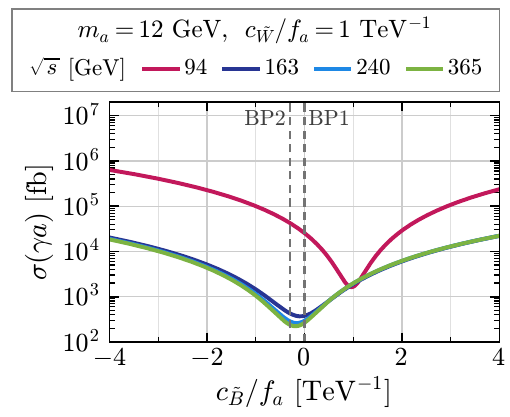}\\ \sublab{(a)}
\end{minipage}\hfill
\begin{minipage}[t]{0.325\textwidth}\centering
\includegraphics[width=\textwidth]{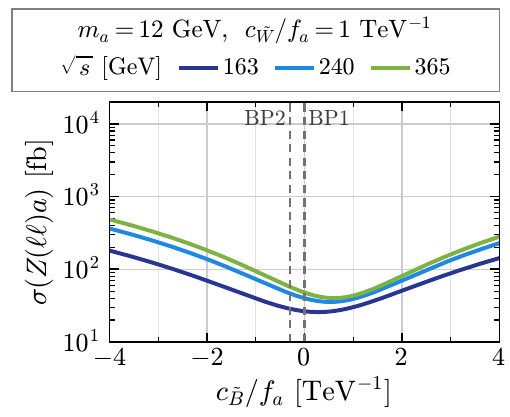}\\ \sublab{(b)}
\end{minipage}\hfill
\begin{minipage}[t]{0.325\textwidth}\centering
\includegraphics[width=\textwidth]{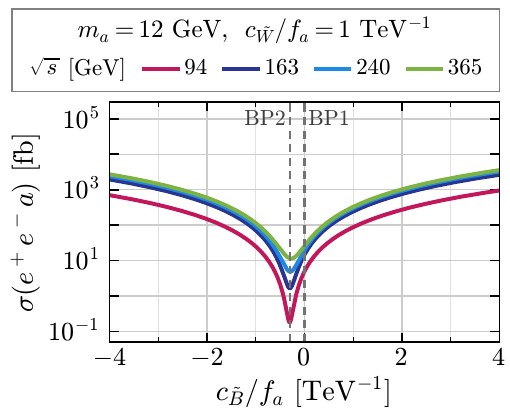}\\ \sublab{(c)}
\end{minipage}
\caption{Leading-order production cross sections as functions of $\cB/\fa$ for $\cW/\fa=1\TeVinv$ and $m_a=12$~GeV, at $\sqs=94$ (crimson red), 163 (dark blue), 240 (light blue) and 365~GeV (green). (a) shows $\ee\to\gamma a$ with $p_T^\gamma>20$~GeV and $|\eta_\gamma|<2.5$. (b) shows $\ee\to Z(\to\ell^+\ell^-)\,a$ with $\ell=e,\mu$, at the three collision energies above the $Z$ pole. (c) shows $\ee\to\ee a$ through neutral-boson fusion, with $p_T^e>10$~GeV, $|\eta_e|<2.5$ and $\Delta R(e^+,e^-)>0.4$. 
The vertical dashed lines mark the benchmarks BP1 ($\cB=0$) and BP2 ($\cB=-0.305$).}
\label{fig:cb}
\end{figure}

In Fig.~\ref{fig:cb}, we show the resulting dependence on $\cB$ at fixed $\cW=1$ for the three processes, for $m_a=12$~GeV and $\fa=1$~TeV. The following observations emerge from it:
\begin{itemize}\setlength{\itemsep}{0pt}
\item At $\sqs=94$~GeV, the nearly resonant $Z$ exchange dominates the $\gamma a$ production process (panel (a)), so that the cross section follows $\gagZ^2\propto(\cW-\cB)^2$. It reaches 25~pb at $\cB=0$ and falls to 1.6~pb at its minimum, $\cB=0.97$, close to the direction $\gagZ=0$, where only the photon exchange remains.
\item Above the $Z$ pole, photon and $Z$ exchange contribute to $\gamma a$ production with comparable size near the benchmarks. The minimum moves to $\cB\simeq-0.1$ at 163~GeV and to $-0.2$ at 240 and 365~GeV. For $\cB>0$, photon exchange dominates, and the curves of the three collision energies nearly coincide, since this term is independent of $\sqs$.
\item The $\Zlla$ cross section (panel (b)) depends on $\gagZ$ and $\gaZZ$, which vanish at $\cB=\cW$ and at $\cB=-\cW/\tan^2\theta_w=-3.28$, respectively. It has a broad minimum between these two values, at $\cB\simeq0.3$, 0.5 and 0.6 for 163, 240 and 365~GeV, where it still amounts to 26, 36 and 40~fb.
\item Photon fusion dominates the fusion cross section of panel (c), which therefore has a deep minimum at the photophobic point $\cB=-\tan^2\theta_w\,\cW$, where only $\gamma Z$ and $ZZ$ fusion remain.
\end{itemize}
The three processes and the four collision energies thus have their minima at different values of $\cB/\cW$. No direction in the coupling plane suppresses all of them at once, and this complementarity allows the combination to constrain both coefficients. Fig.~\ref{fig:cb} also shows that the chosen benchmarks do not favour the signal. Above the $Z$ pole, both lie close to the minimum of the $\gamma a$ and $\Zlla$ cross sections, and BP2 lies at the minimum of the fusion cross section. At $\cB=4$, for instance, the $\gamma a$ cross section exceeds its BP1 value by factors of 58, 76 and 83 at $\sqs=163$, 240 and 365~GeV. This specifies the signal. In the next section, we describe how we analyse it and reconstruct the ALP.

\section{Collider analysis}
\label{sec:analysis}

Before we turn to the individual channels, we discuss the steps that they share, namely the event generation, the detector response, the reconstruction of the ALP candidate and the identification of the flavour of its decay products.

We implement the effective Lagrangian of Eqn.~\eqref{eq:lagrangian} in {\tt{FeynRules}}~\cite{Alloul:2013bka} to generate the UFO model file. We interface it with {\tt{MadGraph5\_aMC@NLO}}~\cite{Alwall:2014hca} to generate the signal and the SM background events\footnote{Throughout this work, we denote by $j$ a light jet, which originates from a $u$ or $d$ quark or from a gluon.} at leading order, at the four centre-of-mass energies of Table~\ref{tab:collider}. The matrix element of the signal includes the decay of the ALP into $\bb$, $\cc$ or $\sbs$, with one quark coefficient switched on at a time. We include no initial-state radiation beyond the photon of the matrix element. We use {\tt{Pythia8}}~\cite{Sjostrand:2014zea} for parton showering and hadronisation. We model the response of the IDEA detector~\cite{IDEA} with {\tt{Delphes}}~\cite{deFavereau:2013fsa}, using the IDEA card of the FCC-ee {\tt{winter2023}} production~\cite{IDEAcard} and the {\tt{k4SimDelphes}} interface~\cite{k4SimDelphes} of {\tt{Key4hep}}~\cite{Key4hep}. {\tt{Delphes}} returns particle-flow candidates together with the track parameters and their uncertainties, from which we reconstruct the events with {\tt{FCCAnalyses}}~\cite{FCCAnalyses}. With the events generated, we first reconstruct the ALP.

\subsection{Reconstruction of the ALP candidate}
\label{sec:reco}

\begin{figure}[!b]
\centering
\includegraphics[width=0.9\textwidth]{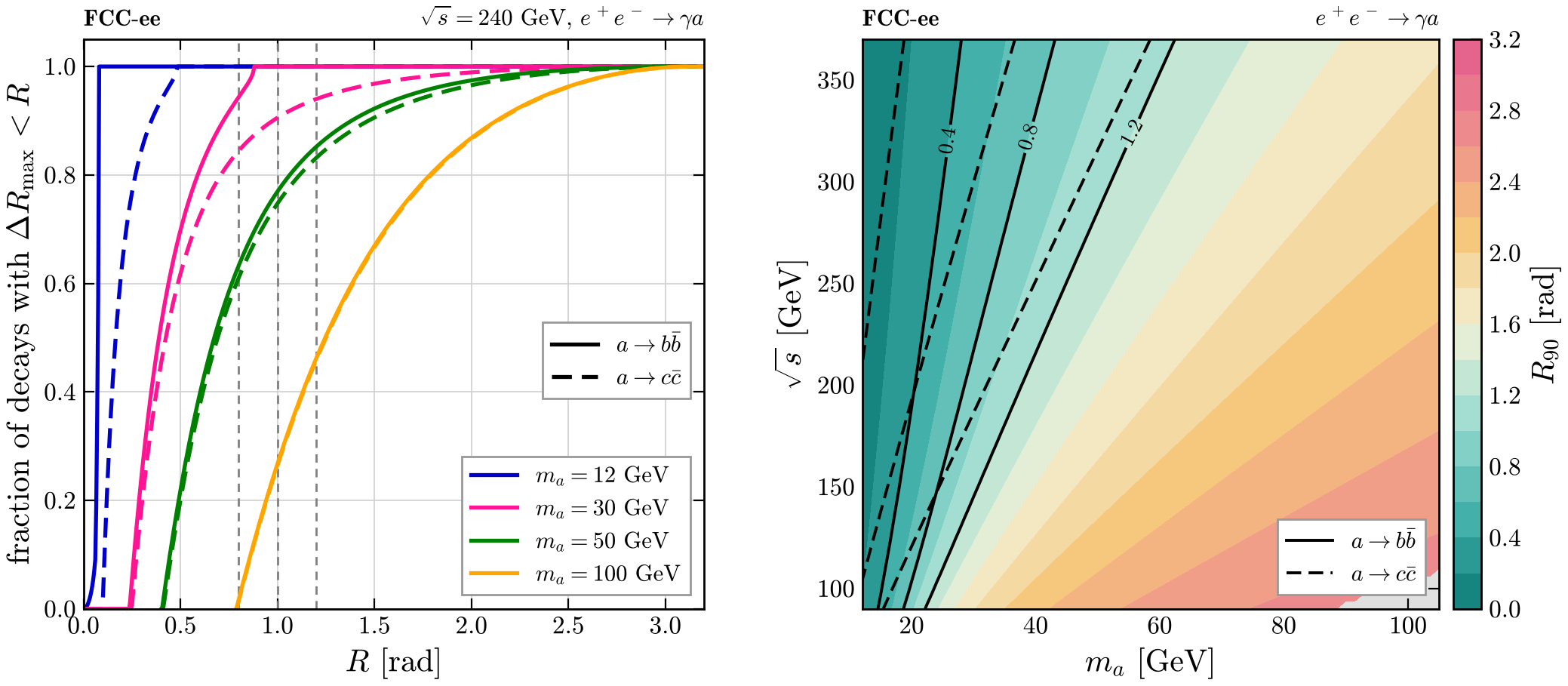}\\
\makebox[0.45\textwidth][c]{\sublab{(a)}}\makebox[0.45\textwidth][c]{\sublab{(b)}}
\caption{Angular separation between the quarks from the decay of the ALP and the ALP direction in $\ee\to\gamma a$, at parton level, for an isotropic two-body decay in the ALP rest frame with $m_b=4.7$~GeV and $m_c=1.27$~GeV. The ALP carries the energy $E_a=(s+m_a^2)/(2\sqs)$, and $\Delta R_{\max}$ is the larger of the two angular separations between a quark and the ALP direction. Panel (a) shows the fraction of decays with $\Delta R_{\max}<R$, as a function of $R$, at $\sqs=240$~GeV for $m_a=12$ (blue), 30 (magenta), 50 (green) and 100~GeV (orange), for $a\to\bb$ (solid) and $a\to\cc$ (dashed). The vertical dashed lines mark the jet radii $R=0.8$, 1.0 and 1.2 of the merged reconstruction. Panel (b) shows the angular separation $R_{90}$ within which both quarks lie in 90\% of the decays, as a function of $m_a$ and $\sqs$, for $a\to\bb$ (solid contours at $R_{90}=0.4$, 0.8 and 1.2) and $a\to\cc$ (dashed contours).}
\label{fig:angles}
\end{figure}

The decay topology of the ALP varies across the mass range. Depending on the boost of the ALP, its two decay quarks emerge either as two separate jets or as a single one. In $\ee\to\gamma a$, the ALP carries the fixed energy $E_a=(s+m_a^2)/(2\sqs)$, with Lorentz factor $\gamma_a=E_a/m_a$ and velocity $\beta_a=(s-m_a^2)/(s+m_a^2)$. In Fig.~\ref{fig:angles}, we show the larger of the two angular separations between a quark and the ALP direction, $\Delta R_{\max}$, for an isotropic two-body decay. 
 Fig.~\ref{fig:angles}\,(a) exhibits two regimes. For $\beta_q^*>\beta_a$, where $\beta_q^*=\sqrt{1-4m_q^2/m_a^2}$ is the velocity of the quarks in the ALP rest frame, a quark emitted backwards in the rest frame also moves backwards in the laboratory. The separation $\Delta R_{\max}$ is then smallest when the quarks are emitted perpendicular to the boost. For massless quarks, this minimum is $\sin^{-1}(m_a/E_a)$. It explains the sharp lower edges of the curves at $\sqs=240$~GeV, at about 0.25, 0.41 and 0.79~rad for $m_a=30$ ($\cc$), 50 and 100~GeV. For $\beta_q^*<\beta_a$, both quarks move forward, and their angular separation from the ALP direction is bounded from above,
\begin{equation}
\Delta R_{\max}\le\sin^{-1}\!\left(\frac{\beta_q^*\gamma_q^*}{\beta_a\gamma_a}\right),
\label{eq:drmax}
\end{equation}
with $\gamma_q^*=m_a/(2m_q)$. This is the case for $a\to\bb$ close to threshold. For $m_a=12$~GeV, the $b$ quarks move with $\beta_b^*=0.62$ in the ALP rest frame. Eqn.~\eqref{eq:drmax} then keeps both of them within 0.21~rad of the ALP direction at $\sqs=94$~GeV and within 0.05~rad at 365~GeV. A 12~GeV ALP that decays into $\bb$ thus appears as a single narrow jet at every energy. The lighter $c$ quarks, with $\beta_c^*=0.98$, reach an angular separation of up to 0.48~rad at 240~GeV.

The angular separation grows with $m_a$. At $\sqs=240$~GeV and for $m_a=30$~GeV,  both quarks lie within $R=1.0$ of the ALP direction in all $\bb$ decays and in 91\% of the $\cc$ decays, while for $m_a=50$~GeV, they lie in 77\% of the $\bb$ and 75\% of the $\cc$ decays. Fig.~\ref{fig:angles}\,(b) extends this to all energies through $R_{90}$, the angular separation within which both quarks lie in 90\% of the decays. It falls with $\sqs$ and rises with $m_a$. In $\Zlla$ production, the ALP recoils against the heavier $Z$ boson and carries the smaller energy $E_a=(s+m_a^2-M_Z^2)/(2\sqs)$, so that the angular separation is larger.

A light ALP therefore yields one fat jet and a heavy ALP two well-resolved jets, with a gradual transition in between. The LHC study of a light $\bb$ resonance that recoils against a photon reconstructs the boosted decay as one large-radius jet~\cite{Adhikary}. In this study, we reconstruct every event in two ways, after removing the photon (section~\ref{sec:gamma}) or the two leptons (section~\ref{sec:za}) from the reconstructed particles. In the resolved (R) reconstruction, we cluster the remaining particles into exactly two jets with the exclusive Durham algorithm~\cite{Cacciari:2011ma}, which has no radius parameter. The ALP candidate is the dijet system, with mass $m_{jj}$. In the merged (M) reconstruction, we cluster them into large-radius jets, for which we compare $R=0.8$, 1.0 and 1.2 and retain $R=1.0$. The ALP candidate is then the leading jet, with mass $m_J$, and we tag the flavour of its two subjets. For every mass point, collision energy and selection, we use the reconstruction method with the larger expected reach. Both reconstructions provide two jets or two subjets, whose flavour we identify as discussed in the following.

\subsection{Jet-flavour identification}
\label{sec:tagging}

The last step of the reconstruction is to identify the flavour of the jets. It distinguishes the decays into $\bb$, $\cc$ and $\sbs$, so that we can constrain each quark coupling separately. We identify the flavour of each jet, or subjet, with the jet-flavour tagger developed for the IDEA detector~\cite{Bedeschi}. The inputs of this neural network are, for every constituent of the jet, its kinematics, the impact parameters of its track with their uncertainties, and its particle identification from the number of ionisation clusters along the track ($dN/dx$) and the time of flight. The network returns seven scores $P_q$, with $q=b$, $c$, $s$, $u$, $d$, $g$ and $\tau$. The scores sum to one, and a jet passes the $q$-tag if $P_q>0.5$.  
\begin{table}[!tbp]
\centering
\renewcommand{\arraystretch}{1.25}
\setlength{\tabcolsep}{8pt}
\begin{tabular}{|c|c|c|c|c|c|}
\hline\hline
\multirow{2}{*}{Tag} & \multirow{2}{*}{Jet flavour} & \multicolumn{4}{c|}{$\sqs$ [GeV]} \\
\cline{3-6}
 & & 94 & 163 & 240 & 365 \\
\hline
$b$ & $b$   & 88.3 & 95.3 & 94.6 & 92.8 \\
    & $c$   & 12.5 & 3.6  & 6.3  & 8.1  \\
    & $s$   & 0.09 & 0.17 & 0.18 & 0.15 \\
    & $u,d$ & 0.10 & 0.20 & 0.17 & 0.12 \\
    & $g$   & 0.19 & 0.50 & 0.42 & 0.32 \\
\hline
$c$ & $c$   & 53.0 & 80.1 & 75.8 & 72.3 \\
    & $b$   & 2.6  & 2.3  & 2.6  & 3.5  \\
    & $s$   & 0.55 & 1.29 & 1.03 & 0.92 \\
    & $u,d$ & 0.43 & 0.86 & 0.75 & 0.64 \\
    & $g$   & 0.46 & 1.3  & 1.1  & 1.0  \\
\hline
$s$ & $s$   & 52.3 & 56.1 & 53.7 & 51.7 \\
    & $b$   & 1.6  & 0.13 & 0.30 & 0.51 \\
    & $c$   & 13.1 & 3.9  & 5.2  & 6.3  \\
    & $u,d$ & 54.5 & 18.9 & 33.8 & 40.6 \\
    & $g$   & 55.3 & 20.9 & 32.5 & 43.3 \\
\hline \hline
\end{tabular}
\caption{Fraction (in \%) of resolved jets of each flavour that pass each tag ($P_q>0.5$), with the tagging efficiency in the first row of each block. We take each flavour from the photon-channel background sample after the baseline selection (See section~\ref{sec:gamma} for details, $b$ jets from $\gamma\bb$, $c$ from $\gamma\cc$, $s$ from $\gamma\sbs$, $u,d$ from $\gamma jj$), and gluon jets from the $\gamma\sbs$ and $\gamma jj$ samples.} 
\label{tab:tag}
\end{table}
\begin{figure}[!b]
\centering
\includegraphics[width=0.85\textwidth]{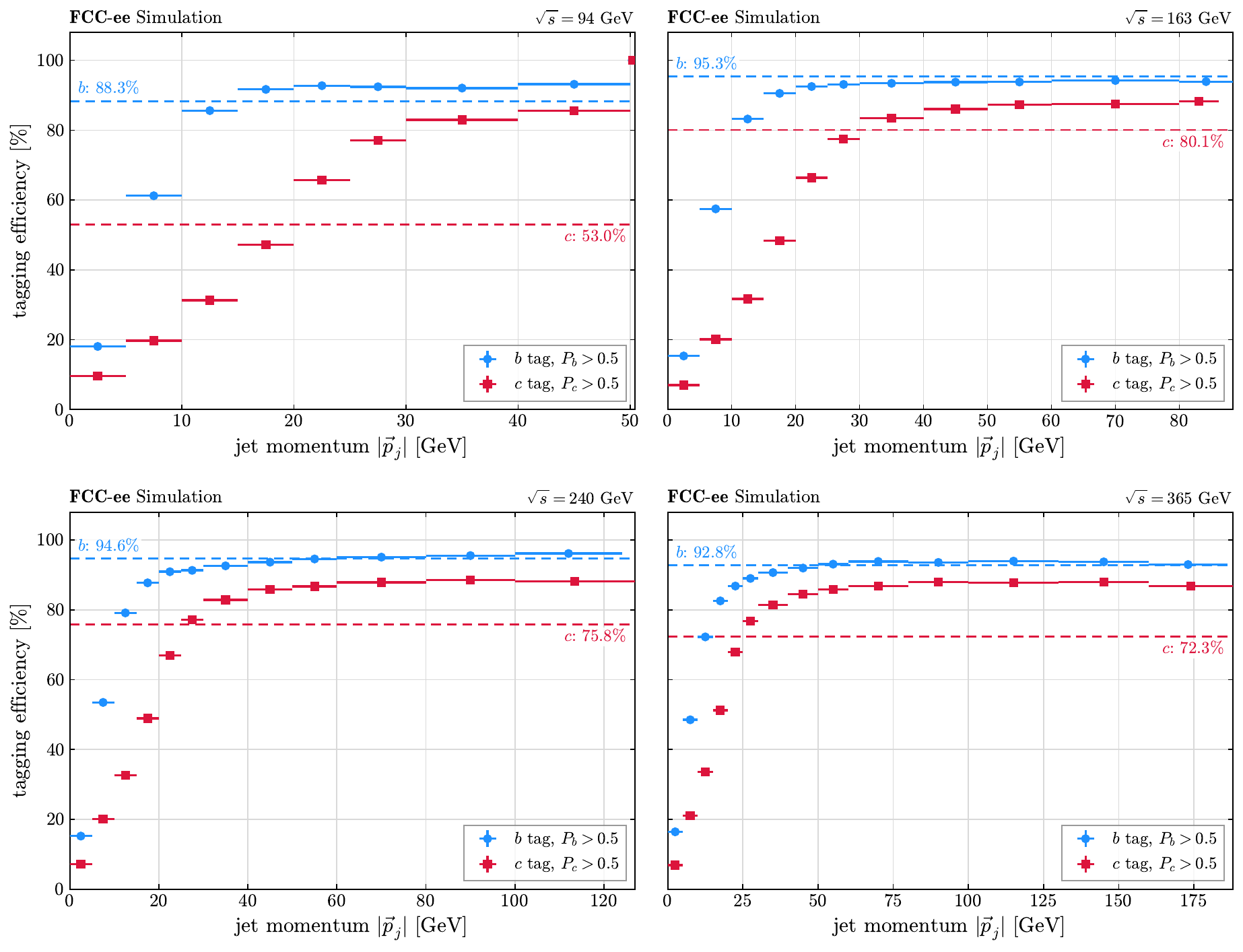}
\caption{Tagging efficiency of truth-matched resolved jets as a function of the jet momentum $|\vec p_j|$ at $\sqs=94$, 163, 240 and 365~GeV (from top left to bottom right). The panels show the $b$-tag ($P_b>0.5$) of $b$ jets from $a\to\bb$ (blue) and the $c$-tag ($P_c>0.5$) of $c$ jets from $a\to\cc$ (crimson red), for $m_a=30$~GeV. The horizontal bars give the bin widths. The dashed lines, with their values in the panels, give the momentum-integrated
efficiency of the same flavour in its photon-channel background sample ($\gamma\bb$, $\gamma\cc$).}
\label{fig:tagmom}
\end{figure}
Bottom and charm hadrons travel a measurable distance before they decay, so that their decay products form tracks displaced from the collision point. Strange jets carry kaons more often than $u$ and $d$ jets, and particle identification recognises them. We assign to each jet the flavour of the final-state parton matched to it, and we match a jet when exactly one final-state parton lies within 0.3~rad of its axis.

In Table~\ref{tab:tag}, we summarise the performance of the three tags on the jets of the photon-channel backgrounds. At $\sqs=240$~GeV, the $b$-tag selects 95\% of the $b$ jets and mistags 6\% of the $c$ jets and less than 0.5\% of the $s$, $u$, $d$ and gluon jets. The $c$-tag selects 76\% of the $c$ jets, with mistag rates of 2.6\% for $b$ jets and about 1\% for the lighter jets. The $s$-tag selects 54\% of the $s$ jets and rejects most $b$ and $c$ jets, but it also accepts a third of the $u$, $d$ and gluon jets, which are therefore the main background to strange tagging. The pattern is the same at $\sqrt{s}=163$ GeV and 365~GeV. At 94~GeV, where the jets are softest, the $b$-tag efficiency falls to 88\% and the $c$-tag efficiency to 53\%, and the $s$-tag accepts $u$, $d$ and gluon jets as often as $s$ jets.

In Fig.~\ref{fig:tagmom}, we present the $b$- and $c$-tagging efficiencies as functions of the jet momentum, for the jets from the decay of a 30~GeV ALP. The two efficiencies rise with $|\vec p_j|$. At $\sqs=240$~GeV, the $b$-tag efficiency is 15\% below 5~GeV and 54\% between 5 and 10~GeV, and it exceeds 90\% above 20~GeV. The $c$-tag efficiency rises more slowly. It is 7\% below 5~GeV, reaches 49\% between 15 and 20~GeV, and saturates at 88\% only above 60~GeV. The other energies show the same behaviour. Soft jets carry few tracks, and multiple scattering degrades the measurement of their impact parameters. Charm hadrons are lighter and shorter-lived than bottom hadrons. The tagger therefore loses efficiency mainly for soft jets, and more so for charm. At 94~GeV, the jets have momenta below about 50~GeV, where the $c$-tag efficiency is still rising. This explains the lower efficiencies at this energy in Table~\ref{tab:tag}. With the ALP candidate reconstructed and its flavour identified, we now turn to the analysis of the two production channels.
\section{Analysis of the ALP-strahlung channels}
\label{sec:channels}
We now analyse the two channels in which the ALP recoils against a system of characteristic energy, namely a photon in $\ee\to\gamma a$ and a lepton pair from the $Z$ boson in $\ee\to Za$. We develop the strategy for the photon channel and then carry it over to the $\Zlla$ channel. At generator level, we require $p_T^\gamma>20$~GeV and $|\eta_\gamma|<2.5$ for the photon, and in addition $m_{q\bar q}>4$~GeV and $\Delta R(\gamma,q)>0.1$ for the $\gamma q\bar q$ final states. We generate the $\ell\ell q\bar q$ final states for the $Z(\ell\ell)a$ channel and its backgrounds, requiring $p_T^\ell>5$~GeV, $|\eta_\ell|<2.5$, $m_{\ell\ell}>20$~GeV and $m_{q\bar q}>4$~GeV.
\subsection{ALP production in association with a photon}
\label{sec:gamma}
We start with the photon channel, which has the largest rate at every collision energy, and describe the analysis at $\sqs=240$~GeV. The photon carries the fixed energy $\Estar(m_a)$ of Eqn.~\eqref{eq:egamma}, which amounts to 119.7~GeV for $m_a=12$~GeV at this energy. Together with the mass of the hadronic system, two jets or a single jet for a light ALP, it measures $m_a$, so that the signal appears as a resonance in two observables. The irreducible background, $\ee\to\gamma\qq$ with $q=b$, $c$, $s$ and $j$, has two components. In the radiative return to the $Z$ boson, a hard photon from the initial state lowers the energy of the remaining system to $M_Z$, where $\ee\to Z\to\qq$ is resonant. The photon then has the energy $(s-M_Z^2)/(2\sqs)$, 102.7~GeV at 240~GeV, and the quark pair has the mass $M_Z$. In the continuum, the quark pair comes from a virtual photon and has a small mass, and only this component reaches the signal region of an ALP well below $M_Z$.

We do not consider the background from hadronic events without a prompt photon, in which an energetic neutral pion is reconstructed as the photon. The signal photon carries more than half of the beam energy at every point we analyse, and such a pion cannot lead the fragmentation of a $b$ or $c$ jet. A fake must then come from a light-quark event whose remaining jets pass a double heavy-flavour mistag, and we expect these events to be negligible for the $b\bar b$ and $c\bar c$ final states.

\begin{table}[!b]
\centering
\renewcommand{\arraystretch}{1.25}
\setlength{\tabcolsep}{2pt}
\begin{tabular}{|c|c|c|c|c|c|c|c|}
\hline \hline
 & & & $m_a$ [GeV] & 94~GeV\,/\,40$\abinv$ & 163~GeV\,/\,9.6$\abinv$ & 240~GeV\,/\,10.8$\abinv$ & 365~GeV\,/\,2.7$\abinv$ \\
\hline \hline
\multirow{16}{*}{Signal [fb]} & \multirow{8}{*}{$a\to\bb$} & \multirow{4}{*}{BP1}
      & 12  & 18\,034 & 268.1 & 208.5 & 188.4 \\
 & &  & 30  & 7\,160  & 132.2 & 108.0 & 99.88 \\
 & &  & 50  & 1\,587  & 53.36 & 48.82 & 47.49 \\
 & &  & 100 & -      & 4.680 & 8.975 & 11.43 \\
\cline{3-8}
 & & \multirow{4}{*}{BP2}
      & 12  & 41\,987 & 422.3 & 281.8 & 236.0 \\
 & &  & 30  & 30\,908 & 386.0 & 270.7 & 232.0 \\
 & &  & 50  & 13\,890 & 316.0 & 248.1 & 223.7 \\
 & &  & 100 & -      & 51.16 & 84.22 & 99.42 \\
\cline{2-8}
 & \multirow{8}{*}{$a\to\cc$} & \multirow{4}{*}{BP1}
      & 12  & 5\,761  & 85.65 & 66.60 & 60.18 \\
 & &  & 30  & 857.6   & 15.83 & 12.94 & 11.96 \\
 & &  & 50  & 143.4   & 4.821 & 4.410 & 4.291 \\
 & &  & 100 & -      & 0.362 & 0.694 & 0.884 \\
\cline{3-8}
 & & \multirow{4}{*}{BP2}
      & 12  & 41\,987 & 422.3 & 281.8 & 236.0 \\
 & &  & 30  & 30\,908 & 386.0 & 270.7 & 232.0 \\
 & &  & 50  & 13\,890 & 316.0 & 248.1 & 223.7 \\
 & &  & 100 & -      & 7.381 & 12.15 & 14.34 \\
\hline
\multirow{4}{*}{\shortstack{Background\\{}[fb]}}
 & \multicolumn{3}{c|}{$\gamma\bb$}  & 899.0   & 2\,800 & 1\,317 & 552.9 \\
 & \multicolumn{3}{c|}{$\gamma\cc$}  & 6\,470  & 2\,609 & 1\,286 & 567.4 \\
 & \multicolumn{3}{c|}{$\gamma\sbs$} & 1\,844  & 2\,849 & 1\,340 & 562.4 \\
 & \multicolumn{3}{c|}{$\gamma jj$}  & 8\,313  & 5\,453 & 2\,626 & 1\,130 \\
\hline \hline
\end{tabular}
\caption{Cross sections in the $\ee\to\gamma a$ channel with $a\to\bb$ and $a\to\cc$ at the four FCC-ee collision energies, with the corresponding integrated luminosities, for BP1, $(\cW,\cB)=(1,0)$, and BP2, $(1,-0.305)$. The signal rows give $\sigma(\ee\to\gamma a)\times\BR(a\to\qq)$ in fb for $\fa=1$~TeV, with one quark coefficient set to one. The signal scales as $1/\fa^2$, and a dash marks a kinematically closed point. The background rows give the SM cross sections in fb.}
\label{tab:xsgamma}
\end{table}

In Table~\ref{tab:xsgamma}, we present the cross sections of the signal and the backgrounds. At $\sqs=94$~GeV, the nearly resonant $Z$ exchange raises the signal by two orders of magnitude. Above the pole, the signal decreases slowly with $\sqs$, whereas the backgrounds fall roughly as $1/s$. The signal cross sections refer to the reference value $f_a=1$~TeV, for which the signal at $\sqrt{s}=94$~GeV is comparable to the total background. They scale as $1/f_a^2$ and are four orders of magnitude smaller for $f_a=100$~TeV. 

\subsubsection{Event selection and statistical treatment}
\label{sec:selection}

For the baseline selection, we require an isolated photon with $p_T^\gamma>22$~GeV and $|\eta_\gamma|<2.5$, and a hadronic system with a mass above 6~GeV. This keeps 98\% of the signal for $m_a=12$~GeV at $\sqs=240$~GeV. We then follow two strategies, a cut-based selection and a multivariate one. We also compare the results in section~\ref{sec:roc}. In the cut-based selection, we first define a loose signal region, which contains the signal peaks in $E_\gamma-\Estar$ and in the mass of the ALP candidate. Within this region, we apply windows on these two variables, the requirement $|\cos\theta_\gamma|<0.95$, and a lower threshold on the smaller tagging score $\Min(P_{q,0},P_{q,1})$, with $q=b$ or $c$ (see appendix~\ref{app:cuts} and Table~\ref{tab:cuts} for details). In the multivariate analysis, we train a gradient-boosted decision tree with the kinematic variables and the tagging scores as input features. The BDT returns a signal probability $p$ for every event, and we keep the events with $p$ above a threshold, which we call the working point. In appendix~\ref{app:bdt}, we give its input variables and the details of its training.
\begin{figure}[!tbp]
\centering
\includegraphics[width=0.75\textwidth]{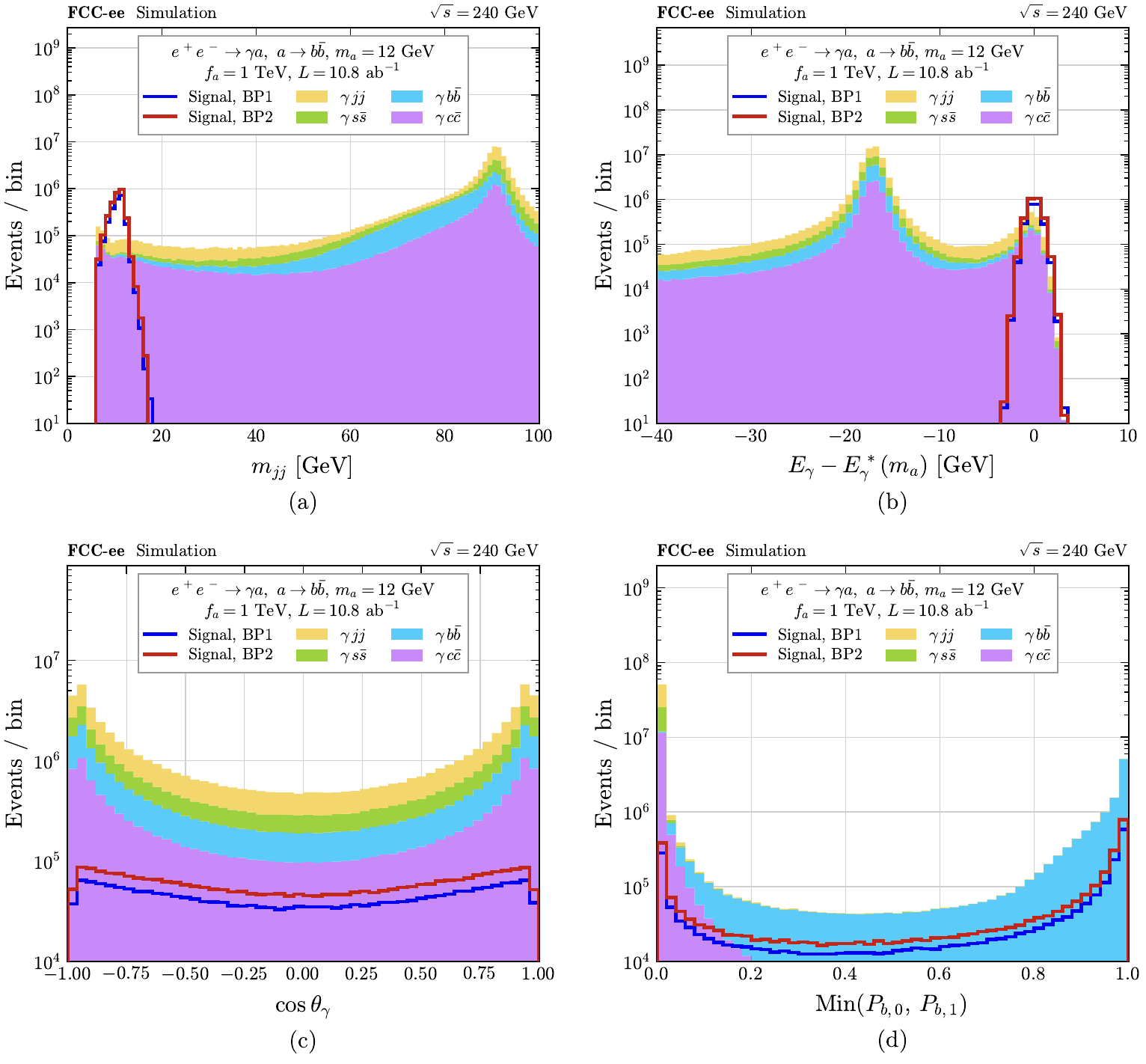}
\caption{Expected number of events per bin for (a) the dijet invariant mass $m_{jj}$, (b) the difference between the photon energy and its expected value for the ALP mass $m_a$, $E_\gamma-\Estar(m_a)$, (c) the cosine of the photon scattering angle, $\cos\theta_\gamma$, and (d) the smaller of the $b$-tag scores of the two jets, $\Min(P_{b,0},P_{b,1})$, in $\ee\to\gamma a$ with $a\to\bb$ and $m_a=12$~GeV at $\sqs=240$~GeV and $\mathcal{L}_{\rm int}=10.8\abinv$. The SM backgrounds are $\gamma\cc$ (violet), $\gamma\bb$ (light blue), $\gamma\sbs$ (green) and $\gamma jj$ (yellow). The signal is shown for $\fa=1$~TeV at BP1 (blue) and BP2 (crimson red).}
\label{fig:gbb}
\end{figure}
We train the BDT on 40\% of the events. We use a further 20\% to choose the working point, namely the threshold with the largest expected reach. The yields after the two selections come from the remaining 40\%, the test sample, whereas the cut flows use all events. For $S$ signal and $B$ background events, the expected significance for exclusion is given by~\cite{Cowan:2010js}:
\begin{equation}
Z_{\rm excl}=\sqrt{2\left[S-B\ln\left(1+\frac{S}{B}\right)\right]} .
\label{eq:zexcl}
\end{equation}
\subsubsection{Decays into bottom and charm quarks}
\label{sec:gbb}

In Fig.~\ref{fig:gbb}, we present the four discriminating variables for $m_a=12$~GeV at $\sqs=240$~GeV, after the baseline selection. The dijet mass in Fig.~\ref{fig:gbb}\,(a) peaks just below $m_a$ for the signal, since neutrinos from semileptonic $b$-hadron decays escape detection. Towards $M_Z$, the radiative return enhances $\gamma\bb$ and $\gamma\sbs$. At low masses, the quark pair comes from a virtual photon. The rate is then proportional to the square of the quark charge, which favours the up-type quarks of $\gamma jj$ and $\gamma c\bar c$. In the photon energy, Fig.~\ref{fig:gbb}\,(b), the signal peaks at zero, with about 70\% of its events within $\pm0.8$~GeV. The radiative return forms a peak at $-17.0$~GeV, and about 5\% or less of each background falls near zero. The signal photon follows the $(1+\cos^2\theta_\gamma)$ distribution of Fig.~\ref{fig:gbb}\,(c), while the initial-state photons of the background accumulate at $|\cos\theta_\gamma|\to1$. Finally, the smaller $b$ score in Fig.~\ref{fig:gbb}\,(d) lies close to one for the signal and for the irreducible $\gamma\bb$ background events, while it lies close to zero for the other flavours. Thus, only the kinematic variables can remove $\gamma\bb$. In Fig.~\ref{fig:gbb}, we present the resolved reconstruction. For the signal, the mass of the merged jet has the same median, 10.7 GeV.

\begin{figure}[!tbp]
\centering
\begin{tabular}{ccc}
\includegraphics[width=0.322\textwidth]{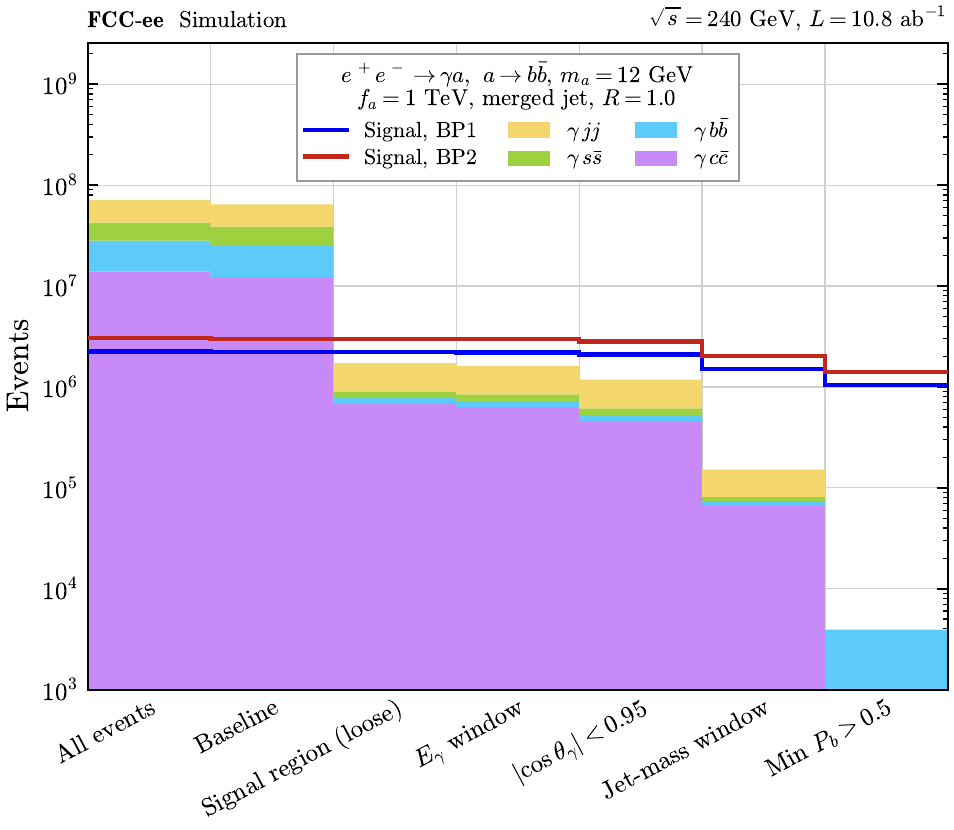} &
\includegraphics[width=0.322\textwidth]{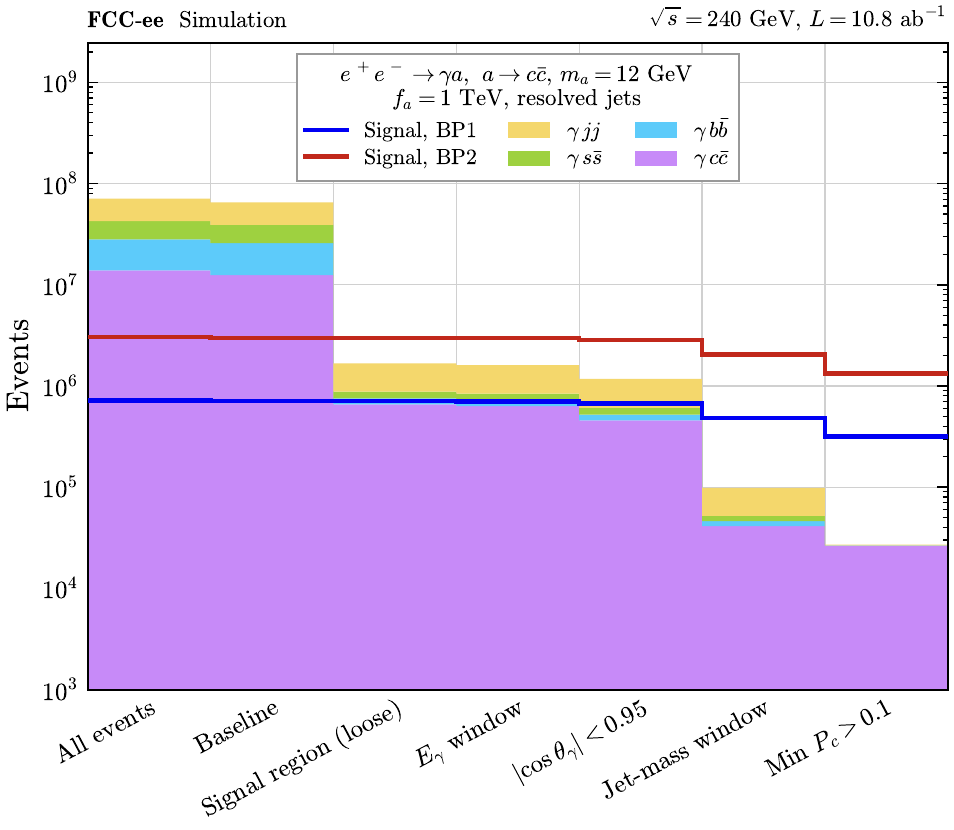} &
\includegraphics[width=0.322\textwidth]{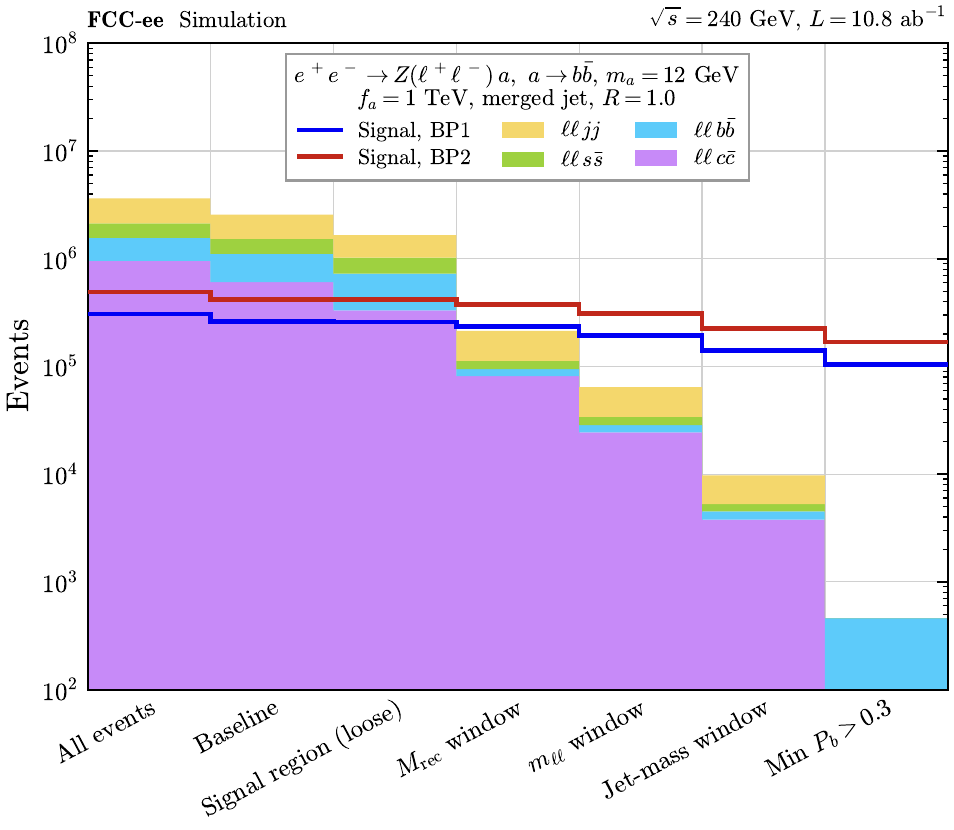} \\[2pt]
\includegraphics[width=0.322\textwidth]{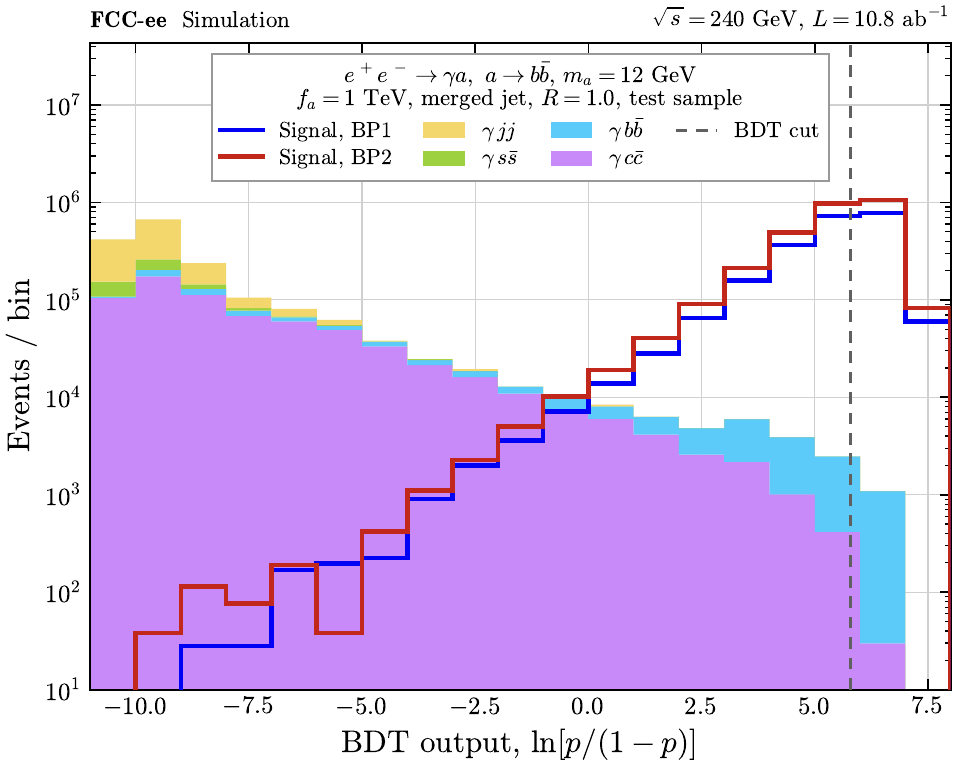} &
\includegraphics[width=0.322\textwidth]{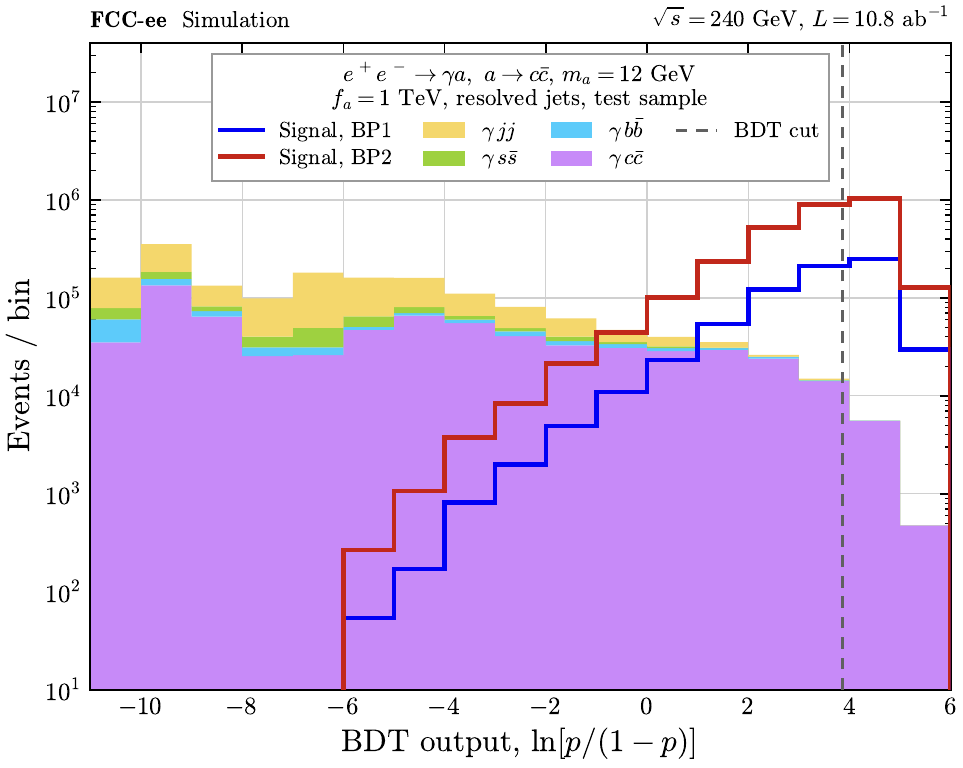} &
\includegraphics[width=0.322\textwidth]{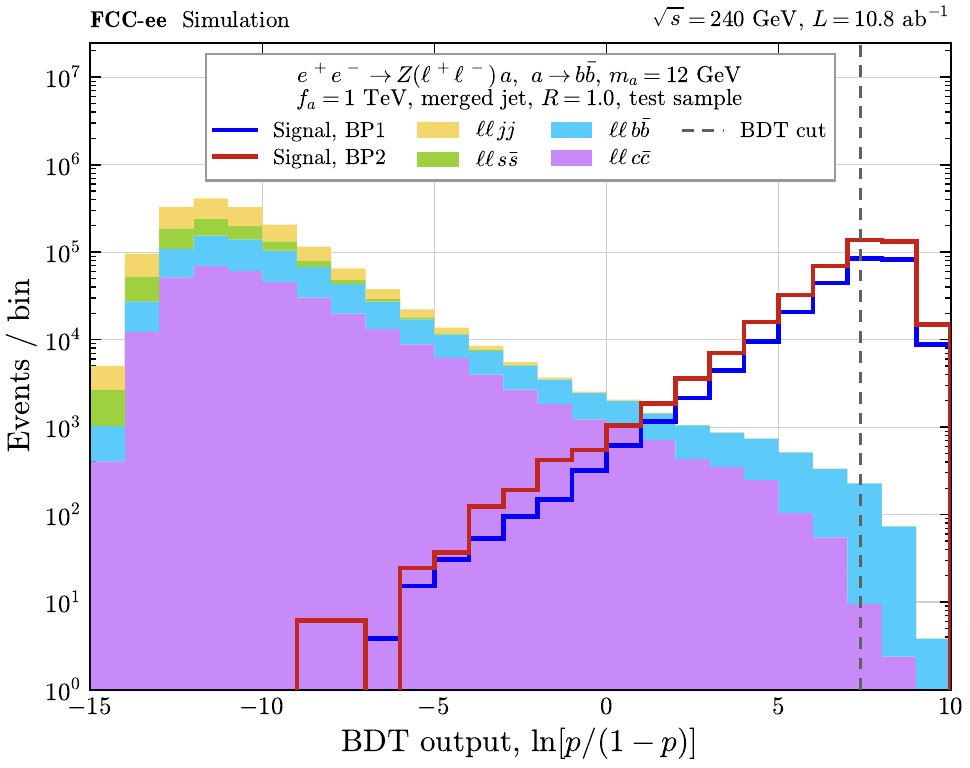}
\end{tabular}
\caption{Event selection at $\sqs=240$~GeV and $\mathcal{L}_{\rm int}=10.8\abinv$ for $m_a=12$~GeV, in $\ee\to\gamma a$ with $a\to\bb$ (left) and $a\to\cc$ (middle) and in $\ee\to Z(\to\ell^+\ell^-)\,a$ with $a\to\bb$ (right). The left and right columns use the merged jet with R = 1.0 and the middle column resolved jets, as in Tables~\ref{tab:ygamma} and~\ref{tab:yz}. The upper row shows the expected number of events after each step of the cut-based selection criteria. In the photon channel, these are the baseline selection, the loose signal region,   the window on $E_\gamma-\Estar$, the requirement $|\cos\theta_\gamma|<0.95$,  the mass of the ALP candidate and the requirement $\Min(P_{b,0},P_{b,1})>0.5$ for $a\to\bb$ or $\Min(P_{c,0},P_{c,1})>0.1$ for $a\to\cc$. In the $\Zlla$ channel, the windows on the recoil mass $\Mrec$ and on the dilepton mass $m_{\ell\ell}$ replace those on the photon energy and angle. The lower row shows the distribution of the BDT output, $\ln[p/(1-p)]$. The vertical dashed line marks the working point, which is the lower threshold on the BDT output. The SM backgrounds are $\gamma\cc$ and $\ell\ell\cc$ (violet), $\gamma\bb$ and $\ell\ell\bb$ (light blue), $\gamma\sbs$ and $\ell\ell\sbs$ (green), and $\gamma jj$ and $\ell\ell jj$ (yellow). The signal is shown for $\fa=1$~TeV at BP1 (blue) and BP2 (crimson red).}
\label{fig:sel}
\end{figure}

In Table~\ref{tab:cfgamma} and in the upper left panel of Fig.~\ref{fig:sel}, we summarise the effect of the cut-based selection,
with the merged jet that the optimisation prefers at this mass. The loose signal region alone keeps 2.7\% of the background. The angular requirement and the jet-mass window reduce it further, and the jet flavour tag removes the light-quark events. The remaining $3.9\times10^3$ background events are 93\% $\gamma\bb$, while 46\% of the signal survives. The BDT output, shown in the lower left panel of Fig.~\ref{fig:sel}, separates the signal from the background more efficiently.   On the test sample, it reduces the background from $4.4\times10^3$ to $1.5\times10^3$ events at the same signal efficiency of 0.46. The reach in $\fa$ then rises from 89 to 115~TeV for BP1 and from 104 to 133~TeV for BP2.

\begin{figure}[!tbp]
\centering
\includegraphics[width=0.75\textwidth]{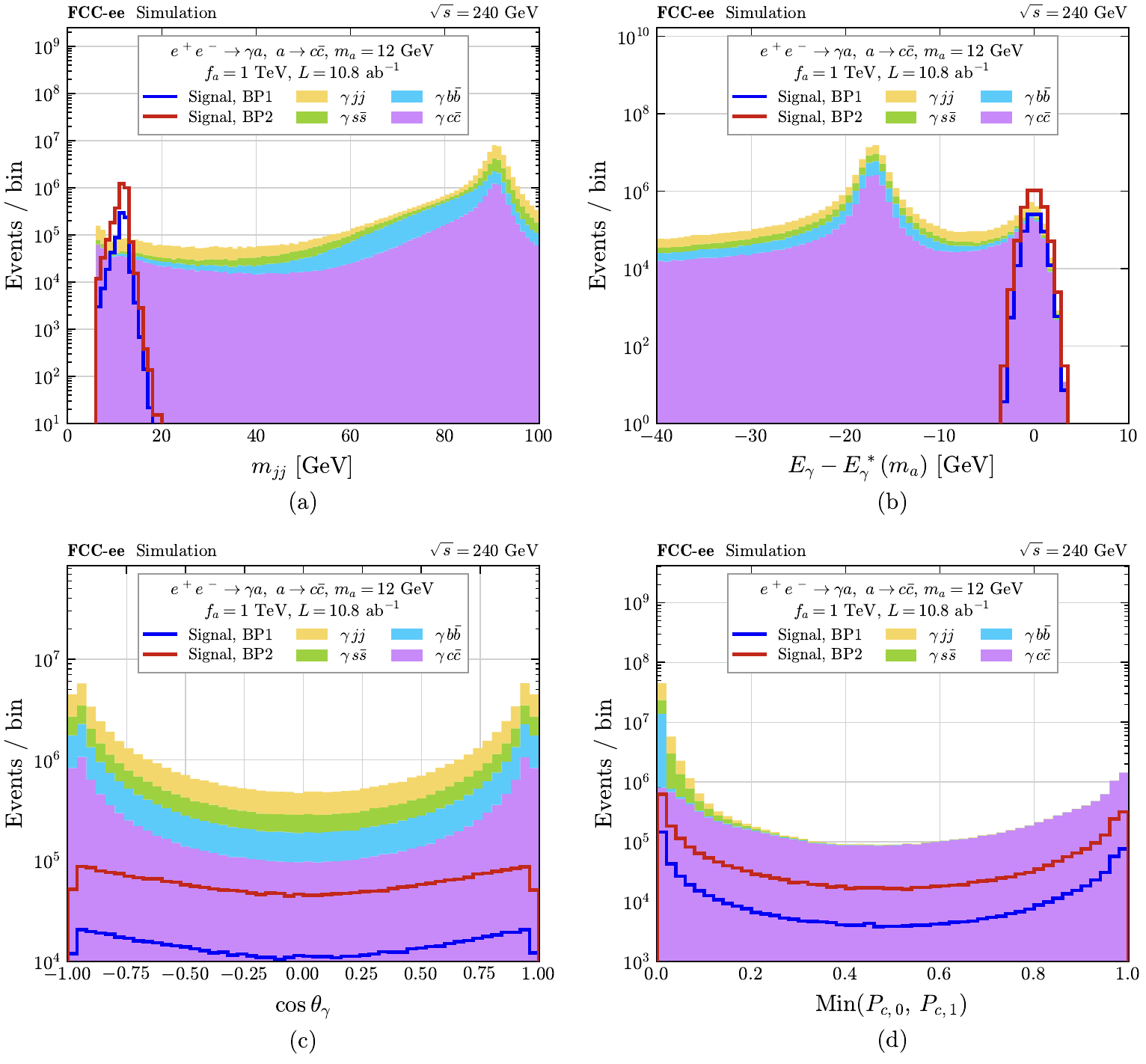}
\caption{Expected number of events per bin for (a) the dijet invariant mass $m_{jj}$, (b) the difference between the photon energy and its expected value for the ALP mass $m_a$, $E_\gamma-\Estar(m_a)$, (c) the cosine of the photon scattering angle, $\cos\theta_\gamma$, and (d) the smaller of the $c$-tag scores of the two jets, $\Min(P_{c,0},P_{c,1})$, in $\ee\to\gamma a$ with $a\to\cc$ and $m_a=12$~GeV at $\sqs=240$~GeV and $\mathcal{L}_{\rm int}=10.8\abinv$. The SM backgrounds are $\gamma\cc$ (violet), $\gamma\bb$ (light blue), $\gamma\sbs$ (green) and $\gamma jj$ (yellow). The signal is shown for $\fa=1$~TeV at BP1 (blue) and BP2 (crimson red).}
\label{fig:gcc}
\end{figure}

\begin{table}[!tbp]
\centering
\renewcommand{\arraystretch}{1.25}
\setlength{\tabcolsep}{5.75pt}
\begin{tabular}{|l|c|c|c|c|c|c|c|}
\hline \hline
$a\to\bb$ & $S_{\rm BP1}$ & $S_{\rm BP2}$ & $\gamma\bb$ & $\gamma\cc$ & $\gamma\sbs$ & $\gamma jj$ & $B$ \\
\hline \hline
All events          & $2.25\times10^6$ & $3.04\times10^6$ & $1.42\times10^7$ & $1.39\times10^7$ & $1.45\times10^7$ & $2.84\times10^7$ & $7.09\times10^7$ \\
Baseline            & $2.21\times10^6$ & $2.99\times10^6$ & $1.32\times10^7$ & $1.24\times10^7$ & $1.33\times10^7$ & $2.57\times10^7$ & $6.44\times10^7$ \\
Loose signal region & $2.21\times10^6$ & $2.99\times10^6$ & 99\,490 & $6.74\times10^5$ & $1.29\times10^5$ & $8.17\times10^5$ & $1.72\times10^6$ \\
$E_\gamma$ window   & $2.21\times10^6$ & $2.98\times10^6$ & 89\,650 & $6.35\times10^5$ & $1.21\times10^5$ & $7.69\times10^5$ & $1.61\times10^6$ \\
$|\cos\theta_\gamma|<0.95$ & $2.10\times10^6$ & $2.83\times10^6$ & 63\,710 & $4.61\times10^5$ & 87\,690 & $5.65\times10^5$ & $1.18\times10^6$ \\
$m_J$ window        & $1.50\times10^6$ & $2.02\times10^6$ & 6\,612 & 67\,740 & 6\,729 & 70\,190 & $1.51\times10^5$ \\
$\Min P_b>0.5$      & $1.05\times10^6$ & $1.40\times10^6$ & 3\,629 & 285 & 0 & 0 & 3\,914 \\
\hline \hline
$a\to\cc$ & $S_{\rm BP1}$ & $S_{\rm BP2}$ & $\gamma\bb$ & $\gamma\cc$ & $\gamma\sbs$ & $\gamma jj$ & $B$ \\
\hline \hline
All events          & $7.19\times10^5$ & $3.04\times10^6$ & $1.42\times10^7$ & $1.39\times10^7$ & $1.45\times10^7$ & $2.84\times10^7$ & $7.09\times10^7$ \\
Baseline            & $7.08\times10^5$ & $2.99\times10^6$ & $1.33\times10^7$ & $1.25\times10^7$ & $1.34\times10^7$ & $2.59\times10^7$ & $6.51\times10^7$ \\
Loose signal region & $7.07\times10^5$ & $2.99\times10^6$ & 96\,730 & $6.59\times10^5$ & $1.26\times10^5$ & $7.94\times10^5$ & $1.68\times10^6$ \\
$E_\gamma$ window   & $7.05\times10^5$ & $2.99\times10^6$ & 89\,120 & $6.31\times10^5$ & $1.21\times10^5$ & $7.65\times10^5$ & $1.61\times10^6$ \\
$|\cos\theta_\gamma|<0.95$ & $6.71\times10^5$ & $2.84\times10^6$ & 63\,380 & $4.58\times10^5$ & 87\,470 & $5.63\times10^5$ & $1.17\times10^6$ \\
$m_{jj}$ window     & $4.82\times10^5$ & $2.04\times10^6$ & 5\,165 & 41\,130 & 5\,716 & 46\,650 & 98\,660 \\
$\Min P_c>0.1$      & $3.17\times10^5$ & $1.34\times10^6$ & 156 & 26\,430 & 0 & 425 & 27\,010 \\
\hline \hline
\end{tabular}
\caption{Cut flow in the $\ee\to\gamma a$ channel at $\sqs=240$~GeV and $\mathcal{L}_{\rm int}=10.8\abinv$ for $m_a=12$~GeV and $\fa=1$~TeV. The entries give the expected number of events after each step of the cut-based selection chosen for this point. The upper block is for $a\to\bb$, with the merged jet (R = 1.0),  and the lower one for $a\to\cc$ with resolved jets. $S_{\rm BP1}$ and $S_{\rm BP2}$ denote the signal events at BP1 and BP2, respectively.}
\label{tab:cfgamma}
\end{table}

For the decay into charm quarks, the photon variables are the same as for $a\to\bb$ and the dijet-mass peak is narrower, as Fig.~\ref{fig:gcc} shows. At BP1, the signal sample is three times smaller than the $a\to\bb$ signal, since $\BR(a\to\cc)=0.23$ against 0.72 for $a \to \bb$ at 12~GeV. At BP2, both branching ratios are equal to one and the two signal samples have the same size. The irreducible $\gamma\cc$ background is seven times larger than $\gamma\bb$ near $\Estar$, and the smaller $c$ score of the signal is less concentrated near one than the smaller $b$ score in Fig.~\ref{fig:gbb}\,(d). The optimal threshold is therefore loose, $\Min(P_{c,0},P_{c,1})>0.1$. It still rejects 99\% of the light-quark and 97\% of the $\gamma\bb$ events that pass the kinematic cuts, as shown in the lower block of Table~\ref{tab:cfgamma} and in the upper middle panel of Fig.~\ref{fig:sel}. The BDT, whose output appears in the lower middle panel of Fig.~\ref{fig:sel}, lowers the background from $2.7\times10^4$ to $7.5\times10^3$ events at a signal efficiency of 0.43. The reach in $\fa$ then rises from 31 to 43~TeV for BP1 and from 64 to 87~TeV for BP2.

\begin{table}[!b]
\centering
\renewcommand{\arraystretch}{1.25}
\setlength{\tabcolsep}{4.75pt}
\begin{tabular}{|c|c|c|c|c|c|c|c|c|c|c|}
\hline \hline
\multirow{2}{*}{Decay} & \multirow{2}{*}{$m_a$ [GeV]} & \multirow{2}{*}{Selection} & \multirow{2}{*}{Jets} &
\multirow{2}{*}{$S_{\rm BP1}$} & \multirow{2}{*}{$S_{\rm BP2}$} & \multirow{2}{*}{$\epsilon_S$} &
\multirow{2}{*}{$B$} & \multirow{2}{*}{$N_{\rm MC}$} & \multicolumn{2}{c|}{$\fa^{95\%}$ [TeV]} \\
\cline{10-11}
 & & & & & & & & & BP1 & BP2 \\
\hline \hline
\multirow{8}{*}{$a\to\bb$}
 & \multirow{2}{*}{12}  & cut-based & M & $1.04\times10^6$ & $1.41\times10^6$ & 0.463 & 4\,412 & 83 & 89.0 & 104 \\
 &                      & BDT       & M & $1.03\times10^6$ & $1.39\times10^6$ & 0.458 & 1\,540 & 30 & 115 & 133 \\
\cline{2-11}
 & \multirow{2}{*}{30}  & cut-based & R & $6.99\times10^5$ & $1.75\times10^6$ & 0.599 & 11\,455 & 217 & 57.5 & 91.1 \\
 &                      & BDT       & M & $6.35\times10^5$ & $1.59\times10^6$ & 0.544 & 5\,139 & 97 & 66.9 & 106 \\
\cline{2-11}
 & \multirow{2}{*}{50}  & cut-based & R & $3.22\times10^5$ & $1.64\times10^6$ & 0.611 & 12\,795 & 242 & 38.0 & 85.7 \\
 &                      & BDT       & R & $3.49\times10^5$ & $1.78\times10^6$ & 0.662 & 6\,356 & 117 & 47.1 & 106 \\
\cline{2-11}
 & \multirow{2}{*}{100} & cut-based & R & 72\,471 & $6.80\times10^5$ & 0.748 & $2.93\times10^5$ & 5\,303 & 8.26 & 25.3 \\
 &                      & BDT       & R & 63\,932 & $6.00\times10^5$ & 0.659 & $1.25\times10^5$ & 2\,249 & 9.60 & 29.4 \\
\hline
\multirow{8}{*}{$a\to\cc$}
 & \multirow{2}{*}{12}  & cut-based & R & $3.16\times10^5$ & $1.34\times10^6$ & 0.439 & 27\,279 & 914 & 31.2 & 64.1 \\
 &                      & BDT       & R & $3.09\times10^5$ & $1.31\times10^6$ & 0.429 & 7\,517 & 246 & 42.5 & 87.3 \\
\cline{2-11}
 & \multirow{2}{*}{30}  & cut-based & R & 72\,879 & $1.52\times10^6$ & 0.522 & 26\,914 & 900 & 15.0 & 68.7 \\
 &                      & BDT       & R & 41\,314 & $8.64\times10^5$ & 0.296 & 2\,676 & 90 & 20.1 & 91.8 \\
\cline{2-11}
 & \multirow{2}{*}{50}  & cut-based & R & 24\,009 & $1.35\times10^6$ & 0.504 & 24\,077 & 798 & 8.87 & 66.5 \\
 &                      & BDT       & R & 15\,506 & $8.72\times10^5$ & 0.326 & 4\,368 & 120 & 10.9 & 81.7 \\
\cline{2-11}
 & \multirow{2}{*}{100} & cut-based & R & 4\,871 & 85\,324 & 0.650 & $2.36\times10^5$ & 7\,575 & 2.26 & 9.46 \\
 &                      & BDT       & R & 4\,855 & 85\,051 & 0.648 & $1.03\times10^5$ & 3\,274 & 2.78 & 11.6 \\
\hline \hline
\end{tabular}
\caption{Expected signal and background events in the $\ee\to\gamma a$ channel at $\sqs=240$~GeV and $\mathcal{L}_{\rm int}=10.8\abinv$ after the cut-based and the BDT selections, for $m_a=12$, 30, 50 and 100~GeV. $S_{\rm BP1}$ and $S_{\rm BP2}$ denote the signal events at BP1 and BP2, respectively, for $\fa=1$~TeV. $\epsilon_S$ refers to the signal efficiency relative to $\sigma\times\BR\times\mathcal{L}_{\rm int}$, $B$  denotes the total background, and $N_{\rm MC}$ is the number of generated background events that pass the selection. The last two columns give the expected 95\% C.L. reach in $f_a$ for $c_{\tilde W}=c_q=1$, with statistical uncertainties only. The column ``Jets'' provides the reconstruction with the better expected reach, two resolved (R) jets from the exclusive Durham $k_T$ algorithm or one merged (M) jet with $R=1.0$.}
\label{tab:ygamma}
\end{table}

In Table~\ref{tab:ygamma}, we summarise the yields and the reach in $\fa$ at $\sqs=240$~GeV for the four ALP masses. For BP1, the reach for $a\to\bb$ falls from 115~TeV at 12~GeV to 9.6~TeV at 100~GeV. The branching ratio into quarks decreases with $m_a$, and the 100~GeV ALP lies close to the $Z$ peak of the radiative return, where the background is largest.  At BP2, the ALP decays only into the quark pair for $m_a<M_Z$. The reach in $f_a$ then exceeds 100~TeV for $a\to b\bar b$ and 80~TeV for $a\to c\bar c$ up to 50~GeV. The BDT raises the reach by up to 36\% over the cut-based selection. Merged jets serve $a\to\bb$ at the lowest masses, while for higher ALP masses, the resolved jets give better sensitivity. We next consider the $\Zlla$ production channel.

\subsection{ALP production in association with a $Z$ boson}
\label{sec:za}

In $\ee\to Za$ with $Z\to\ell^+\ell^-$ ($\ell=e,\mu$), the lepton pair fixes the four-momentum of the ALP through the recoil mass of Eqn.~\eqref{eq:mrec}. The channel probes $\gagZ$ and $\gaZZ$, and thus complements the photon channel.  For $\ell=e$, we consider the events with $|m_{ee}-M_Z|<15\,\Gamma_Z$ for this channel. The background $e^+e^-\to\ell^+\ell^-q\bar q$ includes $ZZ$ production and a low-mass continuum from virtual photons, and at $\sqrt{s}=365$~GeV the dileptonic decays of $t\bar t$. 
\begin{table}[!tbp]
\centering
\renewcommand{\arraystretch}{1.2}
\setlength{\tabcolsep}{2pt}
\begin{tabular}{|c|c|c|c|c|c|c|c|}
\hline \hline
 & & & $m_a$ [GeV] & 94~GeV\,/\,40$\abinv$ & 163~GeV\,/\,9.6$\abinv$ & 240~GeV\,/\,10.8$\abinv$ & 365~GeV\,/\,2.7$\abinv$ \\
\hline\hline
\multirow{16}{*}{Signal [fb]} & \multirow{8}{*}{$a\to\bb$} & \multirow{4}{*}{BP1}
      & 12  & 3.27   & 18.73 & 28.33 & 33.91 \\
 & &  & 30  & 0.112  & 7.75  & 14.34 & 17.91 \\
 & &  & 50  & -     & 1.81  & 6.14  & 8.45 \\
 & &  & 100 & -     & $<10^{-3}$ & 0.765 & 1.95 \\
\cline{3-8}
 & & \multirow{4}{*}{BP2}
      & 12  & 3.74   & 28.07 & 45.65 & 56.36 \\
 & &  & 30  & 0.238  & 21.54 & 42.86 & 55.20 \\
 & &  & 50  & -     & 10.22 & 37.23 & 52.80 \\
 & &  & 100 & -     & $<10^{-3}$ & 8.55 & 22.48 \\
\cline{2-8}
 & \multirow{8}{*}{$a\to\cc$} & \multirow{4}{*}{BP1}
      & 12  & 1.04   & 5.98  & 9.05  & 10.83 \\
 & &  & 30  & 0.0134 & 0.928 & 1.72  & 2.15 \\
 & &  & 50  & -     & 0.164 & 0.555 & 0.763 \\
 & &  & 100 & -     & $<10^{-3}$ & 0.0591 & 0.151 \\
\cline{3-8}
 & & \multirow{4}{*}{BP2}
      & 12  & 3.74   & 28.07 & 45.65 & 56.36 \\
 & &  & 30  & 0.238  & 21.54 & 42.86 & 55.20 \\
 & &  & 50  & -     & 10.22 & 37.23 & 52.80 \\
 & &  & 100 & -     & $<10^{-3}$ & 1.23 & 3.24 \\
\hline
\multirow{5}{*}{\shortstack{Background\\{}[fb]}}
 & \multicolumn{3}{l|}{$\ell\ell\bb$}  & 6.857 & 19.37 & 56.72 & 41.37 \\
 & \multicolumn{3}{l|}{$\ell\ell\cc$}  & 142.5 & 98.28 & 88.29 & 58.84 \\
 & \multicolumn{3}{l|}{$\ell\ell\sbs$} & 27.75 & 31.42 & 51.92 & 37.57 \\
 & \multicolumn{3}{l|}{$\ell\ell jj$}  & 170.3 & 129.7 & 140.4 & 96.43 \\
 & \multicolumn{3}{l|}{$t\bar t$, dileptonic} & - & - & - & 21.46 \\
\hline\hline
\end{tabular}
\caption{Cross sections in the $Z(\to\ell^+\ell^-)\,a$ channel ($\ell=e,\mu$) at the four FCC-ee collision energies, with the corresponding integrated luminosities. The signal rows give $\sigma(\ee\to Za)\times\BR(Z\to\ell^+\ell^-)\times\BR(a\to\qq)$ in fb for $\fa=1$~TeV, with one quark coefficient set to one. At $\sqs=94$~GeV, the $Z$ boson is off-shell, with $m_{\ell\ell}\le\sqs-m_a$, and a dash marks the points that are closed. The background rows give the SM cross sections in fb.}
\label{tab:xsz}
\end{table}
In Table~\ref{tab:xsz}, we list the cross sections of the signal and background processes. Unlike in the photon channel, the signal increases with $\sqs$ as the phase space of Eqn.~\eqref{eq:sigmaZ} opens. It drops to a few fb at $\sqs=94$~GeV, where the $Z$ boson is off-shell. At $\sqs=240$~GeV, the signal is at least six times smaller than in the photon channel, while the total background is twenty times smaller.

\begin{figure}[!tbp]
\centering
\includegraphics[width=0.75\textwidth]{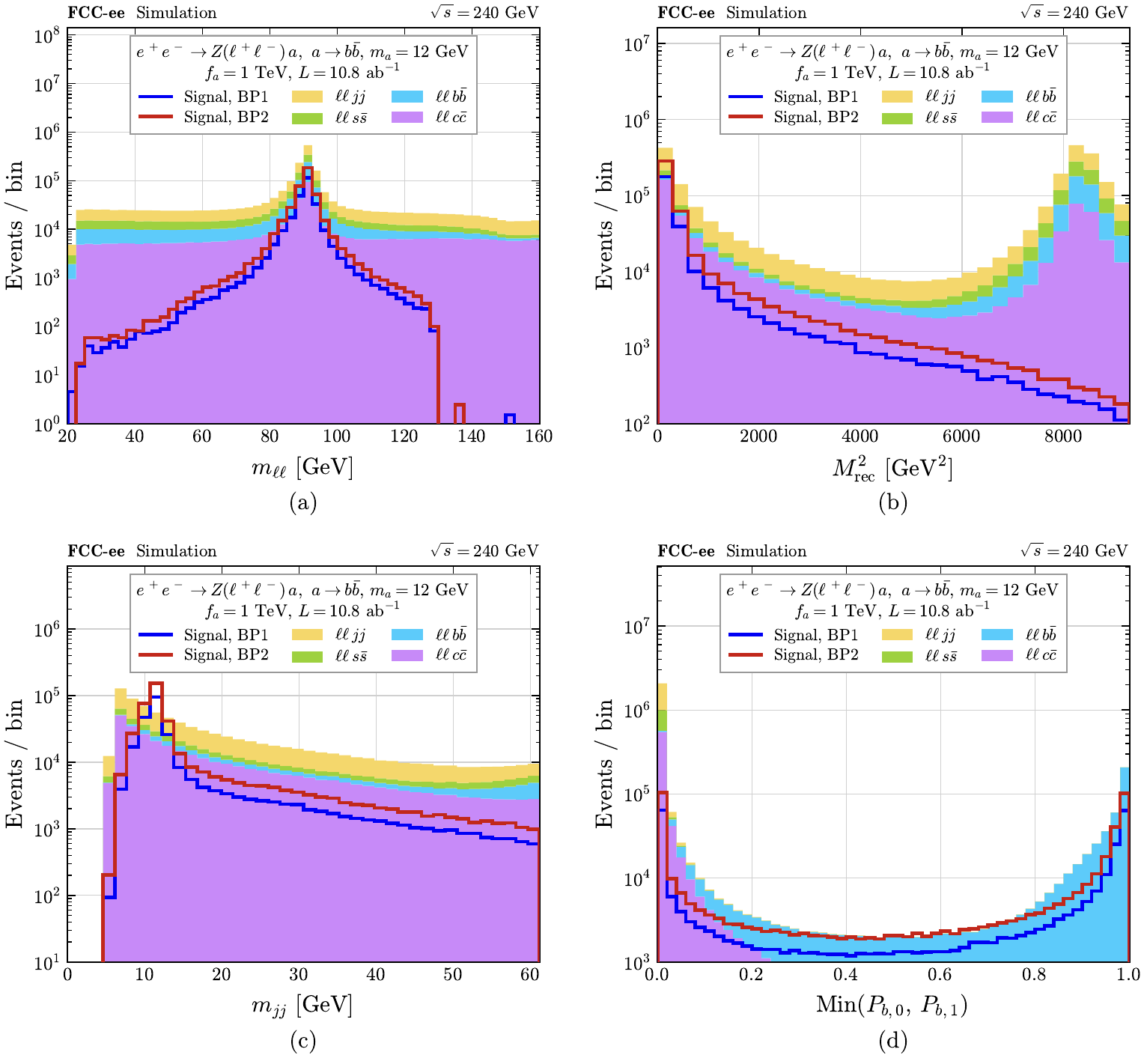}
\caption{Expected number of events per bin for (a) the dilepton invariant mass $m_{\ell\ell}$, (b) the squared mass recoiling against the lepton pair, $\Mrec^2$, (c) the dijet invariant mass $m_{jj}$ and (d) the smaller of the $b$-tag scores of the two jets, $\Min(P_{b,0},P_{b,1})$, in $\ee\to Z(\to\ell^+\ell^-)\,a$ with $a\to\bb$ and $m_a=12$~GeV at $\sqs=240$~GeV and $\mathcal{L}_{\rm int}=10.8\abinv$. The SM backgrounds are $\ell\ell\cc$ (violet), $\ell\ell\bb$ (light blue), $\ell\ell\sbs$ (green) and $\ell\ell jj$ (yellow). The signal is shown for $\fa=1$~TeV at BP1 (blue) and BP2 (crimson red).}
\label{fig:zbb}
\end{figure}

\begin{table}[!b]
\centering
\renewcommand{\arraystretch}{1.25}
\setlength{\tabcolsep}{5.75pt}
\begin{tabular}{|l|c|c|c|c|c|c|c|}
\hline \hline
$a\to\bb$ & $S_{\rm BP1}$ & $S_{\rm BP2}$ & $\ell\ell\bb$ & $\ell\ell\cc$ & $\ell\ell\sbs$ & $\ell\ell jj$ & $B$ \\
\hline \hline
All events & $3.06\times10^{5}$ & $4.93\times10^{5}$ & $6.13\times10^{5}$ & $9.53\times10^{5}$ & $5.61\times10^{5}$ & $1.52\times10^{6}$ & $3.64\times10^{6}$ \\
Baseline & $2.60\times10^{5}$ & $4.20\times10^{5}$ & $5.03\times10^{5}$ & $6.06\times10^{5}$ & $4.18\times10^{5}$ & $1.03\times10^{6}$ & $2.56\times10^{6}$ \\
Loose signal region & $2.59\times10^{5}$ & $4.18\times10^{5}$ & $3.96\times10^{5}$ & $3.31\times10^{5}$ & $2.99\times10^{5}$ & $6.32\times10^{5}$ & $1.66\times10^{6}$ \\
$M_{\rm rec}$ window & $2.34\times10^{5}$ & $3.78\times10^{5}$ & 13\,130 & 81\,280 & 18\,100 & $1.01\times10^{5}$ & $2.14\times10^{5}$ \\
$m_{\ell\ell}$ window & $1.93\times10^{5}$ & $3.11\times10^{5}$ & 4\,205 & 24\,390 & 5\,367 & 30\,260 & 64\,210 \\
$m_{J}$ window & $1.40\times10^{5}$ & $2.25\times10^{5}$ & 724 & 3\,781 & 753 & 4\,477 & 9\,734 \\
Min $P_b>0.3$ & $1.05\times10^{5}$ & $1.69\times10^{5}$ & 419 & 41 & 0 & 0.842 & 461 \\
\hline\hline
$a\to\cc$ & $S_{\rm BP1}$ & $S_{\rm BP2}$ & $\ell\ell\bb$ & $\ell\ell\cc$ & $\ell\ell\sbs$ & $\ell\ell jj$ & $B$ \\
\hline \hline
All events & 97\,720 & $4.93\times10^{5}$ & $6.13\times10^{5}$ & $9.53\times10^{5}$ & $5.61\times10^{5}$ & $1.52\times10^{6}$ & $3.64\times10^{6}$ \\
Baseline & 83\,320 & $4.20\times10^{5}$ & $5.03\times10^{5}$ & $6.06\times10^{5}$ & $4.18\times10^{5}$ & $1.03\times10^{6}$ & $2.56\times10^{6}$ \\
Loose signal region & 83\,040 & $4.19\times10^{5}$ & $3.96\times10^{5}$ & $3.32\times10^{5}$ & $2.99\times10^{5}$ & $6.33\times10^{5}$ & $1.66\times10^{6}$ \\
$M_{\rm rec}$ window & 75\,020 & $3.78\times10^{5}$ & 13\,140 & 81\,340 & 18\,110 & $1.01\times10^{5}$ & $2.14\times10^{5}$ \\
$m_{\ell\ell}$ window & 67\,830 & $3.42\times10^{5}$ & 5\,205 & 30\,520 & 6\,726 & 37\,680 & 80\,130 \\
$m_{J}$ window & 48\,550 & $2.45\times10^{5}$ & 593 & 2\,984 & 625 & 3\,664 & 7\,866 \\
Min $P_c>0.3$ & 25\,890 & $1.31\times10^{5}$ & 8.42 & 1\,068 & 1.68 & 7.58 & 1\,086 \\
\hline \hline
\end{tabular}
\caption{Cut flow in the $Z(\to\ell^+\ell^-)\,a$ channel at $\sqs=240$~GeV and $\mathcal{L}_{\rm int}=10.8\abinv$ for $m_a=12$~GeV and $\fa=1$~TeV. The entries give the expected number of events after each step of the cut-based selection chosen for this point. The upper block is for $a\to\bb$ and the lower one for $a\to\cc$. $S_{\rm BP1}$ and $S_{\rm BP2}$ denote the signal events at BP1 and BP2, respectively.}
\label{tab:cfz}
\end{table}

The $Z$ candidate is the same-flavour, opposite-charge pair of isolated leptons with the mass closest to $M_Z$. For the baseline selection, we require $p_T^\ell>6$~GeV, $|\eta_\ell|<2.5$, $m_{\ell\ell}>22$~GeV and a hadronic mass above 6~GeV. This keeps 85\% of the signal. In Fig.~\ref{fig:zbb}, we show the discriminating variables for $a\to\bb$ with $m_a=12$~GeV at $\sqs=240$~GeV, after the baseline selection. Some key features that emerge from these distributions are the following:
\begin{itemize}\setlength{\itemsep}{0pt}
\item The dilepton mass in Fig.~\ref{fig:zbb}\,(a) peaks at $M_Z$ for the signal, in which the lepton pair comes from an on-shell $Z$ boson. The backgrounds show the same peak from $ZZ$ production, on top of a flat component from virtual photons. A window around $M_Z$ keeps 82\% of the signal and 30\% of the background that pass the $\Mrec$ window.
\item A shift $\delta E_{\ell\ell}$ of the pair energy changes $M_{\rm rec}^2$ by $2\sqrt{s}\,\delta E_{\ell\ell}$, i.e. by 480~GeV$^2$ per GeV at $\sqrt{s}=240$~GeV, so that the lepton resolution gives the peak a width of a few hundred GeV$^2$.
\item The dijet mass in Fig.~\ref{fig:zbb}\,(c) provides a second measurement of $m_a$. It serves as an important variable to distinguish the signal from the background.
\item The smaller $b$ score in Fig.~\ref{fig:zbb}\,(d) lies close to one for the signal and for $\ell\ell\bb$, and close to zero for the other backgrounds. On the two subjets of the merged jet, the requirement $\Min(P_{b,0},P_{b,1})>0.3$ rejects 99\% of the $\ell \ell \bar{c}c$ events, all generated $\ell \ell \bar{s}s$ events and all but one generated $\ell \ell jj$ event that pass the kinematic requirements.
\end{itemize}

In Table~\ref{tab:cfz} and in the upper right panel of Fig.~\ref{fig:sel}, we present the effect of the cut-based selection for the signal sample with $m_a=12$~GeV and for the backgrounds, with the merged jet that the optimisation prefers at this mass. After all requirements, 34\% of the signal survives over $4.6\times10^2$ background events, about 90\% of which are $\ell\ell\bb$. In the lower right panel of Fig.~\ref{fig:sel}, we show the BDT output. On the test sample, the BDT increases the signal efficiency from 0.34 to 0.49 and lowers the background from 467 to 202 events. The reach in $\fa$ thus grows from 49 to 71~TeV for BP1 and from 62 to 91~TeV for BP2. For the $a\to\cc$ decay mode, the BDT raises the reach in $\fa$ from 20 to 32~TeV for BP1 and from 44 to 72~TeV for BP2. 
\begin{table}[!tbp]
\centering
\renewcommand{\arraystretch}{1.25}
\setlength{\tabcolsep}{4.75pt}
\begin{tabular}{|c|c|c|c|c|c|c|c|c|c|c|}
\hline \hline
\multirow{2}{*}{Decay} & \multirow{2}{*}{$m_a$ [GeV]} & \multirow{2}{*}{Selection} & \multirow{2}{*}{Jets} &
\multirow{2}{*}{$S_{\rm BP1}$} & \multirow{2}{*}{$S_{\rm BP2}$} & \multirow{2}{*}{$\epsilon_S$} &
\multirow{2}{*}{$B$} & \multirow{2}{*}{$N_{\rm MC}$} & \multicolumn{2}{c|}{$\fa^{95\%}$ [TeV]} \\
\cline{10-11}
 & & & & & & & & & BP1 & BP2 \\
\hline \hline
\multirow{8}{*}{$a\to\bb$}
 & \multirow{2}{*}{12}  & cut-based & M & $1.04\times10^5$ & $1.68\times10^5$ & 0.341 & 467 & 239 & 48.9 & 62.1 \\
 &                      & BDT       & M & $1.49\times10^5$ & $2.40\times10^5$ & 0.486 & 202 & 105 & 71.4 & 90.6 \\
\cline{2-11}
 & \multirow{2}{*}{30}  & cut-based & M & 51\,435 & $1.54\times10^5$ & 0.332 & 337 & 175 & 37.2 & 64.2 \\
 &                      & BDT       & M & 57\,582 & $1.72\times10^5$ & 0.372 & 97.6 & 51 & 52.8 & 91.2 \\
\cline{2-11}
 & \multirow{2}{*}{50}  & cut-based & R & 29\,759 & $1.80\times10^5$ & 0.448 & 264 & 138 & 30.0 & 73.8 \\
 &                      & BDT       & R & 28\,716 & $1.74\times10^5$ & 0.433 & 123 & 64 & 35.3 & 87.0 \\
\cline{2-11}
 & \multirow{2}{*}{100} & cut-based & R & 3\,962 & 44\,322 & 0.480 & 3\,631 & 1\,893 & 5.76 & 19.3 \\
 &                      & BDT       & R & 3\,597 & 40\,242 & 0.436 & 1\,554 & 811 & 6.77 & 22.6 \\
\hline
\multirow{8}{*}{$a\to\cc$}
 & \multirow{2}{*}{12}  & cut-based & M & 25\,994 & $1.31\times10^5$ & 0.266 & 1\,132 & 476 & 19.7 & 44.2 \\
 &                      & BDT       & M & 31\,309 & $1.58\times10^5$ & 0.320 & 226 & 95 & 31.9 & 71.6 \\
\cline{2-11}
 & \multirow{2}{*}{30}  & cut-based & M & 5\,793 & $1.45\times10^5$ & 0.312 & 1\,268 & 538 & 9.03 & 45.1 \\
 &                      & BDT       & M & 8\,747 & $2.18\times10^5$ & 0.471 & 524 & 222 & 13.8 & 68.8 \\
\cline{2-11}
 & \multirow{2}{*}{50}  & cut-based & R & 2\,349 & $1.58\times10^5$ & 0.392 & 864 & 364 & 6.31 & 51.7 \\
 &                      & BDT       & R & 2\,158 & $1.45\times10^5$ & 0.360 & 212 & 89 & 8.51 & 69.7 \\
\cline{2-11}
 & \multirow{2}{*}{100} & cut-based & R & 265 & 5\,534 & 0.415 & 2\,813 & 1\,212 & 1.59 & 7.25 \\
 &                      & BDT       & R & 273 & 5\,705 & 0.428 & 1\,454 & 616 & 1.90 & 8.66 \\
\hline \hline
\end{tabular}
\caption{Expected signal and background events in the $Z(\to\ell^+\ell^-)\,a$ channel at $\sqs=240$~GeV and $\mathcal{L}_{\rm int}=10.8\abinv$ after the cut-based and the BDT selections, for $m_a=12$, 30, 50 and 100~GeV. $S_{\rm BP1}$ and $S_{\rm BP2}$ denote the signal events at BP1 and BP2, respectively, for $\fa=1$~TeV. $\epsilon_S$ refers to the signal efficiency relative to $\sigma\times\BR\times\mathcal{L}_{\rm int}$, $B$ denotes the total background, and $N_{\rm MC}$ is the number of generated background events that pass the selection. The last two columns give the expected 95\% C.L. reach in $\fa$ for $\cW=c_q=1$, with statistical uncertainties only. The column ``Jets'' provides the reconstruction with the better expected reach, two resolved (R) jets or one merged (M) jet with $R=1.0$.}
\label{tab:yz}
\end{table}
In Table~\ref{tab:yz}, we summarise the results of both selection criteria. After the BDT selection for $a\to\bb$ with $m_a=12$~GeV at $\sqs=240$~GeV, the $\Zlla$ channel has seven times fewer signal events than the photon channel, $1.5\times10^5$ against $1.0\times10^6$ at BP1. Its background is eight times smaller, with 202 against 1\,540 events. 
The signal scales as $1/f_a^2$, so that Eqn.~\eqref{eq:zexcl} gives a reach $f_a\propto(S/\sqrt{B})^{1/2}$ for $S\ll B$, with $S$ the yield for $f_a=1$~TeV. The photon channel therefore gives the better sensitivity, with 115 (133)~TeV against 71 (91)~TeV for $a\to\bb$ and 43 (87)~TeV against 32 (72)~TeV for $a\to\cc$ at BP1 (BP2). Having obtained the yields of the two channels, we are now ready to present the projected sensitivity of the FCC-ee to the ALP signals.

\section{Projected sensitivity and constraints}
\label{sec:results}

In this section, we present the implications of the yields of section~\ref{sec:channels} for the couplings of the ALP. We first compare the two analysis methods, namely the cut-based analysis and the multivariate analysis. We then present the reach in $\fa$ and in the ALP-quark couplings, and compare the latter with the existing constraints. Next, we present the constraints on the ALP couplings with the electroweak gauge bosons. Finally, we probe the flavour structure of the quark couplings using ratios of the decay rates.

\subsection{Performance of the cut-based selection and multivariate BDT methods}
\label{sec:roc}

\begin{figure}[!t]
\centering
\includegraphics[width=14.cm, height=7cm]{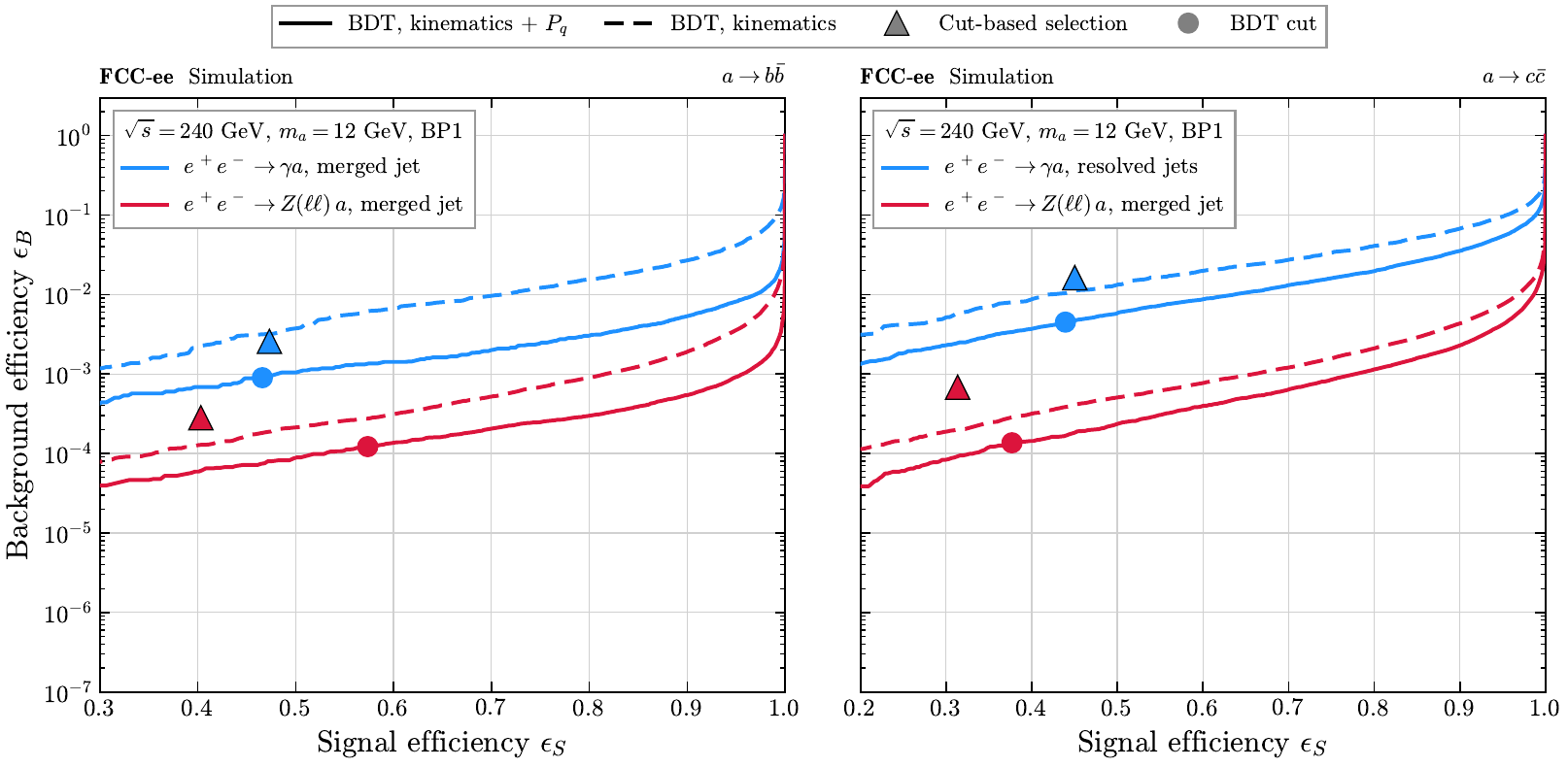}
\caption{Background efficiency $\epsilon_B$ against signal efficiency $\epsilon_S$ at $\sqs=240$~GeV for $m_a=12$~GeV and BP1, with the jet reconstruction of Tables VI and ~\ref{tab:yz}, for $a\to\bb$ (left) and $a\to\cc$ (right), in $\ee\to\gamma a$ (blue) and $\ee\to Z(\to\ell^+\ell^-)\,a$ (red). Both efficiencies refer to the loose signal region and are evaluated on the test sample. The solid lines show the BDT trained with the kinematic variables and the flavour-tagging scores. The dashed lines show the BDT trained with the kinematic variables only. The triangles mark the cut-based selection and the filled circles the working point of the BDT.} 
\label{fig:roc}
\end{figure}

In Fig.~\ref{fig:roc}, we compare the two selections in the $\gamma a$ and $Z(\ell\ell)a$ channels, for the decays $a\to b\bar b$ and $a\to c\bar c$ with $m_a=12$~GeV at $\sqrt{s}=240$~GeV. The figure shows the background efficiency $\epsilon_B$ as a function of the signal efficiency $\epsilon_S$. Both efficiencies are relative to the loose signal region of section~\ref{sec:selection}. For each channel, the figure contains the BDT of our analysis, which includes the kinematic variables and the flavour-tagging scores as input features, and a second BDT trained with the kinematic variables alone. The comparison of the two curves isolates the contribution of the tagger, and the markers place the cut-based selection and the working point of the BDT on the same scale. For each case, we use the jet reconstruction of Tables~\ref{tab:ygamma} and~\ref{tab:yz}. This is the merged jet, except for $\gamma a$ with $a \to c\bar{c}$, where the jets are resolved. The following features stand out from Fig.~\ref{fig:roc}:
\begin{itemize}\setlength{\itemsep}{0pt}
\item The tagging scores lower $\epsilon_B$ at fixed $\epsilon_S$ by a factor of about three for $\gamma a$ with $a\to\bb$ and by a factor of about two in the other three cases. In the first case, the jet flavour tag removes the $\gamma\cc$, $\gamma\sbs$ and $\gamma jj$ events, which make up 80\% of the background cross section at $\sqs=240$~GeV, and leaves $\gamma\bb$ as the irreducible background.
\item In the $\gamma a$ channel, the cut-based selection, which also uses the tag, lies between the two curves for $a\to\bb$. At the same $\epsilon_S$, its $\epsilon_B$ is 0.8 times that of the kinematic BDT and 2.7 times that of the full BDT. For $a\to\cc$, it lies 1.5 times above the kinematic BDT and 3.5 times above the full one.
\item In the $\Zlla$ channel, the cut-based selection lies above both curves, by factors of two ($a\to\bb$) and three ($a\to\cc$) with respect to the kinematic BDT, and of five and seven with respect to the full BDT. The multivariate analysis therefore gains most in this channel, in line with the reach in Tables~\ref{tab:ygamma} and~\ref{tab:yz}.
\end{itemize}
We therefore use the BDT selection for all results that follow.

\subsection{Reach in $\fa$ and in the quark couplings}
\label{sec:reach}

We now translate the yields of the BDT selection method into a reach in the parameters of the ALP. Since the ALP is produced through its couplings to the gauge bosons and decays through its couplings to the quarks, we first fix all Wilson coefficients at their benchmark values, $\cW=c_q=1$ with $\cB=0$ (BP1) or $-0.305$ (BP2), and estimate the reach as a lower limit on $\fa$. In Table~\ref{tab:reach}, we present the expected 95\% C.L. reach in $\fa$ for $m_a=12$~GeV in the three channels at the four collision energies. The numbers in parentheses include a 1\% uncertainty on the background normalisation, $\sigma_B=0.01\,B$. For these, we use the extension of Eqn.~\eqref{eq:zexcl} to a background that is known with the uncertainty $\sigma_B$~\cite{Cowan:2010js}. The table illustrates the following features:
\begin{itemize}\setlength{\itemsep}{0pt}
\item The $\gamma a$ channel at $\sqs=94$~GeV gives the largest reach, $\fa=776$ (1185)~TeV for $a\to\bb$ and 292 (788)~TeV for $a\to\cc$ at BP1 (BP2), respectively. The nearly resonant production gives $\sigma\times\BR=18$~pb for $a\to\bb$ at BP1, against 0.2~pb at $\sqs=240$~GeV, and this run has the largest luminosity. BP2 gives the larger reach because near the $Z$ pole the rate follows $\gagZ\propto(\cW-\cB)$, and its branching ratio into quarks is one.
\item Above the $Z$ pole, the three runs of the $\gamma a$ channel give similar values, close to 100~TeV for $a\to\bb$ at BP1, since the cross section depends only weakly on $\sqs$ there.
\item The $\Zlla$ channel is most sensitive at $\sqs=240$~GeV, with 71 (91)~TeV for $a\to\bb$ and 32 (72)~TeV for $a\to\cc$ at BP1 (BP2), respectively. At $\sqs=94$~GeV, where the $Z$ boson is off-shell, it reaches 19 (21)~TeV.
\item The $\ee a$ channel reaches 71 (102)~TeV for $a\to\bb$ at $\sqs=94$~GeV for BP1 (BP2). There, the $s$-channel production through the $Z$ resonance dominates, in which a virtual photon produces the electron pair. Above the pole, photon fusion dominates, which vanishes at BP2, and the reach is at most 40~TeV.
\end{itemize}
\begin{table}[!b]
\centering
\renewcommand{\arraystretch}{1.25}
\setlength{\tabcolsep}{10pt}
\begin{tabular}{|c|c|c|c|c|c|c|}
\hline \hline
Channel & Decay & BP & 94~GeV & 163~GeV & 240~GeV & 365~GeV \\
\hline \hline
\multirow{4}{*}{$\gamma a$} & \multirow{2}{*}{$\bb$} & BP1 & 776 (392) & 107 (103) & 115 (111) & 88.5 (87.7) \\
 & & BP2 & 1185 (597) & 135 (129) & 133 (129) & 99.1 (98.2) \\
\cline{2-7}
 & \multirow{2}{*}{$\cc$} & BP1 & 292 (184) & 42.1 (40.6) & 42.5 (37.0) & 31.7 (30.9) \\
 & & BP2 & 788 (496) & 93.4 (90.2) & 87.3 (76.1) & 62.8 (61.3) \\
\hline
\multirow{4}{*}{$\Zlla$} & \multirow{2}{*}{$\bb$} & BP1 & 19.3 (17.4) & 41.8 (41.4) & 71.4 (71.1) & 67.4 (67.4) \\
 & & BP2 & 20.7 (18.7) & 51.2 (50.7) & 90.6 (90.2) & 86.9 (86.8) \\
\cline{2-7}
 & \multirow{2}{*}{$\cc$} & BP1 & 7.19 (5.44) & 18.0 (17.8) & 31.9 (31.7) & 29.4 (29.3) \\
 & & BP2 & 13.6 (10.3) & 39.1 (38.6) & 71.6 (71.3) & 67.1 (66.9) \\
\hline
\multirow{4}{*}{$\ee a$} & \multirow{2}{*}{$\bb$} & BP1 & 71.0 (69.9) & 20.7 (20.5) & 37.3 (37.2) & 40.0 (40.0) \\
 & & BP2 & 102 (101) & 14.0 (13.9) & 22.4 (22.3) & 32.2 (32.2) \\
\cline{2-7}
 & \multirow{2}{*}{$\cc$} & BP1 & 29.7 (28.9) & 7.83 (7.72) & 16.4 (16.3) & 17.2 (17.2) \\
 & & BP2 & 77.8 (75.9) & 11.3 (11.3) & 18.1 (18.0) & 24.6 (24.6) \\
\hline \hline
\end{tabular}
\caption{Expected 95\% C.L. reach in $\fa$ (in TeV) for $m_a=12$~GeV and $\cW=c_q=1$, with the BDT selection, in the three production channels at the four FCC-ee collision energies, for $a\to\bb$ and $a\to\cc$ at BP1 and BP2. The first number includes statistical uncertainties only. The number in parentheses includes in addition a 1\% uncertainty on the background normalisation.}
\label{tab:reach}
\end{table}
The $\gamma a$ channel at $\sqs=94$~GeV therefore gives the strongest reach of all collision energies and channels, and it determines their combination, which we form by adding the $Z_{\rm excl}^2$ of the individual selections. The combination gives 777 (1185)~TeV for $a\to\bb$ at BP1 (BP2) and 292~TeV for $a\to\cc$ at BP1, i.e. $1/\fa<1.3\times10^{-3}\TeVinv$ and $3.4\times10^{-3}\TeVinv$ at BP1. The reach falls with the ALP mass, to 408, 171 and 11~TeV for $a\to\bb$ at $m_a=30$, 50 and 100~GeV. This decrease is due to the following. The phase space of the production at $\sqs=94$~GeV shrinks, the background after the selection at this collision energy grows from $1.5\times10^5$ to $5.0\times10^5$ events between 12 and 50~GeV, and at BP1 the branching ratio into quarks falls. At $m_a=100$~GeV, the run at $\sqs=94$~GeV is closed, the signal lies close to the radiative return to the $Z$ boson, and the runs above the pole determine the reach.

It is worth noting that a 1\% uncertainty on the background normalisation halves the combined reach at 12~GeV, to 393~TeV for $a\to\bb$ and 184~TeV for $a\to\cc$. At $\sqs=94$~GeV, the background after the selection amounts to $1.5\times10^5$ events for $a\to\bb$, so that 1\% of it is four times its statistical fluctuation. Above the $Z$ pole, the effect is at most 4\% for $a\to\bb$ and 13\% for $a\to\cc$ in the $\gamma a$ channel, and about 1\% or less in the two channels with leptons, where only a few hundred background events remain. The control of the $\gamma\qq$ background at the $Z$ pole at the per-cent level or better is thus the decisive experimental requirement of this search.
\begin{figure}[!tbp]
\centering
\includegraphics[width=0.49\textwidth]{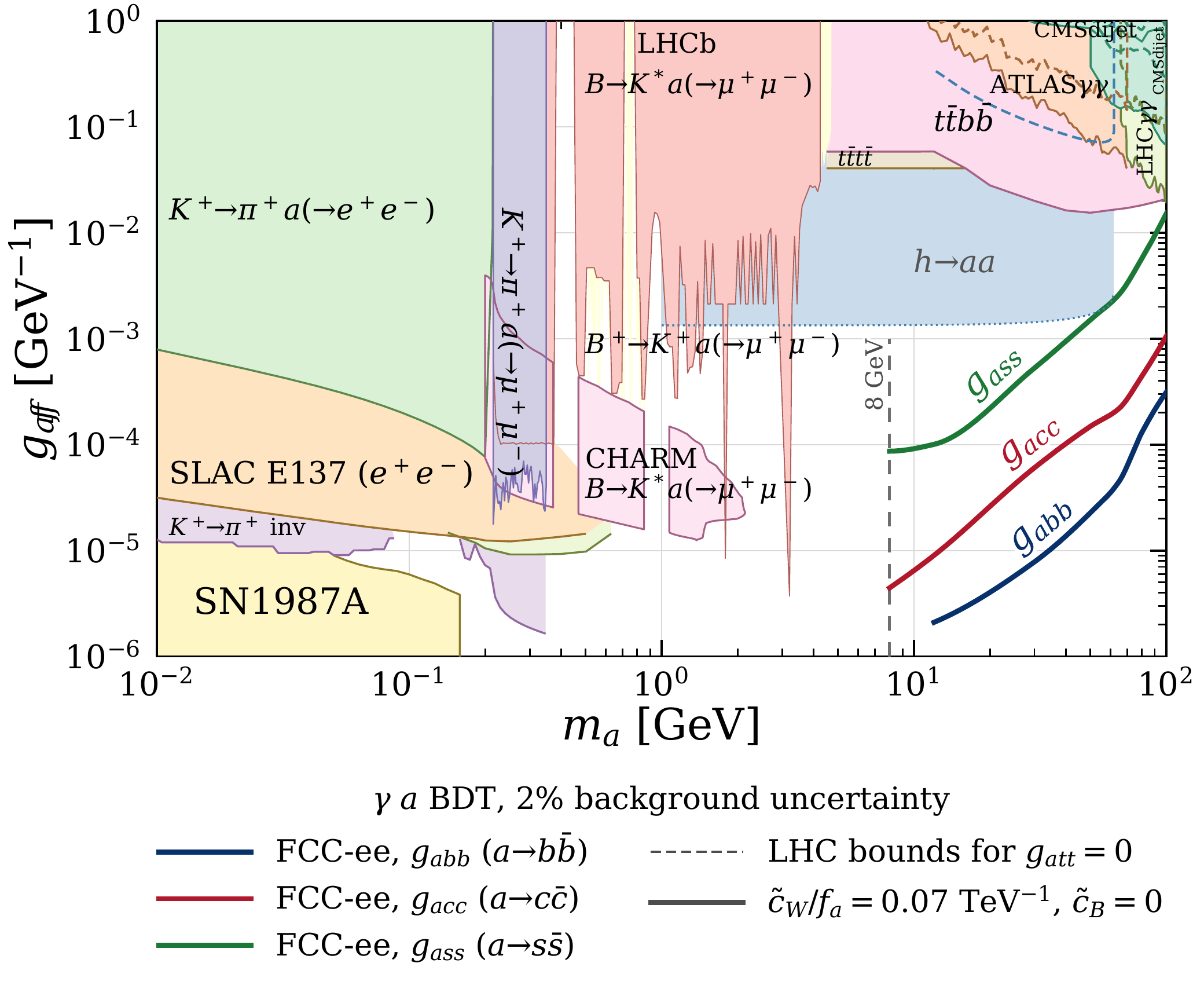}\hfill
\includegraphics[width=0.49\textwidth]{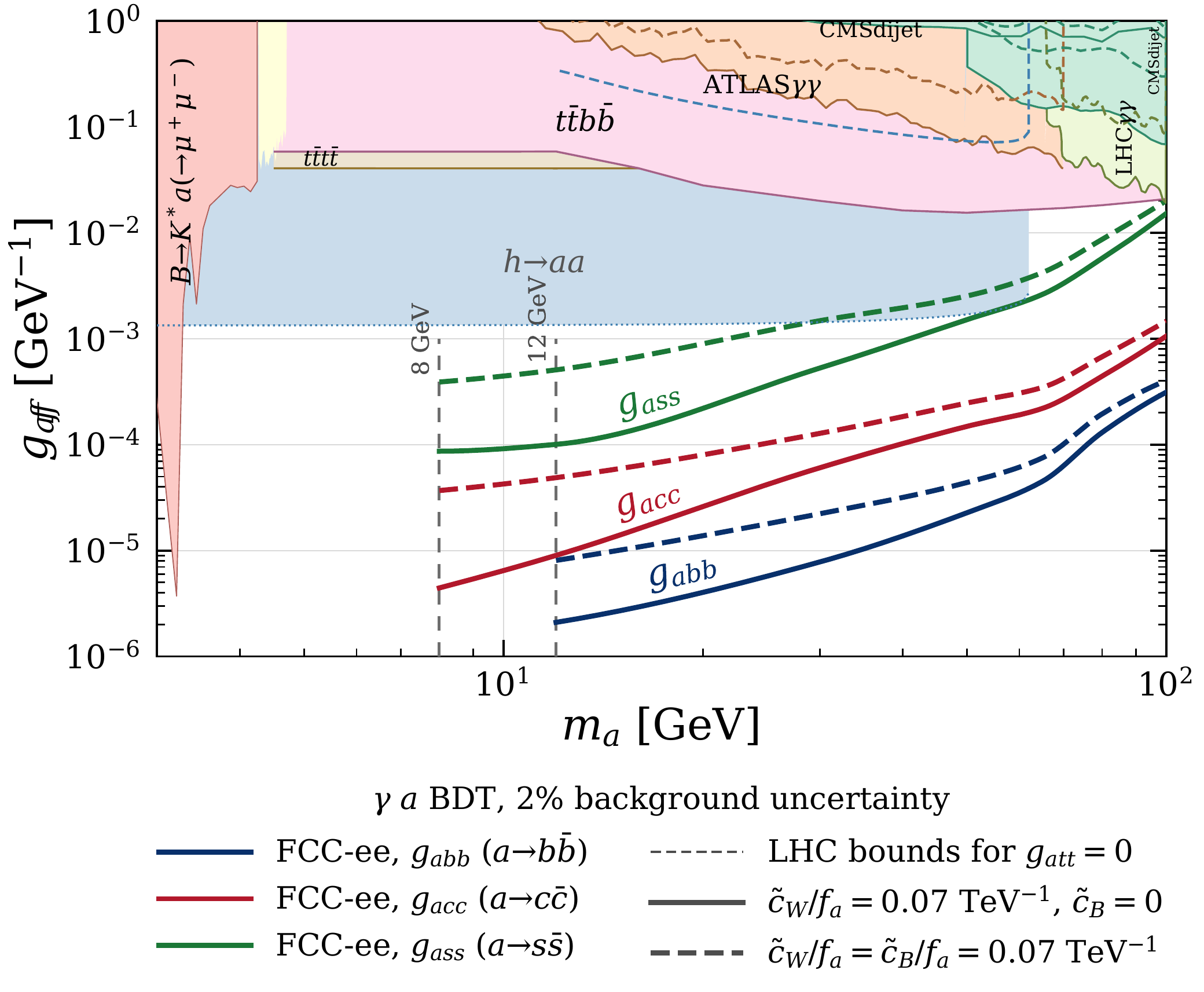}
\caption{Expected 95\% C.L. sensitivity of the FCC-ee to the $g_{aff}=c_q/\fa$ couplings of the ALP to bottom ($g_{abb}$, blue), charm ($g_{acc}$, red) and strange quarks ($g_{ass}$, green), as a function of $m_a$. The left panel gives the constraints for $m_a$ from 0.01 to 100~GeV, and the right panel a magnified view from 3 to 100~GeV. The FCC-ee curves are obtained from $\ee\to\gamma a$ with $a\to\qq$ by combining the four runs, with the BDT selection and a 2\% uncertainty on the background normalisation of each run, for $\cW/\fa=0.07\TeVinv$ and $\cB=0$ (solid lines, both panels) or $\cB/\fa=0.07\TeVinv$, i.e. $\gagZ=0$ (thick dashed lines, right panel). The $g_{abb}$ curves start at $m_a=12$~GeV and the $g_{acc}$ and $g_{ass}$ curves at 8~GeV, marked by the vertical grey lines. The shaded regions are existing constraints on a coupling $g_{aff}$ common to all fermions, with no tree-level couplings of the ALP to the gauge bosons~\cite{Bharucha,Adhikary}. The $h\to aa$ region has a dotted outline because a dimension-six Higgs-ALP coupling can cancel it. The thin dashed lines are the LHC bounds for $g_{att}=0$ between 12 and 100~GeV~\cite{Adhikary}. The assumptions for each region are described in the text.} 
\label{fig:gaff}
\end{figure}
The values in Table~\ref{tab:reach} refer to fixed ratios of the coefficients. To isolate the quark couplings, we show in Fig.~\ref{fig:gaff} the expected 95\% C.L. reach in $g_{aqq}=c_q/\fa$, for $q=b$, $c$ and $s$, from $\ee\to\gamma a$ with $a\to\qq$, and compare it with existing constraints on the ALP-fermion coupling. We combine the four runs with the BDT selection and a 2\% uncertainty on the background normalisation of each run, and evaluate $\Gamma(a\to\qq)$ with the running mass $\mbar_q(m_a)$ and QCD corrections, Eqn.~\eqref{eq:gammaqq}. We fix $\cW/\fa=0.07\TeVinv$, a value for which the reach extends to 100~GeV for all three flavours, and show $\cB=0$ (solid) and $\cB=\cW$ (dashed, right panel), the direction where $\gagZ$ vanishes. For these couplings, $\Gamma(a\to\gamma\gamma)\gg\Gamma(a\to\qq)$ below about 65~GeV. The production cross section and $\Gamma(a\to\gamma\gamma)$ then both scale as $(\cW/\fa)^2$, and the signal rate, $\sigma\,\Gamma(a\to\qq)/\Gamma(a\to\gamma\gamma)$, depends on $g_{aqq}$ and on the ratio $\cB/\cW$ only. Some salient features that emerge from Fig.~\ref{fig:gaff} are the following:
\begin{itemize}\setlength{\itemsep}{0pt}
\item For $\cB=0$, the reach is $g_{abb}<2.1\times10^{-6}\GeVinv$ at $m_a=12$~GeV, $g_{acc}<4.4\times10^{-6}\GeVinv$ and $g_{ass}<8.7\times10^{-5}\GeVinv$ at 8~GeV. It weakens to $3.1\times10^{-4}$, $1.1\times10^{-3}$ and $1.5\times10^{-2}\GeVinv$ at 100~GeV. Since $\Gamma(a\to\qq)\propto g_{aqq}^2\,\mbar_q^2$, the spacing of the curves follows the quark masses. At 12~GeV, $g_{acc}/g_{abb}\approx4.3$ and $g_{ass}/g_{abb}\approx48$, close to $\mbar_b/\mbar_c=4.5$ and $\mbar_b/\mbar_s=54$.
\item For $\cB=\cW$, the curves lie higher, by factors of 3.8 for $g_{abb}$ at 12~GeV and of 8 and 4.5 for $g_{acc}$ and $g_{ass}$ at 8~GeV, and by about 1.4 at 100~GeV. Without $\gagZ$, the resonant production at $\sqs=94$~GeV is absent, and the larger $\gagg$ reduces $\BR(a\to\qq)$.
\item The run at $\sqs=94$~GeV dominates the reach up to about 30~GeV, where it gives 88\% of the combined $Z_{\rm excl}^2$ for $a\to\bb$, and 63\% and 89\% for $a\to\cc$ and $a\to\sbs$, respectively. At 50~GeV, its share falls to about one half for $a\to\bb$ and to about 14\% for the lighter quarks, and at 65~GeV to 12\% for $a\to\bb$. Its photon passes $p_T^\gamma>22$~GeV only for $m_a\lesssim69$~GeV. The curves rise more steeply above 65~GeV, where the run at $\sqs=365$~GeV takes over and gives at least 74\% of the combined $Z_{\rm excl}^2$ between 80 and 100~GeV.
\end{itemize}
The shaded regions rest on assumptions that differ from those of the FCC-ee curves. All of them assume one coupling $g_{aff}$ for all fermions, including the top quark and the leptons, and no tree-level couplings to the gauge bosons. Both the production and the decay of the ALP then proceed through $g_{aff}$, and $a\to\gamma\gamma$ arises only through fermion loops~\cite{Bharucha,Adhikary}.

Below 5~GeV, the bounds come from SN1987A, from the beam dump SLAC E137, and from kaon and $B$-meson decays into an ALP~\cite{Bharucha}. They depend on the couplings of the ALP to nucleons, electrons or muons, and the meson decays in addition on flavour-changing transitions that the top quark induces at one loop~\cite{Dolan}. Above 5~GeV, the bounds come from $h\to aa$, from $t\bar tb\bar b$ and $t\bar tt\bar t$ production, and from diphoton and dijet resonance searches at the LHC~\cite{Adhikary}. Most of them depend on the coupling to the top quark. For $g_{att}=0$, they weaken to the thin dashed lines, which lie above $7\times10^{-2}\GeVinv$. The FCC-ee curves describe the model scenario where ALP is produced through its tree-level electroweak couplings and decays mainly into photons below about 65~GeV.

The total width of the $Z$ boson constrains the coupling $\gagZ$ independently of the decay of the ALP. For $m_a<M_Z$, the decay $Z\to\gamma a$ has the width
\begin{equation}
\Gamma(Z\to\gamma a)=\frac{M_Z^3\,\gagZ^2}{384\pi}\left(1-\frac{m_a^2}{M_Z^2}\right)^{\!3},
\label{eq:zwidth}
\end{equation}
and the requirement $\BR(Z\to{\rm BSM})<1.8\times10^{-3}$~\cite{Bauer2018} gives the lower bounds on $\fa$ in Table~\ref{tab:zwidth}. The combined reach exceeds them by a factor of about 630 (740) at 12~GeV for $a\to\bb$ at BP1 (BP2). 

\begin{table}[!tbp]
\centering
\begin{tabular}{|l|cccccc|}
\hline
$m_a$ [GeV] & 12 & 30 & 50 & 70 & 80 & $\geq M_Z$ \\
\hline
BP1 & 1.23 & 1.07 & 0.74 & 0.33 & 0.14 & -- \\
BP2 & 1.61 & 1.39 & 0.97 & 0.43 & 0.18 & -- \\
\hline
\end{tabular}
\caption{Lower bounds on $\fa$, in TeV, from the total width of the $Z$ boson, $\BR(Z\to\gamma a)<1.8\times10^{-3}$~\cite{Bauer2018}, with Eq.~\eqref{eq:zwidth} and $\cW=1$. At $\fa=1$~TeV, $\gagZ=3.385$ (4.418)~TeV$^{-1}$ for BP1 (BP2).}
\label{tab:zwidth}
\end{table}
The gauge couplings must in addition respect the bounds on $\gagg$ from three-photon final states at LEP and from light-by-light scattering at the LHC~\cite{Jaeckel,CMSLbL}. 
\subsection{Constraints on the ALP-electroweak couplings}
\label{sec:planes}

\begin{figure}[!tbp]
\centering
\begin{tabular}{ccc}
\includegraphics[width=0.323\textwidth]{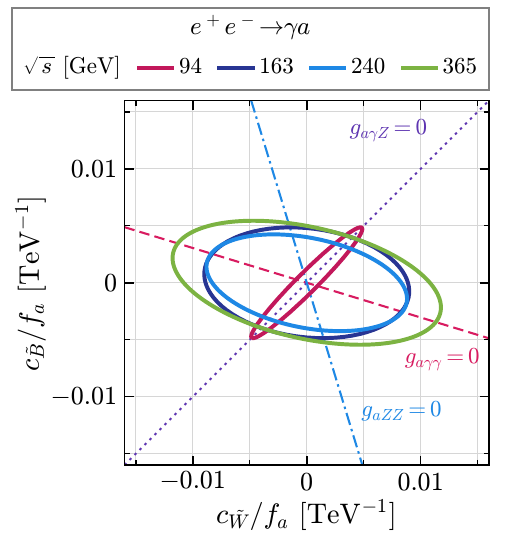}&
\includegraphics[width=0.323\textwidth]{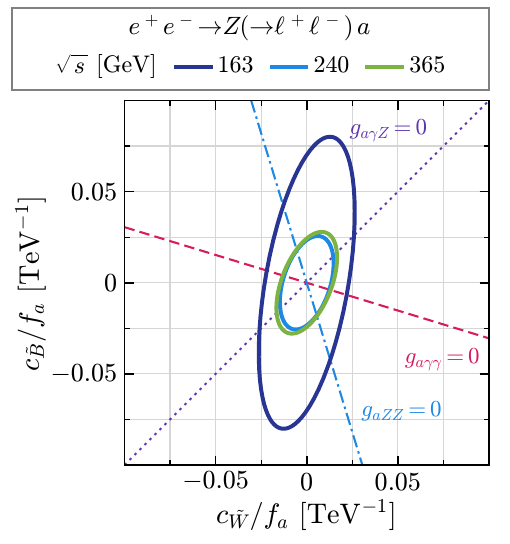}&
\includegraphics[width=0.323\textwidth]{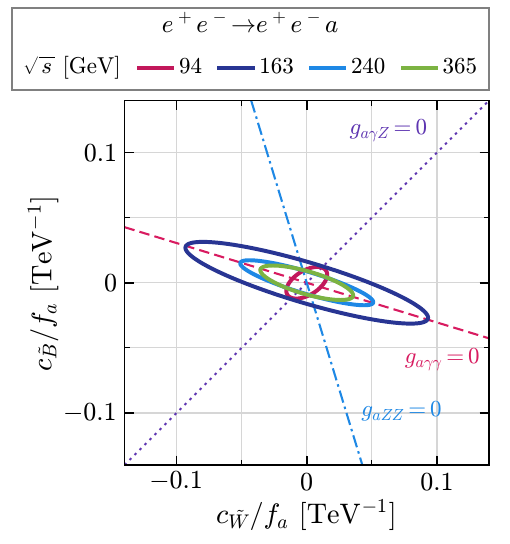}\\
\sublab{(a)} & \sublab{(b)}& \sublab{(c)}\\[4pt]
\end{tabular}
\begin{tabular}{cc}
\includegraphics[width=0.36\textwidth]{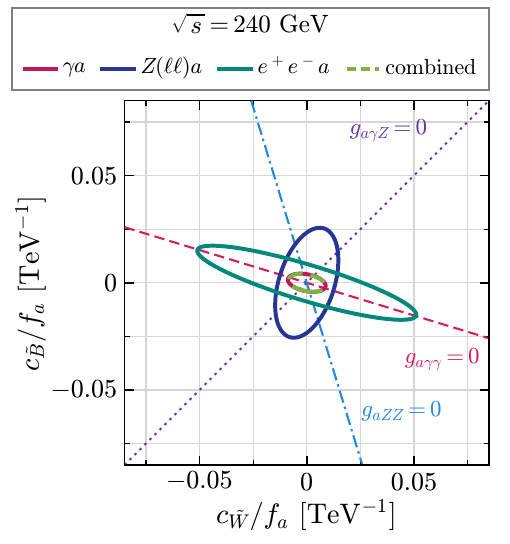} &
\includegraphics[width=0.36\textwidth]{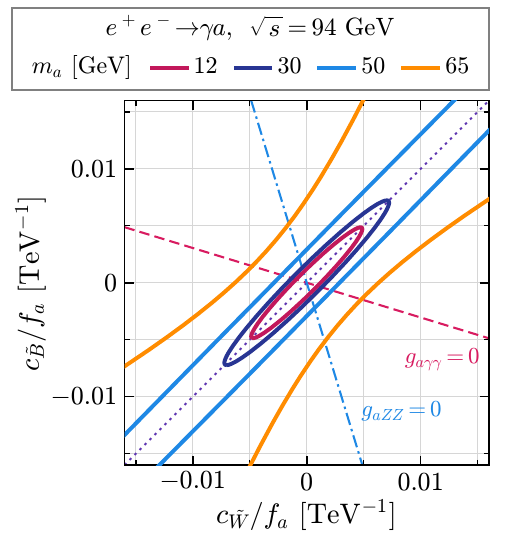} \\
\sublab{(d)} & \sublab{(e)}
\end{tabular}
\caption{Expected 95\% C.L. allowed regions in the $(\cW/\fa,\cB/\fa)$ plane, for $a\to\bb$ with $c_b/\fa=0.1\TeVinv$, with the BDT selections and statistical uncertainties only. The upper row shows, for $m_a=12$~GeV, (a) $\ee\to\gamma a$, (b) $\ee\to Z(\to\ell^+\ell^-)\,a$ and (c) $\ee\to\ee a$, at $\sqs=94$~GeV and 40$\abinv$ (crimson red), 163~GeV and 9.6$\abinv$ (dark blue), 240~GeV and 10.8$\abinv$ (light blue) and 365~GeV and 2.7$\abinv$ (green). The lower row shows (d) the three channels at $\sqs=240$~GeV for $m_a=12$~GeV, $\gamma a$ (crimson red), $\Zlla$ (dark blue) and $\ee a$ (teal), and their combination (dashed green), and (e) $\ee\to\gamma a$ at $\sqs=94$~GeV for $m_a=12$ (crimson red), 30 (dark blue), 50 (light blue) and 65~GeV (orange), where the regions for 50 and 65~GeV do not close within the plotted range. The straight lines are the directions $\gagg=0$ (dashed), $\gagZ=0$ (dotted) and $\gaZZ=0$ (dash-dotted).}
\label{fig:planes}
\end{figure}
In this subsection, we study how well the FCC-ee constrains the two electroweak coefficients $\cW$ and $\cB$, which govern the production of the ALP. The benchmarks fix the ratio $\cB/\cW$. To constrain the two coefficients separately, we show in Fig.~\ref{fig:planes} the regions of the $(\cW/\fa,\cB/\fa)$ plane that are allowed at 95\% C.L., for $a\to\bb$ with $c_b/\fa=0.1\TeVinv$, and with the BDT selections and statistical uncertainties only. The straight lines mark the directions $\gagg=0$, $\gagZ=0$ and $\gaZZ=0$, along which one production mechanism vanishes, and the orientation of each region shows which combination of couplings a process probes. We find the following points from Fig.~\ref{fig:planes}:
\begin{itemize}\setlength{\itemsep}{0pt}
\item In the $\gamma a$ channel at $\sqs=94$~GeV, Fig.~\ref{fig:planes}\,(a), the region is a narrow ellipse along $\gagZ=0$ ($\cW=\cB$). The resonant amplitude depends only on $\gagZ$, and along this direction only the much smaller photon exchange remains. Above the $Z$ pole, the photon exchange contributes as well, and the least constrained direction of the $\gamma a$ regions lies approximately along $\gagg=0$, where only the smaller $Z$ exchange remains. At all three collision energies, these regions stay within $|\cW|/\fa<11.8\times10^{-3}\TeVinv$ and $|\cB|/\fa<5.4\times10^{-3}\TeVinv$.
\item The $\Zlla$ regions, Fig.~\ref{fig:planes}\,(b), are not as strongly constrained as those of $\gamma a$ and lie closer to the $\cB$ axis. At $\sqs=240$~GeV and $\sqs=365$~GeV, they extend to $(14.7,\,25.6)\times10^{-3}\TeVinv$ and $(16.6,\,27.9)\times10^{-3}\TeVinv$ in $(|\cW|,|\cB|)/\fa$, respectively. Along their long axis, the decay into photons takes a growing share of the width for $c_b/\fa=0.1\TeVinv$, and $\BR(a\to\bb)$ falls to 0.26 at the tip of the 163~GeV region. 
\item The $\ee a$ regions, Fig.~\ref{fig:planes}\,(c), depend mostly on $g_{a\gamma\gamma}$ and are loosely bound along $g_{a\gamma\gamma}=0$ above the $Z$ pole, as photon fusion dominates there. In the $(c_{\tilde W},c_{\tilde B})$ plane, they extend to (93, 31), (51, 17) and (36, 13)$\,\times10^{-3}$~TeV$^{-1}$ at $\sqrt{s}=163$, 240 and 365~GeV, respectively.
\item In Fig.~\ref{fig:planes}\,(d), we compare the three channels at $\sqrt{s}=240$~GeV. As is evident, the $Z(\ell\ell)a$ and $e^+e^-a$ regions probe different directions in the $(c_{\tilde W},c_{\tilde B})$ plane than the $\gamma a$ region. The $\gamma a$ region is also the smallest, so that $\gamma a$ is the most sensitive channel for the two couplings.
\item In Fig.~\ref{fig:planes}\,(e), we present the regions of the most sensitive channel, $\gamma a$ at $\sqrt{s}=94$~GeV, for different ALP masses. At 30~GeV, the bounds loosen across $\gagZ=0$, and at 50 and 65~GeV the region no longer closes within the range shown. Along $\gagZ=0$, only the non-resonant photon exchange produces the ALP, and the width into photons, which grows as $m_a^3$, reduces $\BR(a\to\bb)$ as the couplings grow. The softer photon, with 34 and 25~GeV at 50 and 65~GeV, also reduces the acceptance.
\end{itemize}
The different channels, as well as one channel at different collision energies, thus provide complementary information and help to break the degeneracy in the $(c_{\tilde W},c_{\tilde B})$ plane. The combination of the four collision energies of the $\gamma a$ and $\Zlla$ channels gives $|\cW|/\fa<3.0\times10^{-3}\TeVinv$ and $|\cB|/\fa<2.7\times10^{-3}\TeVinv$ for $m_a=12$~GeV. We next examine the flavour structure of the quark couplings.

\subsection{Sensitivity to the couplings to quarks}
\label{sec:flavour}
\begin{figure}[!t]
\centering
\includegraphics[width=0.79\textwidth]{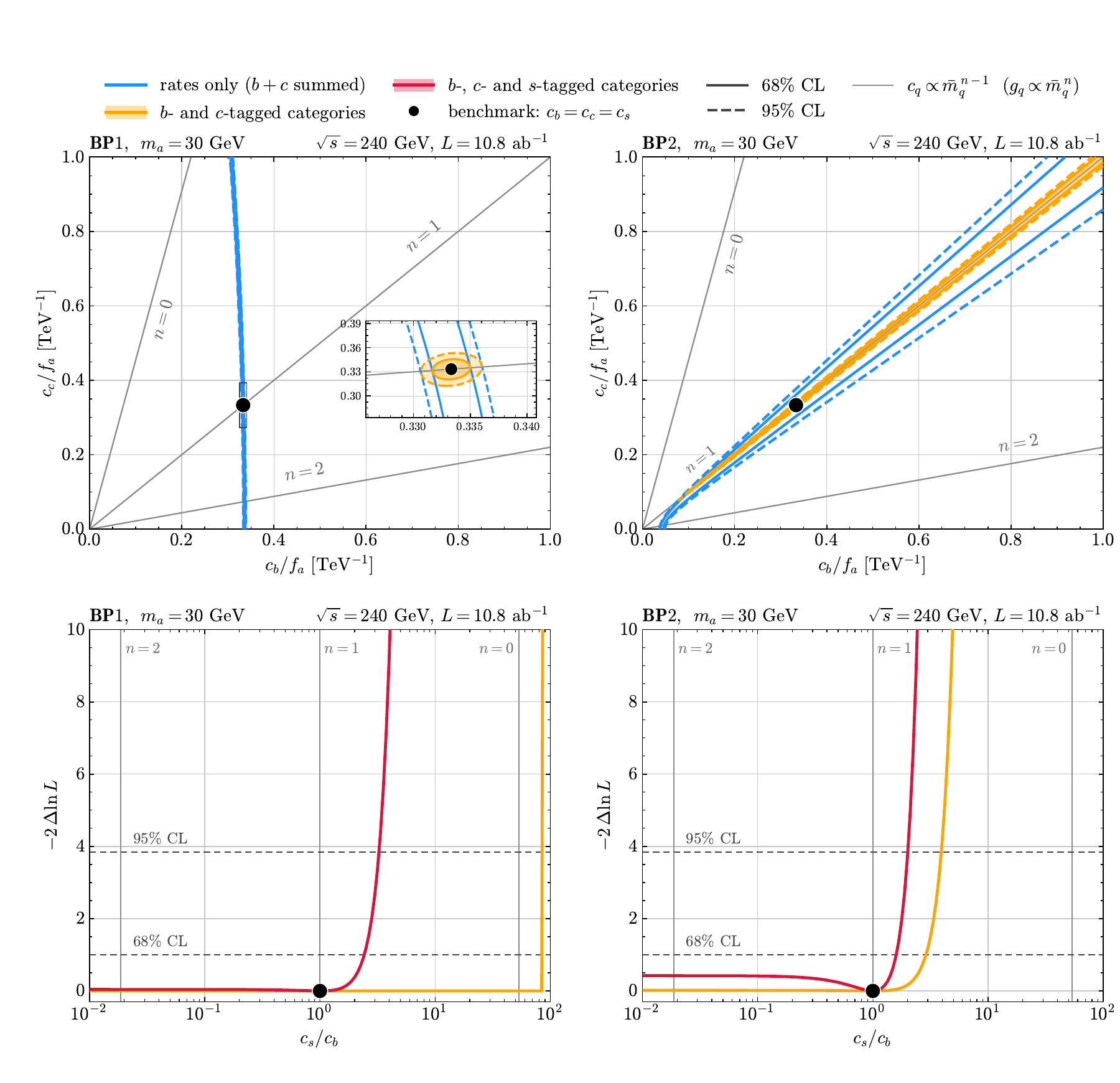}
\caption{Flavour structure of the ALP-quark couplings from $\ee\to\gamma a$ at $\sqs=240$~GeV and 10.8$\abinv$ for $m_a=30$~GeV, with statistical uncertainties only. The expected data are generated for $c_b=c_c=c_s=1$, $\cW=1$ and $\fa=3$~TeV, i.e. $c_q/\fa=1/3\TeVinv$ (black dot). The left column shows BP1 ($\cB=0$) and the right column BP2 ($\cB=-0.305$). The upper row shows the 68\% (solid) and 95\% C.L. (dashed) regions for two parameters in the $(c_b/\fa,c_c/\fa)$ plane, with $c_s$ held at its benchmark value, from the summed signal rate of the $b$- and $c$-tagged selections (blue) and from the two tagged categories fitted separately (orange). The inset  magnifies the BP1 region. The lower row shows $-2\Delta\ln L$ as a function of $c_s/c_b$, with $c_b$ and $c_c$ fitted at each value, from the $b$- and $c$-tagged categories (orange) and with the $s$-tagged category added (crimson red). The dashed horizontal lines mark 68\% and 95\% C.L. for one parameter. The grey lines show $c_q\propto\mbar_q^{\,n-1}$, i.e. $g_q\propto\mbar_q^{\,n}$, for $n=0$, 1 and 2 ($\mbar_b/\mbar_c=4.54$, $\mbar_b/\mbar_s=53.5$). The value $n=1$ corresponds to flavour-universal $c_q$.}
\label{fig:cbcc}
\end{figure}
In Fig.~\ref{fig:cbcc}, we show how well the $\gamma a$ production channel at $\sqrt{s}=240$~GeV determines the flavour structure of the ALP-quark couplings for $m_a=30$~GeV. We fit the event numbers expected for the benchmark $c_b=c_c=c_s=1$, $c_{\tilde W}=1$ and $f_a=3$~TeV with a Poisson likelihood, with statistical uncertainties only. The likelihood contains the BDT selections for $a\to\bb$, $a\to\cc$ and $a\to\sbs$, which we call the $b$-, $c$- and $s$-tagged categories. The production rate is fixed by $\cW$ and $\cB$, so that the quark couplings enter only through the branching ratios.

In the $(c_b/\fa,c_c/\fa)$ plane, shown in the upper row, the two benchmarks behave differently. For BP1, $a\to\gamma\gamma$ carries 71\% of the width, so that the $\bb$ rate grows with $c_b$ and hardly depends on $c_c$. The summed rate therefore fixes $c_b/\fa$ to $[0.30,\,0.34]\TeVinv$ for any $c_c/\fa\le1\TeVinv$, while the tagged categories determine $c_b/\fa$ to $\pm0.8\%$ and $c_c/\fa$ to $\pm6\%$. For BP2, $a\to b\bar b$, $c\bar c$ and $s\bar s$ exhaust the width, so that the branching ratios, and with them the rates, depend only on the ratios of the couplings. The allowed region is therefore a diagonal band along the line $c_c=c_b$, on which the ratio $c_c/c_b$ is constant.  The summed rate is sensitive to $c_c/c_b$ only because the $c$-tagged selection has a lower efficiency than the $b$-tagged one, 0.30 against 0.54 (Table~\ref{tab:ygamma}). A larger share of $a\to c\bar c$ decays then lowers the number of selected events. The summed rate excludes $c_c/c_b>1.14$, whereas the tagged categories, which count the two decays separately, give $0.975<c_c/c_b<1.025$. The regions end near $c_q/\fa\approx0.08\TeVinv$, where $a\to\sbs$ at the fixed value of $c_s$ takes a visible share of the decays. In terms of the parametrisation $g_q\propto\mbar_q^{\,n}$ (grey lines), the tagged 95\% C.L. regions correspond to $0.96<n<1.04$ for BP1 and $0.98<n<1.02$ for BP2, so that $n=0$ and $n=2$ are excluded by a wide margin.

The lower row shows the profile likelihood in $c_s/c_b$. For each value of $c_s/c_b$, we maximise the likelihood with respect to $c_b$ and $c_c$ and plot $-2\Delta\ln L$, twice the difference of its logarithm from the overall maximum, which lies at the benchmark. A value of $c_s/c_b$ is excluded at 68\% (95\%)~C.L. where the curve exceeds 1 (3.84), the two dashed lines. The orange curve uses the $b$- and $c$-tagged categories, and the red curve adds the $s$-tagged category. For BP1, the $b$- and $c$-tagged categories alone give only the weak bound $c_s/c_b<84$ at 95\% C.L. An additional $a\to\sbs$ width can be compensated by a common increase of $c_b$ and $c_c$, which restores the $\bb$ and $\cc$ branching ratios at the expense of $a\to\gamma\gamma$, a channel that our selections do not observe. The $s$-tagged category removes this freedom and gives $c_s/c_b<3.3$ at 95\% C.L., i.e. $n>0.70$. At the benchmark, this category contains fewer than 20 selected $a\to\sbs$ events ($\BR\approx10^{-4}$), so that the bound reflects the quadratic growth of this rate with $c_s$. For BP2, the $\bb$ and $\cc$ rates already require $c_s/c_b<3.9$ ($n>0.66$), because any $\sbs$ width reduces both branching ratios. This bound depends on the production rate, which we take as known from $\cW$ and $\cB$. The $s$-tagged category tightens it to $c_s/c_b<2.0$ ($n>0.82$). This completes our results, which we summarise in the next section.

\section{Summary and conclusions}
\label{sec:summary}
The pattern of couplings of an axion-like particle to the SM fields carries information about the dynamics from which it originates. While the LHC has explored its couplings to the gauge bosons and to the heavy fermions, the couplings of an ALP heavier than about 10~GeV to bottom, charm and strange quarks remain largely untested. For such an ALP, rare meson and quarkonium decays are kinematically closed, and a light hadronic resonance is difficult to isolate at a hadron collider. In this work, we have studied how the FCC-ee, with its high luminosities, well-known initial state and flavour tagging, can probe this regime.

Within the ALP effective theory, we considered the production of an ALP through its electroweak couplings, in association with a photon ($\gamma a$) and with a $Z(\to\ell^+\ell^-)$ boson ($\Zlla$), or through neutral-boson fusion ($\ee a$), followed by its prompt decay into $\bb$, $\cc$ or $\sbs$. Production and decay factorise, and thus the recoiling photon or lepton pair determines $m_a$ independently of the hadronic system. We studied ALP masses between 8 and 100~GeV at the collision energies $\sqs=94$, 163, 240 and 365~GeV, for two benchmarks. These are BP1, with $\cB=0$, and the photophobic case BP2, which searches for three-photon final states cannot access. We reconstructed every event with resolved and with merged jets, since the decay products form one fat jet at low masses and two well-resolved jets at high masses. We identified the jet flavour with the IDEA jet-flavour tagger. A boosted decision tree that combines the kinematic variables with the tagging scores improves the reach in $\fa$ over the cut-based selection by up to 36\% in the $\gamma a$ channel and by up to 62\% in the $\Zlla$ channel at 240~GeV. At fixed signal efficiency, the tagging scores alone lower the background by a factor of about three for $\gamma a$ with $a\to\bb$. Our main findings are the following.

For $\cW=c_q=1$ and $m_a=12$~GeV, the combination of all runs reaches $\fa\simeq780$ (1190)~TeV for $a\to\bb$ and 290 (790)~TeV for $a\to\cc$ at 95\% C.L. for BP1 (BP2), with statistical uncertainties only. For $S\ll B$, the $5\sigma$ discovery reach, from $S/\sqrt{B}=5$, is 490 (740)~TeV for $a\to\bb$ and 180 (490)~TeV for $a\to\cc$. The $\gamma a$ channel at $\sqs=94$~GeV drives the reach, as the nearly resonant $Z$ exchange enhances its cross section by two orders of magnitude. The reach falls with the ALP mass, to 11 (34)~TeV for $a\to\bb$ at $m_a=100$~GeV, where the run at 94~GeV is closed. A 1\% uncertainty on the background normalisation halves the combined reach at 12~GeV for $a \to b\bar{b}$. The control of the $\gamma\qq$ background near the $Z$ pole at the per-cent level is thus the decisive experimental requirement of this search. Even with this uncertainty, the reach at 12~GeV exceeds the bound from the total width of the $Z$ boson by more than two orders of magnitude.

In the $(\cW,\cB)$ plane, for $m_a=12$~GeV and $c_b/\fa=0.1\TeVinv$, the four collision energies together give $|\cW|/\fa<3.0\times10^{-3}\TeVinv$ and $|\cB|/\fa<2.7\times10^{-3}\TeVinv$, with statistical uncertainties only. The run near the $Z$ pole fixes the combination $\cW-\cB$ that enters $\gagZ$, and the runs at the higher collision energies bound the orthogonal direction. The $\Zlla$ and $\ee a$ channels probe different combinations of the couplings, but at the present sensitivity they tighten the region only slightly.

For an ALP that decays mainly into photons, the hadronic rates measure the quark couplings themselves, $g_{aqq}=c_q/\fa$. The production cross section and the total width then both scale with the square of the gauge couplings, so that their size cancels in the signal rate. With a 2\% background uncertainty and $\cB=0$, the $\gamma a$ channel reaches $g_{abb}\simeq2\times10^{-6}\GeVinv$ at $m_a=12$~GeV, and $g_{acc}\simeq4\times10^{-6}\GeVinv$ and $g_{ass}\simeq9\times10^{-5}\GeVinv$ at 8~GeV. These projections therefore apply to an ALP whose electroweak couplings dominate both its production and its decay.

The ratios of the $b$-, $c$- and $s$-tagged rates measure the ratios of the quark couplings, since the production rate and the total width cancel in them. For $m_a=30$~GeV and $\fa=3$~TeV, the $\gamma a$ channel at 240~GeV determines $c_c/c_b$ to 6\% (2.5\%) at 95\% C.L. for BP1 (BP2), with statistical uncertainties only. This clearly separates couplings proportional to the quark masses from equal effective couplings. The $s$-tagged rate in addition gives $c_s/c_b<3.3$ (2.0).

Before closing, we comment on the limitations of these projections. They depend on leading-order samples of the irreducible backgrounds, and we have not included initial-state radiation beyond the matrix-element photon. At $\sqs=94$~GeV, initial-state radiation returns part of the events to the $Z$ peak, which can change the signal and background rates and broaden the photon-energy peak. We leave this for future work. The run at the $Z$ peak, with about three times the luminosity of the 94~GeV point, would add sensitivity. For a photophobic ALP, the rates studied here depend only on the ratios of the quark couplings and not on their size. The radiation of the ALP off a heavy quark in $Z\to\bb a$ decays~\cite{YueZ,ArcadiDjouadi}, whose rate is proportional to $(c_b/\fa)^2$, could determine this size. The staged FCC-ee programme thus offers the opportunity not only to discover an ALP in this mass range, but also to establish how it couples to the electroweak gauge bosons and to the individual quark flavours.

\section*{Acknowledgements}
The author acknowledges the High-Performance Computing facility Kamet at The Institute of Mathematical Sciences for supporting the computational needs of this work, and financial support from the ANRF, Government of India, through the National Postdoctoral Fellowship (NPDF) under project grant PDF/2025/007067. The author is grateful for the hospitality of CERN, where a major part of this work was done, and of the Mainz Institute for Theoretical Physics (MITP), Germany, during the workshop ``Charting EFT Structures to Characterize New Physics''. This work benefited greatly from the lectures of the BNL-CERN School on Physics at Future Colliders and the talks at the workshop ``BSM at FCC-ee'', both held at CERN. The author also acknowledges the use of ChatGPT (OpenAI) for language editing of selected parts of the manuscript and for assistance in debugging some of the code developed for this work. The author takes full responsibility for the content of this work.

\appendix

\section{Cut-based selection}
\label{app:cuts}

We optimise the cut-based selection separately for every signal point. 
A signal point is a combination of production channel, decay flavour, ALP mass, collision energy and jet reconstruction. In Table~\ref{tab:cuts}, we summarise the selection criteria for the three channels. The upper block lists the baseline selection. The middle block defines the loose signal region from the signal distribution for each observable $x$. Here, 0.5\% of the signal events lie below $x^-$ and 0.5\% above $x^+$, and $\delta_x=0.3\,(x^+-x^-)$. For $\gamma a$ with $a\to\bb$ and $m_a=12$~GeV at $\sqs=240$~GeV, this region is $|E_\gamma-119.7~{\rm GeV}|<2.8$~GeV and $m_{J}<30.5$~GeV.

The lower block lists the selection requirements that we optimise. Each kinematic requirement is a window around the signal peak, $|x-\hat x|<k\,w_x$. Here, $\hat x$ is the median of the signal distribution of $x$ in the loose signal region, and $w_x$ is half of the interval that holds the central 68\% of the signal, which plays the role of one standard deviation. The multiplier $k$ sets the width of the window. We try $k=1$, 1.5, 2 and 3 for $E_\gamma-E_\gamma^*$, $M_{\rm rec}$ and the mass of the ALP candidate, and $k=1.5$ and 2.5 for the mass of the lepton pair. For the flavour tagging, we require the smaller of the two scores of the signal flavour to exceed a threshold $t$, so that both jets (or subjets) carry the tag, and try $t=0$, 0.1, 0.3, 0.5, 0.7, 0.8, 0.9 and 0.95. For $a\to c\bar c$, an upper limit $t_b=0.5$ or 0.2 on the larger $b$ score can reject $b$ jets, and for $a\to s\bar s$ an upper limit $t_{ud}=0.5$ or 0.3 on the larger value of $P_u+P_d$ can reject light-quark jets. Every requirement of this block can also be left out, except the windows on $E_\gamma-E_\gamma^*$ and $M_{\rm rec}$. For $\gamma a$ with $a\to b\bar b$ and $m_a=12$~GeV at $\sqrt{s}=240$~GeV, for example, the chosen selection is $|E_\gamma-E_\gamma^*|<2.0$~GeV ($k=3$), $|\cos\theta_\gamma|<0.95$, $|m_J-10.7~{\rm GeV}|<1.3$~GeV ($k=1$) and $\min(P_{b,0},P_{b,1})>0.5$.
 Of all combinations, we keep the one with the largest expected 95\% C.L. reach in $\fa$ on the optimisation sample, which holds 60\% of the generated events, provided that at least ten generated background events and twenty generated signal events remain. The yield in Tables~\ref{tab:ygamma} and~\ref{tab:yz} give the actual number of generated background events as $N_{\rm MC}$.

\begin{table}[!b]
\centering
\footnotesize
\renewcommand{\arraystretch}{1.25}
\setlength{\tabcolsep}{5pt}
\begin{tabular}{|l|c||l|c||l|c|}
\hline \hline
\multicolumn{2}{|c||}{(a) $\ee\to\gamma a$} & \multicolumn{2}{c||}{(b) $\ee\to Z(\to\ell^+\ell^-)\,a$} & \multicolumn{2}{c|}{(c) $\ee\to\ee a$} \\
\hline
Observable & Selection & Observable & Selection & Observable & Selection \\
\hline \hline
$p_T^\gamma$ & $>22$~GeV & $p_T^\ell$ & $>6$~GeV & $p_T^e$ & $>6$~GeV \\
$|\eta_\gamma|$ & $<2.5$ & $|\eta_\ell|$ & $<2.5$ & $|\eta_e|$ & $<2.5$ \\
$m_{\rm had}$ & $>6$~GeV & $m_{\ell\ell}$ & $>22$~GeV & $m_{ee}$ & $>22$~GeV \\
 & & $m_{\rm had}$ & $>6$~GeV & $|m_{ee}-M_Z|$ & $>15\,\Gamma_Z$ \\
 & & & & $m_{\rm had}$ & $>6$~GeV \\
\hline
$E_\gamma-\Estar$ & $[x^--\delta_x,\ x^++\delta_x]$ & $\Mrec$ & $[x^--\delta_x,\ x^++\delta_x]$ & $\Mrec$ & $[x^--\delta_x,\ x^++\delta_x]$ \\
$m_{jj}$ or $m_J$ & $<1.5\,x^++10$~GeV & $m_{\ell\ell}$ & $[x^--10,\ x^++10]$~GeV & $m_{ee}$ & $[x^--10,\ x^++10]$~GeV \\
 & & $m_{jj}$ or $m_J$ & $<1.5\,x^++10$~GeV & $m_{jj}$ or $m_J$ & $<1.5\,x^++10$~GeV \\
\hline
$E_\gamma-\Estar$ & $|x-\hat x|<k\,w_x$ & $\Mrec$ & $|x-\hat x|<k\,w_x$ & $\Mrec$ & $|x-\hat x|<k\,w_x$ \\
$|\cos\theta_\gamma|$ & $<0.95$ & $m_{\ell\ell}$ & $|x-\hat x|<k\,w_x$ & $m_{ee}$ & $|x-\hat x|<k\,w_x$ \\
$m_{jj}$ or $m_J$ & $|x-\hat x|<k\,w_x$ & $m_{jj}$ or $m_J$ & $|x-\hat x|<k\,w_x$ & $m_{jj}$ or $m_J$ & $|x-\hat x|<k\,w_x$ \\
$\Min(P_{q,0},P_{q,1})$ & $>t$ & $\Min(P_{q,0},P_{q,1})$ & $>t$ & $\Min(P_{q,0},P_{q,1})$ & $>t$ \\
$\max(P_{b,0},P_{b,1})$ & $<t_b$ \ ($a\to\cc$) & $\max(P_{b,0},P_{b,1})$ & $<t_b$ \ ($a\to\cc$) & $\max(P_{b,0},P_{b,1})$ & $<t_b$ \ ($a\to\cc$) \\
$\max_i(P_{u,i}+P_{d,i})$ & $<t_{ud}$ \ ($a\to\sbs$) & & & & \\
\hline \hline
\end{tabular}
\caption{Selection criteria of the cut-based analysis in (a) the $\gamma a$, (b) the $\Zlla$ and (c) the $\ee a$ channel. The upper, middle and lower blocks give the baseline selection, the loose signal region and the requirements that we optimise for every signal point. Here, $x$ stands for the observable of the row, $m_{\rm had}$ for the mass of the hadronic system and $P_{q,i}$ for the score of flavour $q$ of jet (or subjet) $i$, with $q$ the signal flavour in $\Min(P_{q,0},P_{q,1})$.}
\label{tab:cuts}
\end{table}

\section{BDT selection}
\label{app:bdt}

To improve upon the cut-based selection, we employ a multivariate analysis with gradient-boosted decision trees. Unlike rectangular cuts, a BDT considers all the input variables at one go and finds the combination that best separates the signal from the sum of the SM backgrounds. We use the histogram-based gradient-boosting classifier of the {\tt{scikit-learn}} library~\cite{Pedregosa:2011ork}, and train a separate classifier for every signal point.

To ensure better training, we use all events of the loose signal region (Table~\ref{tab:cuts}), which is less stringent than the cut-based selection. After this pre-selection, we train the classifier on the signal and background samples with the variables listed in Table~\ref{tab:inputs}. Each background process enters in proportion to its cross section, and we normalise the signal and the sum of the backgrounds to the same total. We take at most 250 trees with up to 31 leaves each, a learning rate of 0.08, at least 100 events per leaf and an $L_2$ regularisation of strength one. The training stops early when the loss on 15\% of the training events, which we set aside for validation, has not improved for 20 iterations.
We use 40\% of the generated events for training and a further 20\% to choose the working point. The working point is a single lower threshold on the BDT output, namely the value with the largest expected 95\% C.L. reach in $\fa$ that leaves at least ten generated background events. In the Fig.~\ref{fig:sel}, we show the output as $\ln[p/(1-p)]$, where $p$ is the signal probability that the BDT returns. To isolate the role of the flavour information, we train a second BDT with the kinematic inputs only (see Fig.~\ref{fig:roc}).

\begin{table}[!tbp]
\newcommand{\incell}[1]{\parbox[t]{0.50\textwidth}{\parindent=0pt\leftskip=0pt\rightskip=0pt\parfillskip=0pt plus 1fil\relax\strut #1\rule[-4.5pt]{0pt}{4.5pt}}}
\centering
\renewcommand{\arraystretch}{1.25}
\setlength{\tabcolsep}{6pt}
\begin{tabular}{|l|l|l|}
\hline \hline
Group & Input variables & Channels \\
\hline \hline
Recoil system & \incell{$E_\gamma-\Estar(m_a)$, $|\cos\theta_\gamma|$} & $\gamma a$ \\
\cline{2-3}
 & \incell{$\Mrec$, $m_{\ell\ell}$, momenta of the two leptons, polar angle of the lepton pair} & $\Zlla$, $\ee a$ \\
\cline{2-3}
 & \incell{$|\cos\theta|$ of each electron} & $\ee a$ \\
\hline
Hadronic system & \incell{mass of the ALP candidate ($m_{jj}$ or $m_J$), energies and polar angles of the two jets (subjets), their opening angle, missing transverse momentum, charged multiplicity, $y_{23}$, and $\tau_{21}$ in the merged reconstruction} & all \\
\cline{2-3}
 & \incell{total hadronic mass} & $\Zlla$, $\ee a$ \\
\hline
Flavour ($a\to\bb$, $\cc$) & \incell{$\Min(P_{q,0},P_{q,1})$, $P_{q,0}+P_{q,1}$, larger score of the other heavy flavour, larger gluon score, sum of the light-quark scores} & all \\
\hline
Flavour ($a\to\sbs$) & \incell{$\Min(P_{s,0},P_{s,1})$, $P_{s,0}+P_{s,1}$, larger value of $P_u+P_d$, larger gluon score, sum of the $b$ and $c$ scores} & $\gamma a$ \\
\hline
\end{tabular}
\caption{Input variables of the BDTs, which fall into three categories, namely the variables of the recoil system, the hadronic system and the flavour-tagging scores of the jets or subjets. $P_{q,i}$ denotes the score of flavour $q$ returned by the tagger for jet $i$ of the resolved reconstruction or subjet $i$ of the merged one. For $a\to\bb$ ($a\to\cc$) the other heavy flavour is $c$ ($b$). The BDT trained with kinematic variables only uses the first two groups.}
\label{tab:inputs}
\end{table}

\begin{table}[!tbp]
\centering
\renewcommand{\arraystretch}{1.25}
\setlength{\tabcolsep}{4.8pt}
\begin{tabular}{|c|c|c|c|c|c|c|c|}
\hline\hline
$\sqs$ [GeV] & $\mathcal{L}$ [ab$^{-1}$] & BP & $\epsilon_S$ & $S$ & $B$ & $N_{\rm MC}$ & $\fa^{95\%}$ [TeV] \\
\hline \hline
\multirow{2}{*}{94}  & \multirow{2}{*}{40}   & BP1 & 0.301 & $2.62\times10^5$ & 671  & 780 & 71.0 (69.9) \\
                     &                       & BP2 & 0.174 & $2.88\times10^5$ & 183  & 213 & 102 (101) \\
\hline
\multirow{2}{*}{163} & \multirow{2}{*}{9.6}  & BP1 & 0.519 & 16\,650 & 371  & 576 & 20.7 (20.5) \\
                     &                       & BP2 & 0.414 & 3\,776  & 85.0 & 137 & 14.0 (13.9) \\
\hline
\multirow{2}{*}{240} & \multirow{2}{*}{10.8} & BP1 & 0.326 & 36\,100 & 157  & 81  & 37.3 (37.2) \\
                     &                       & BP2 & 0.378 & 11\,080 & 112  & 58  & 22.4 (22.3) \\
\hline
\multirow{2}{*}{365} & \multirow{2}{*}{2.7}  & BP1 & 0.389 & 17\,150 & 23.1 & 50  & 40.0 (40.0) \\
                     &                       & BP2 & 0.447 & 11\,060 & 22.6 & 49  & 32.2 (32.2) \\
\hline \hline
\end{tabular}
\caption{Expected signal and background events in $\ee\to\ee a$ with $a\to\bb$ and $m_a=12$~GeV after the BDT selection, at the four FCC-ee collision energies. The columns give the signal efficiency $\epsilon_S$ relative to $\sigma\times\BR\times\mathcal{L}$, the signal $S$ for $\fa=1$~TeV and $\cW=c_b=1$, the total background $B$, and the number $N_{\rm MC}$ of generated background events that pass the selection. The last column gives the expected 95\% C.L. reach in $\fa$ with statistical uncertainties only, and in parentheses with a 1\% uncertainty on the background normalisation.}
\label{tab:eea}
\end{table}
A possible demerit of this technique is over-training, in which the training sample gives a high accuracy that the test sample fails to achieve. We have explicitly checked that, with our choice of parameters, the BDTs do not over-train. The receiver operating characteristic (ROC) curve, i.e. $1-\epsilon_B$ against $\epsilon_S$, is almost the same for the training and test samples. For $m_a=12$~GeV at $\sqrt{s}=240$~GeV, the areas under the curves of the training and test samples are 0.9994 and 0.9979, respectively, for $\gamma a$ with $a\to b\bar b$, 0.9899 and 0.9861 for $\gamma a$ with $a\to c\bar c$, and 0.9998 in both samples for $Z(\ell\ell)a$ with $a\to b\bar b$.
\vspace{-3mm}
\section{The neutral-boson fusion channel}
\label{app:eea}
We now discuss the analysis of the $\ee\to\ee a$ channel for $m_a=12$~GeV. Two mechanisms lead to this final state. These are the fusion of two neutral gauge bosons radiated by the beams and $s$-channel production of the ALP with a virtual photon that produces the electron pair. Electron pairs with $|m_{ee}-M_Z|<15\,\Gamma_Z$ belong to the $\Zlla$ channel, and the baseline selection of the $\ee a$ channel rejects them. Unlike in the two other channels, the kinematics of the electrons depend on the couplings, since photon and $Z$ fusion populate different kinematic regimes. We therefore train a separate BDT for each benchmark, with the electron variables of Table~\ref{tab:inputs}. 
In Table~\ref{tab:eea}, we summarise the yields and the reach for $a\to\bb$. The yields contain both mechanisms, which the selection does not separate. At $\sqrt{s}=94$~GeV, the rate depends mainly on $g_{a\gamma Z}$, so that BP2 reaches further, 102 against 71~TeV. Above the $Z$ pole, photon fusion takes over. It vanishes at BP2, whose signal at 240~GeV is therefore 3.3 times smaller than that of BP1.

\bibliographystyle{JHEP}
\bibliography{references}
\end{document}